\documentclass[aps,pra,onecolumn,notitlepage,superscriptaddress,nofootinbib,longbibliography]{revtex4-2}

\usepackage[utf8]{inputenc}
\usepackage[T1]{fontenc}
\usepackage{amsmath,amssymb,amsthm}
\usepackage{dsfont}
\usepackage{graphicx}
\usepackage{booktabs}
\usepackage{multirow}
\usepackage{makecell}
\usepackage{xcolor}
\usepackage[section]{placeins}
\usepackage{tikz}
\usetikzlibrary{arrows.meta}
\usepackage{algorithm}
\usepackage[noend]{algpseudocode}
\usepackage[colorlinks=true,allcolors=blue]{hyperref}
\usepackage[capitalise,nameinlink]{cleveref}

\makeatletter
\def\l@f@section{\addpenalty{\@secpenalty}\addvspace{0.3em plus\p@}}
\makeatother

\crefname{figure}{Figure}{Figures}
\crefname{table}{Table}{Tables}
\crefname{section}{Section}{Sections}
\crefname{subsection}{Section}{Sections}
\crefname{appendix}{Appendix}{Appendices}
\crefname{subappendix}{Appendix}{Appendices}
\crefname{equation}{Eq.}{Eqs.}
\creflabelformat{equation}{(#2#1#3)}
\crefname{algorithm}{Algorithm}{Algorithms}
\crefname{ALG@line}{line}{lines}

\theoremstyle{plain}
\newtheorem{theorem}{Theorem}[section]
\newtheorem{corollary}[theorem]{Corollary}
\numberwithin{algorithm}{section}
\algrenewcommand\algorithmicforall{\textbf{for each}}
\algrenewcommand\algorithmicloop{\textbf{repeat}}
\algrenewcommand{\algorithmiccomment}[1]{\hfill{\color{gray}\itshape #1}}

\newcommand{\cL}{\mathcal{L}}
\newcommand{\tL}{\tilde{\mathcal{L}}}
\newcommand{\cO}{\mathcal{O}}
\newcommand{\PJA}{\mathcal{P}_{\mathrm{JA}}}
\newcommand{\pJA}{p_{\mathrm{JA}}}
\newcommand{\Erms}{\mathcal{E}_{\mathrm{RMS}}}
\newcommand{\acomm}{\tilde{\alpha}_{\mathrm{comm}}}
\newcommand{\tr}{\operatorname{tr}}
\newcommand{\vect}{\operatorname{vec}}
\newcommand{\id}{\mathds{1}}
\newcommand{\tp}{\otimes}
\newcommand{\norm}[1]{\left\lVert #1 \right\rVert}
\newcommand{\abs}[1]{\left\lvert #1 \right\rvert}
\newcommand{\ket}[1]{\left| #1 \right\rangle}
\newcommand{\bra}[1]{\left\langle #1 \right|}
\newcommand{\ketbra}[2]{| #1 \rangle\langle #2 |}
\newcommand{\overlap}[2]{\left\langle #1, #2 \right\rangle}

\begin{document}

\title{Simulating Quantum Dynamics with GPU-Accelerated Pauli Propagation Beyond Trotter}

\author{Matthew Hagan}
\affiliation{Pacific Northwest National Laboratory}

\begin{abstract}
  We develop a Pauli propagation method that replaces Trotter-based algorithms with a Jacobi-Anger approximation to the solution of Liouville's equation $O(t) = e^{i \cL t} \circ O$, where $\cL \circ O = [H, O]$. We compare our implementation on one H100 GPU against the leading CPU and GPU Trotter implementations, Monoprop on a 64-core node and cuPauliProp on the same H100, and find three main benefits. First, the Liouvillian is more efficient on Hamiltonians that do not exhibit clear commutator structure. At a truncation cutoff of $10^{-6}$ it is up to 16 times faster over Lithium Hydride (cc-pVDZ) and Methane (STO-6G) at comparable or lower error, and on the Sachdev-Ye-Kitaev (SYK) model with $n = 20$ modes it reaches errors 33 to 70 times lower in at most 2.7 times the runtime. Second, whereas Trotter must balance step size against truncation, provable $\log(1/\varepsilon)$ error scaling leaves the truncation cutoff as the Liouvillian's only parameter to tune. On the one-dimensional Heisenberg model at $t = 6$, where Trotter is expected to perform well, the untuned Liouvillian at the smallest cutoff completed has 2.2 to 6.3 times lower error than second order Trotter at three of the five step sizes we ran; at the other two, Trotter has at most 2.6 times lower error. Third, we demonstrate GPU acceleration of commutator kernels. The runtimes of our method are 12.8 to 18.5 times faster on an H100 compared to 64 CPU threads and in terms of the number of Pauli strings processed per second per Trotter step or commutator we observe a 1.5 to 6.2 times improvement of the Liouvillian compared to state-of-the-art Trotter based propagations.
\end{abstract}

\maketitle

{\hypersetup{linkcolor=black}\tableofcontents}

\section{Introduction}
\label{sec:introduction}

The dynamic behavior of quantum systems is studied through time-dependent quantities such as expectation values $\bra{\psi} e^{i H t} O e^{-i H t} \ket{\psi}$ or operator correlations $\tr(A \cdot e^{i H t} B e^{-i H t})$. Beyond the few systems that are analytically tractable, practitioners must utilize numerical methods to estimate these time-dependent quantities. In the past decade, techniques for estimating time dynamics, called Pauli propagation, have emerged from developments in theoretical computer science. These methods are based on a few key principles: that the Pauli operators form a complete basis for matrices over $n$ qubits, that this basis can be represented in $\cO(n)$ bits for $n$ qubits, and that arithmetic operations such as multiplication can be performed on this bitstring representation directly. Given these primitives, operators with support over this basis can be stored in memory and updated dynamically using hashmaps or other comparable data structures. To keep a simulation tractable only the largest magnitude operators that contribute to the dynamics $O(t) = e^{i H t} O e^{-i H t}$ are retained throughout the evolution.

These insights were developed from results in quantum complexity theory. Gottesman and Knill showed that Clifford circuits, which map Pauli strings to Pauli strings, can be simulated efficiently on classical computers~\cite{gottesman1998heisenberg}, and Aaronson and Gottesman later gave a faster algorithm for this~\cite{aaronson2004improved}. Most quantum computations are dominated by Clifford gates, with non-Clifford operations, typically $T = Z^{1/4}$ gates, used sparingly as the magic state factories necessary to perform such a gate are costly. Extensions of Clifford simulation to circuits that include a small number of $T$ gates were initiated by Bravyi and Gosset~\cite{bravyi2016improved} and by Howard and Campbell~\cite{howard2017application}, at a cost that grows exponentially in the number of $T$ gates but only polynomially in the rest of the circuit. Rall et al.~\cite{rall2018shuffling,rall2019pauli} then showed that one could track the Clifford operations exactly while treating the non-Clifford operations stochastically, sampling a Pauli string at each non-Clifford gate so that averaging over many runs gives an unbiased estimate of the observable. This then evolved to current implementations which store an approximation of the dynamics using a sparse Pauli operator representation that treats the non-Clifford operations deterministically~\cite{begusic2025clifford,nemkov2023fourier,fontana2025classical}. To use this quantum circuit simulator as a general purpose quantum dynamics simulator one needs to map the dynamics to a circuit. All implementations of Pauli propagation to date~\cite{rudolph2026pauli,miller2025majorana,miller2026monoprop,belagali2026propaqpythonpackageheisenberg,bayraktar2023cuquantumsdkhighperformancelibrary,luo2026ppvm,fuller2026improved} use Trotter-Suzuki formulas to do this conversion. Broers and Mathey are a notable exception~\cite{broers2026exclusive}; they use similar core computational ideas as Pauli propagation to simulate a Lindblad master equation using Runge-Kutta integrators.

The main competing methods to Pauli propagation are path integral Monte Carlo~\cite{ceperley1995path}, tensor networks~\cite{orus2014practical}, and most recently neural quantum states~\cite{lange2024architectures}. We will briefly discuss the comparison of Pauli propagation to tensor networks, as they are the more widely used method. To date, studies have found Pauli propagation competitive with tensor networks for both simulating dynamics~\cite{beguvsic2025real,shao2026characterizing} and estimating ground state energies~\cite{shrikhande2026stronglycorrelated,wright2026double}, whereas other studies~\cite{alam2025programmable,alam2025fermionic} have found mixed results with tensor networks outperforming Pauli propagation on some tasks and vice versa on other tasks. We expect that Pauli propagation and tensor networks will have two different regimes of advantage as they have somewhat orthogonal conditions that dictate performance. Tensor networks perform well when the entanglement of a state is small~\cite{vidal2003efficient} and therefore the runtime is controlled via the bond dimension. Highly entangled states require, in the worst case, an exponentially large bond dimension~\cite{schollwock2011density,orus2014practical}. Pauli propagation performs well in a ``low-magic'' simulation, where the number of non-Clifford unitaries is kept to a minimum, which keeps the support of the observable in the Pauli basis small~\cite{dowling2025magic}. This means we expect tensor networks to outperform Pauli propagation in structured, local systems such as 1D spin chains. Even in this scenario Pauli propagation appears to be competitive~\cite{beguvsic2025real} at modest simulation times. A thorough, head-to-head comparison of the two methods across a variety of systems has, to the best of our knowledge, yet to be performed.

Although current Pauli propagation methods have led to a new paradigm for simulating quantum dynamics they face a clear set of challenges. Trotter based propagations require tuning the step size to find a balance between truncation and algorithmic error, they struggle with complex systems that lack commutator structure in the Hamiltonian~\cite{childs2021theory,chen2026trotter}, and the evidence for future GPU acceleration is murky~\cite{monoprop_benchmarks,Mazumder2026BenchmarkingZeroSetup}; see also \cref{sec:gpu}. We address each of these issues through the use of a propagation algorithm based on Liouville's equation
\begin{equation}
  \frac{d}{dt} O(t) = i [H, O(t)] \implies O(t) = e^{i \cL t} \circ O,
\end{equation}
where the Liouvillian superoperator is $\cL \circ O = [H, O]$. We then expand this exponential as a polynomial of $\cL$ in the Chebyshev basis $T_k$ using a truncation of the Jacobi-Anger expansion
\begin{equation}
  e^{i \cL t} = J_0(\Lambda t) \id + 2 \sum_{k = 1}^{\infty} i^k J_k(\Lambda t) \cdot T_k(\cL/\Lambda),
  \label{eq:ja_definition}
\end{equation}
where $\Lambda$ is a normalization on $\cL$ corresponding to the spectral width of $H$ and $J_k$ is the $k^{\text{th}}$ Bessel function of the first kind. Explicit evaluation details can be found in \cref{sec:ja-evaluation}. Because the method relies only on commutators, it also extends to any basis $M_i$ where only the structure constants $[M_i, M_j] = c_{ijk} M_k$, state overlaps $\bra{\psi} M_i \ket{\psi}$, and trace overlaps $\tr(M_i M_j)$ need to be computable. We study this simulator across a wide range of systems and find that the Liouvillian based simulator removes the coupling between truncation error and step size, provides speedups over systems with complex dynamics or many Hamiltonian terms, and exhibits quantifiable speedups for GPU acceleration.

Before we can discuss how propagations with the Liouvillian can improve upon existing techniques we first need to understand the failure points of Trotter-Suzuki formulas.
The first order Trotter formula decomposes the evolution of a Hamiltonian $H = \sum_{i = 1}^{L} h_i H_i$, where each $H_i$ is a Pauli string, for a small step size $dt$ into a sequence of Pauli rotations with a controllable error~\cite{lloyd1996universal,trotter1959product,suzuki1976generalized}
\begin{equation}
  e^{i H dt} O e^{-i H dt} = \left(e^{i h_1 H_1 dt} \cdots e^{i h_L H_L dt}\right) O \left(e^{-i h_1 H_1 dt} \cdots e^{-i h_L H_L dt}\right) + \cO(dt^2).
\end{equation}
Better bounds on the error expression, which scale as $\cO(t \cdot dt^p)$ for a $p^{\text{th}}$ order formula, along with definitions of higher-order formulas can be found in Suzuki~\cite{suzuki1991general} and Childs et al.~\cite{childs2021theory}. The action of each rotation on a stored operator $O = \sum_k c_k P_k$ in the Pauli basis can then be tracked term by term via the fundamental action
\begin{equation}
  e^{i H_i \theta} P_k e^{-i H_i \theta} = \cos(2 \theta) P_k + i \sin(2 \theta) H_i P_k,
  \label{eq:rotation_output}
\end{equation}
for $[H_i, P_k] \neq 0$. If $[H_i, P_k] = 0$ then the rotation does nothing to that term.
One can then repeat this action $t / dt$ times to simulate the dynamics for time $t$. Choosing a step size $dt$ to reach the dynamics in a reasonable number of rotations while keeping the error small is the central problem for implementing Trotter simulations and is incredibly challenging. Many rigorous bounds for generic systems tend to require $dt$ orders of magnitude smaller than the minimal empirical estimates observed~\cite{babbush2015chemical,poulin2015trotter,reiher2016elucidating,childs2018toward,childs2021theory,schubert2023trotter,maxwell2026practical}.

\begin{figure}[!htbp]
  \centering
  \includegraphics[width=\linewidth]{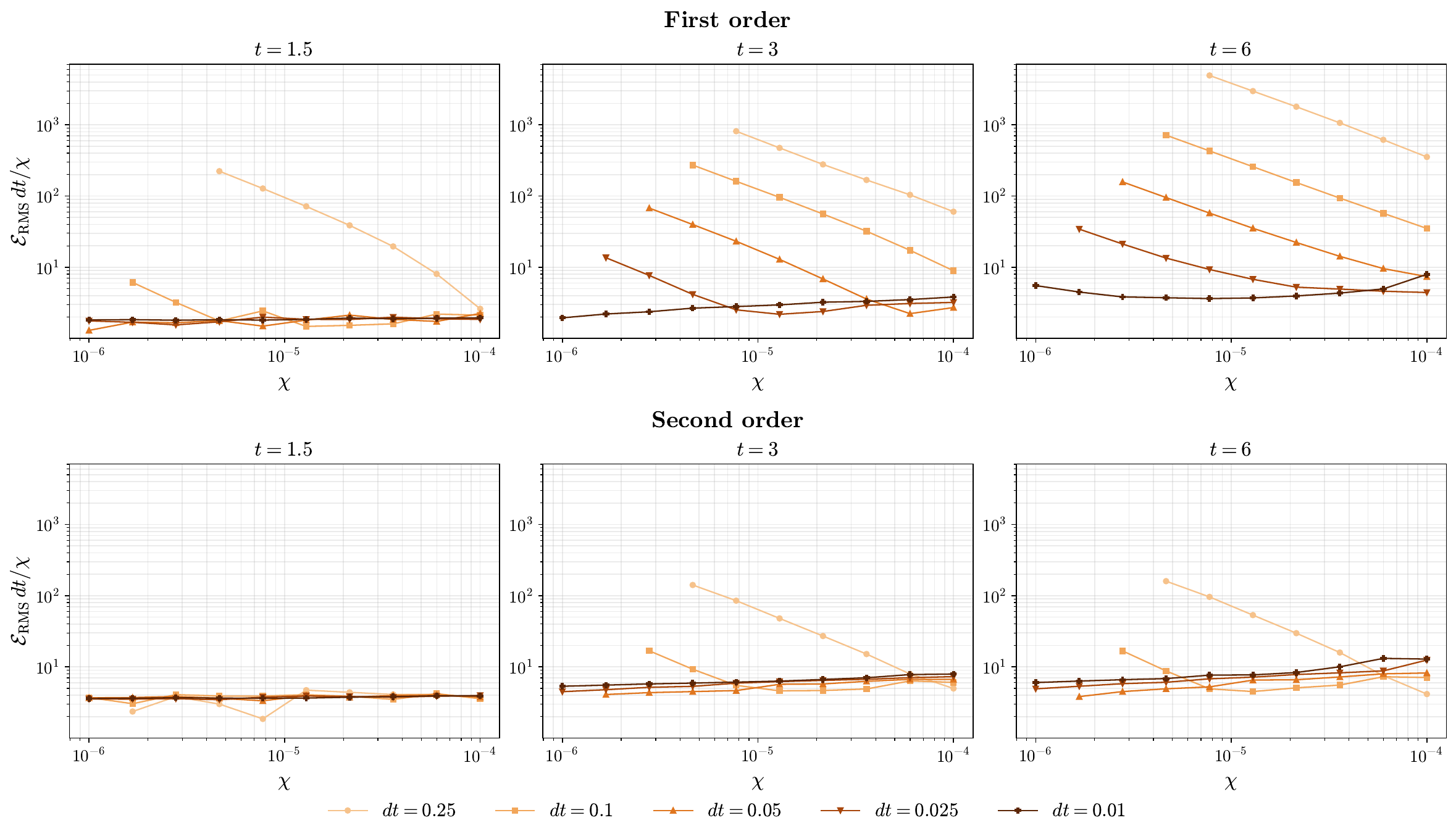}
  \caption{The ratio of the observed RMS error $\mathcal{E}_{\rm RMS}$ to the heuristic truncation error $\chi / dt$. Flat lines indicate a truncation limited error and lines that decrease as $\chi$ increases indicate Trotter error limited step sizes. }
  \label{fig:heisenberg_1d_collapse}
\end{figure}

This issue of choosing a step size is further complicated by the coupling of $dt$ to the truncation error via the cutoff parameter $\chi$. If the second term produced by a rotation in \cref{eq:rotation_output} creates a new term with magnitude less than $\chi$, then it is typically dropped from the propagation. One can also truncate based on the number of non-trivial Pauli operators in the new contribution but this method often works in tandem with coefficient based truncations~\cite{angrisani2025classically,miller2025majorana}, so we focus exclusively on coefficient truncation for simplicity. Coefficient truncation in Trotter formulas therefore leads to the following heuristic ratio
\begin{equation}
  \abs{i c_k \sin(2 h_i dt)} \le 2 \abs{c_k h_i} dt \le \chi \implies 2 \abs{c_k h_i} \le \frac{\chi}{dt},
  \label{eq:chi_over_dt}
\end{equation}
which is observed to dictate the error in truncation limited propagations, see \cref{fig:heisenberg_1d_collapse} or the discussion after Equation 7 in Begušić and Chan~\cite{beguvsic2025real}. This expression introduces the fundamental tradeoff that a practitioner must navigate when tuning a Pauli propagation simulation: Trotter accrues an algorithmic error proportional to $dt^p$ while the truncation method accumulates error that scales as $1/dt$, leaving a narrow window that optimally balances the two for a given value of $\chi$. This can be seen clearly in the leftmost column of \cref{fig:heisenberg_1d_strings_cutoff}, where the choice of $dt$ that leads to the lowest error depends on $\chi$.

The Liouvillian largely solves the problem of coupled accuracy parameters by providing stronger guarantees on the accuracy of the approximation to the exact dynamics. The Jacobi-Anger expansion that we base our simulator on was first developed by Jacobi in the 1830s, according to Watson~\cite{watson1944treatise}, and has been used in a variety of settings, including Chebyshev propagation of wavefunctions~\cite{talezer1984accurate}, the kernel polynomial method~\cite{weisse2006kernel}, quantum algorithms for Hamiltonian simulation~\cite{low2019hamiltonian,gilyen2019quantum}, as well as density matrix evolutions~\cite{mazzi2011dimensional}. Despite plenty of applications of this approximation to quantum dynamics we were unable to find a specific application to sparse Pauli propagation methods in the literature. When the approximation is applied to the propagator $e^{i H t}$ it was shown in Lemma 59 of~\cite{gilyen2019quantum} that truncating the series to a polynomial $P_{\mathrm{JA}}$ of degree $D \in \cO\big(\Lambda t + \ln(1/\varepsilon) / \ln(e + \frac{1}{\Lambda t} \ln(1/\varepsilon))\big) \subset \cO(\Lambda t + \ln(1/\varepsilon))$ is sufficient to provide a spectral norm bound $\norm{e^{i H t} - P_{\mathrm{JA}}(H)} \le \varepsilon$. When applied to the Liouvillian superoperator the error mechanisms do not port over directly, but we show in \cref{thm:ja-error} that using the same $D$ as the unitary case is sufficient to guarantee the following two inequalities
\begin{equation}
  \begin{aligned}
    \norm{O(t) - \PJA(\cL) \circ O}_2 &\le \varepsilon \norm{O}_2, \\
    \abs{\tr(M O(t)) - \tr(M \PJA(\cL) \circ O)} &\le \varepsilon \norm{O}_2 \norm{M}_2.
  \end{aligned}
\end{equation}
To satisfy a spectral norm guarantee $\norm{O(t) - \PJA(\cL) \circ O} \le \varepsilon$ we show in Corollary~\ref{cor:ja-spectral-norm} that $D \in \cO(\Lambda t + \ln(1/\varepsilon) + n)$ is sufficient, where $n$ is the number of qubits being simulated. The mild dependence of the degree on $\varepsilon$ means that for all of our simulations we were able to set $\varepsilon = 10^{-10}$ with a minimal change in the number of commutators used, at most an additive contribution of around 30 to 60 to $D$. This decoupling of the algorithmic error $\varepsilon$ from the truncation error reduces Trotter's two accuracy parameters to one and saves the practitioner from having to determine where the narrow valley of optimality for $dt$ may lie. The advantages of not requiring any tuning can be seen in our studies of the Heisenberg model in \cref{sec:heisenberg}. For this model we expect Trotter simulations to perform particularly well. On the 1D Heisenberg model at $t = 1.5$, no Trotter configuration we ran with Monoprop~\cite{miller2026monoprop} is both faster and more accurate than the untuned Liouvillian at the smallest cutoff it completes. The five that are more accurate take 1.7 to 3.5 times longer, and the two that are faster have 2.7 and 5.3 times higher error $\Erms$ (\cref{eq:rms_error_definition}). Further, the Liouvillian is able to provide lower errors than at least 3 out of 5 step sizes at the largest simulation times $t$ and lowest cutoffs $\chi$ studied for both 1D and 2D lattices. Choosing a wrong step size, either too large or too small, would reduce any advantage Trotter may provide.

Although the ease of tuning is a significant practical benefit, a primary advantage of the Liouvillian method is an increased efficiency in simulating complex systems. A rough heuristic to compare the expected performance of the two can be seen as follows. The largest contribution to the degree $D$ across our simulations is the $\Lambda t$ term. The degree dictates the number of commutators that we need to compute, and since the commutator involves all terms of $H$ the analogous quantity for Trotter implementations is the number of Trotter steps $t / dt$. The most rigorous bounds on the number of steps needed scale as $\cO(\alpha_{\mathrm{comm}}^{1/p} t^{1 + 1/p} / \varepsilon^{1/p})$, where $\alpha_{\mathrm{comm}}$ is the order-dependent commutator structure of the formula given by Childs et al.~\cite{childs2021theory}. For example, a first order formula has $\alpha_{\mathrm{comm}} = \frac{1}{2} \sum_{i = 1}^{L - 1} \norm{\sum_{j = i + 1}^{L} h_i h_j [H_i, H_j]}$,
although we will use the standard triangle inequality upper bound
\begin{equation}
  \acomm = \frac{1}{2} \sum_{i = 1}^{L} \sum_{j > i} \abs{h_i h_j} \norm{[H_i, H_j]},
\end{equation}
which for Pauli strings essentially counts the number of anticommuting pairs. Looking at the ratio of the number of first order Trotter steps to the degree of the Liouvillian polynomial (while dropping the additive $\log(1/\varepsilon)$ term) we would arrive at
\begin{equation}
  \frac{\acomm t^2}{\varepsilon \Lambda t} = \frac{\acomm}{\Lambda^2} \cdot \frac{\Lambda t}{\varepsilon},
  \label{eq:trotter-liouv-theory-ratio}
\end{equation}
where we measure the ratio in terms of the unitless time $\Lambda t$. The Liouvillian should therefore perform best when this ratio is largest, which we expect to occur in systems that have all-to-all connectivity with little structure, such as quantum chemistry~\cite{babbush2015chemical} and the Sachdev-Ye-Kitaev (SYK) model~\cite{sachdev1993gapless,chen2026trotter}.

\begin{figure}[!htbp]
  \centering
  \includegraphics[width=\linewidth]{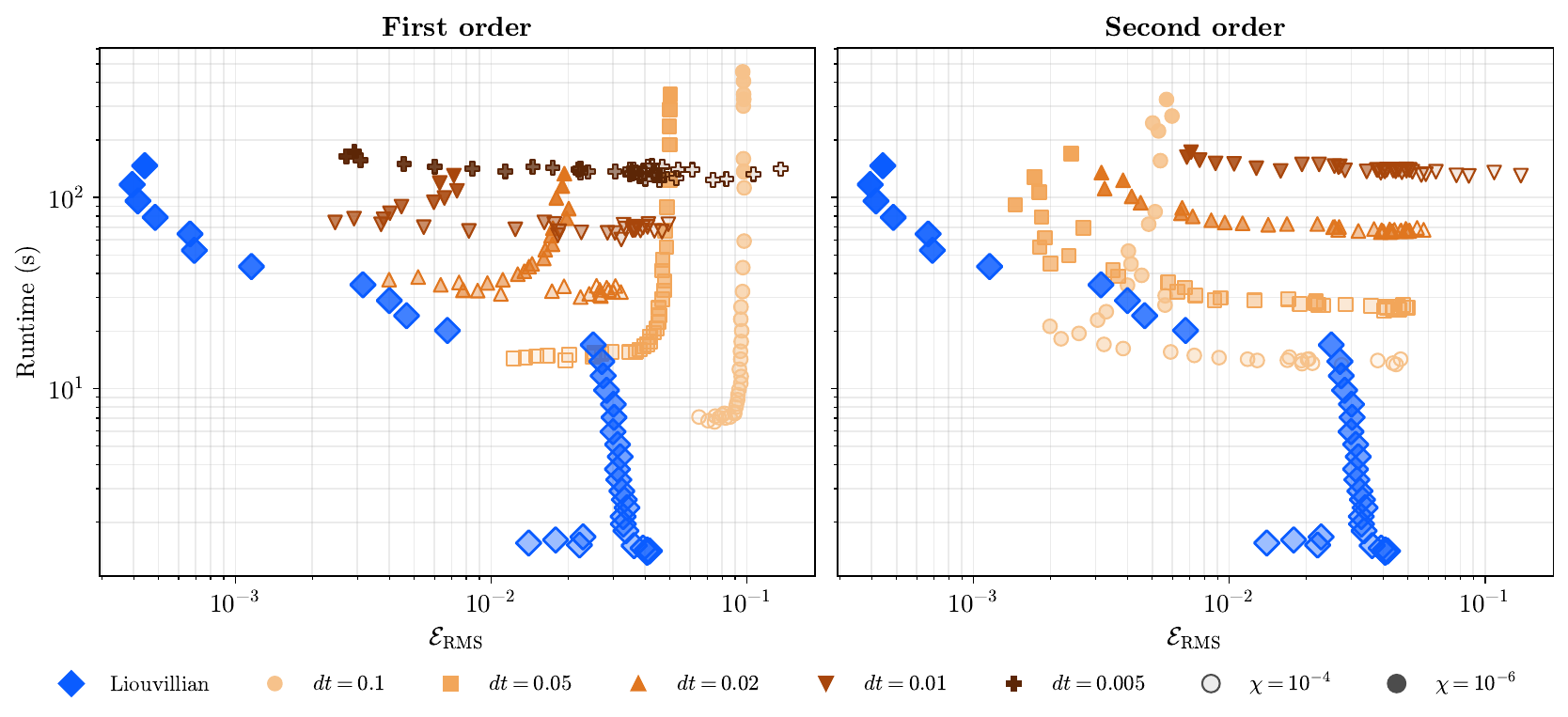}
  \caption{Runtime against RMS error $\cal{E}_{\rm RMS}$ for Methane at $t = 1.5$ with one point per cutoff $\chi$.}
  \label{fig:methane_single_cost}
\end{figure}

\begin{figure}[!htbp]
  \centering
  \includegraphics[width=\linewidth]{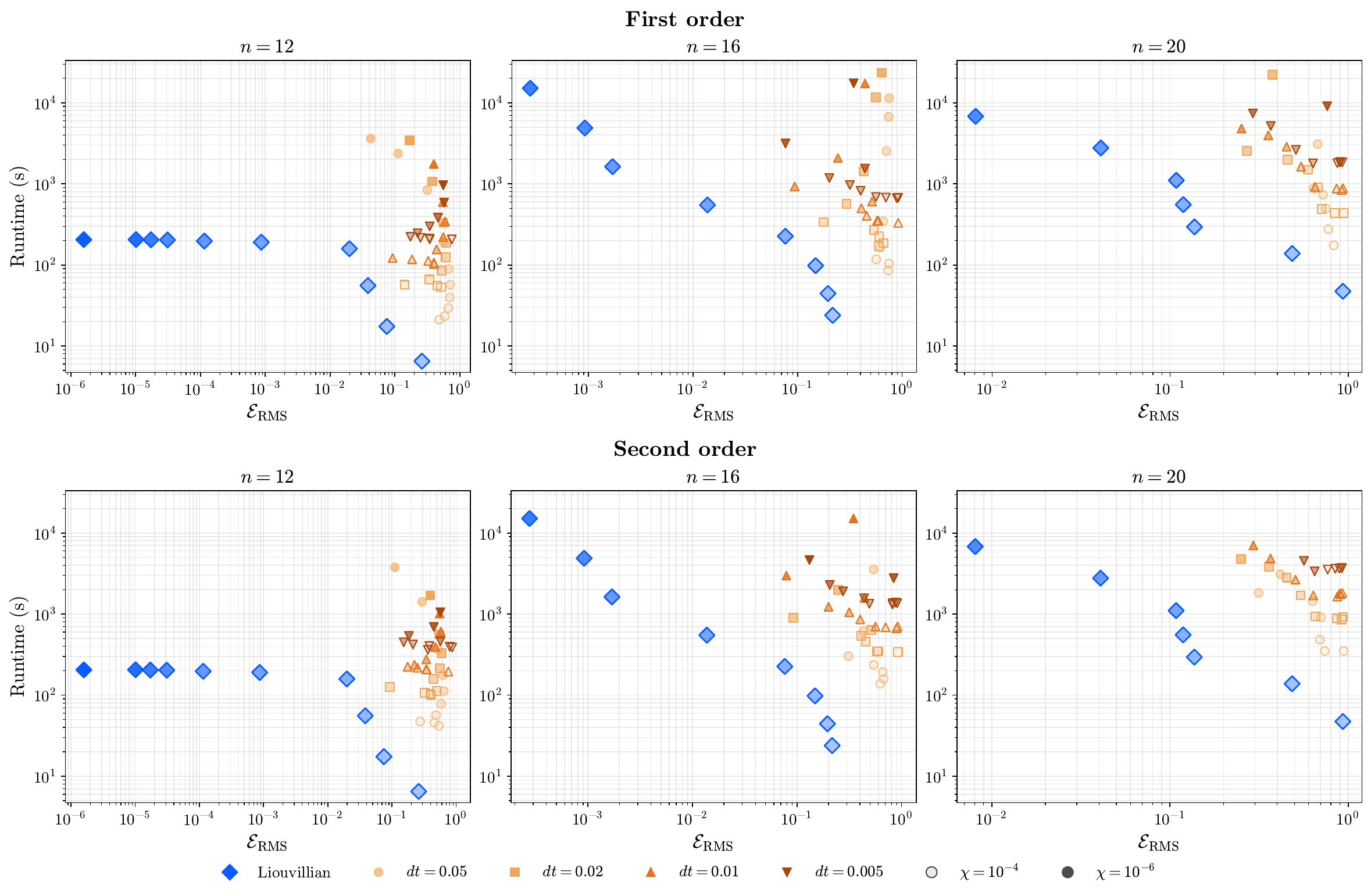}
  \caption{Runtime against RMS error $\cal{E}_{\rm RMS}$ for the SYK model at $n = 12$, 16 and 20 with one point per cutoff.}
  \label{fig:syk_single_cost}
\end{figure}

The cost ratio above suggests that the Liouvillian should benefit most as $\acomm / \Lambda^2$ grows, which we study through a choice of systems with a wide range of structure. \Cref{tab:commutator_counts} summarizes the relevant system parameters together with the error and runtime ratios of Trotter to the Liouvillian, collected across a range of step sizes at the smallest truncation cutoff each simulator completed. The ratio $\acomm / \Lambda^2$ is a rough indicator of performance, and the observed error tracks it most closely. Runtime is harder to read from the table, since each range includes step sizes with very large errors; the fairer comparison is runtime at fixed error, shown for each system in \cref{fig:heisenberg_1d_times_cost}, \cref{fig:heisenberg_2d_single_cost}, \cref{fig:methane_single_cost}, \cref{fig:lih_single_cost} and \cref{fig:syk_single_cost}. These plots also tend to follow the heuristic, with the clearest benefits in the least structured systems, and for chemistry the runtime advantage is largest at large $\chi$, outside the table's range. The error metric we use for these comparisons is defined in \cref{eq:error_definition} and \cref{eq:rms_error_definition}.

The second factor in \cref{eq:trotter-liouv-theory-ratio}, $(\Lambda t) / \varepsilon$, grows as $\varepsilon \to 0$ and as $\Lambda t \to \infty$, providing two limits in which we expect the Liouvillian to perform best. We study the $\varepsilon \to 0$ limit indirectly through the truncation cutoff $\chi$ as our measured errors are dominated more by truncation than by algorithmic error. We look at two decades of truncation cutoff $\chi$, specifically $10^{-4}$ to $10^{-6}$, which increases confidence in our implementations and provides a clear numerical picture of the truncation performance of the Liouvillian. This choice comes at the cost of our ability to study the large $t$ limit. The H100 we used to simulate the Liouvillian is limited to 80 GB of device memory, which was restrictive to lower values of $t$ at the smallest cutoffs we simulated. We were able to cover a small range of $t$ with the Heisenberg models, at $t = 1.5$, 3.0 and 6.0 in 1D and $t = 1.5$ and 3.0 in 2D. Across these times in 1D the Liouvillian gains on every fixed step size, indicating that the optimal $dt$ changes with $t$, and in 2D we observe a smaller version of the same effect (\cref{fig:heisenberg_1d_times_cost} and \cref{fig:heisenberg_2d_single_cost}). We discuss how the device memory limit could be alleviated in \cref{sec:conclusion}.

\begin{table}[!htbp]
  \footnotesize
  \setlength{\tabcolsep}{2.5pt}
  \begin{tabular}{lrrrrrrrccccc}
    \toprule
    \multirow{2}{*}{\textbf{System}} & \multirow{2}{*}{\textbf{Terms $L$}} & \multirow{2}{*}{$\acomm$} & \multirow{2}{*}{$\Lambda$} & \multirow{2}{*}{$\frac{\acomm}{\Lambda^2}$} & \multirow{2}{*}{$t$} & \multirow{2}{*}{$\chi$} & \multirow{2}{*}{$D$} & \multirow{2}{*}{\makecell{\textbf{Trotter steps}\\ $t / dt$}} & \multicolumn{4}{c}{\textbf{Trotter to Liouvillian Ratios}} \\
    \cmidrule(l){10-13}
    & & & & & & & & & \makecell{Error\\ $p = 1$} & \makecell{Error\\ $p = 2$} & \makecell{Runtime\\ $p = 1$} & \makecell{Runtime\\ $p = 2$} \\
    \midrule
    $8 \times 8$ Heisenberg & 400 & 1,976 & 368 & 0.015 & 3.0 & $2.8 \times 10^{-6}$ & 1,152 & 60--1,200 & 0.73--4.4 & 0.30--17 & 0.25--10 & 0.21--3.3 \\
    1D Heisenberg & 93 & 178 & 81.0 & 0.027 & 6.0 & $7.7 \times 10^{-6}$ & 521 & 24--600 & 2.9--157 & 0.39--6.1 & 0.18--1.9 & 0.12--1.4 \\
    Lithium Hydride & 77,954 & 1,403 & 189 & 0.039 & 1.5 & $1.0 \times 10^{-6}$ & 317 & 15--150 & 0.96--1.5 & 0.76--1.1 & 3.4--16 & 3.9--11 \\
    Methane & 6,915 & 326 & 66.3 & 0.074 & 1.5 & $1.0 \times 10^{-6}$ & 124 & 15--300 & 6.6--218 & 5.4--16 & 0.89--3.1 & 0.92--2.2 \\
    SYK, $n = 20$ & 91,390 & 623,880 & 51.5 & 235 & 1.5 & $4.6 \times 10^{-6}$ & 98 & 30--300 & 33--45 & 45--70 & 0.37--0.76 & 0.46--0.71 \\
    \bottomrule
  \end{tabular}
  \caption{
    A collection of error and runtime ratios at the lowest values of truncation cutoff $\chi$ completed for each simulator at the largest values of $t$ studied. Rows are ordered from smallest to largest according to the heuristic ratio $\widetilde{\alpha}_{\rm comm} / \Lambda^2$. Error and runtime ratios are presented as the maximum and minimum ratios observed across the step sizes we studied, given by $t / dt$, and do not necessarily correspond to the smallest or largest step sizes. Data is presented for both first order ($p = 1$) and second order ($p = 2$) Trotter.
  }
  \label{tab:commutator_counts}
\end{table}

By organizing the work around the Liouvillian superoperator $\cL$ we find further advantages during implementation, as commutators have a more natural parallel structure than whole Trotter steps. A Trotter step consists of a sequence of rotations, $e^{i h_1 H_1 dt} \cdots e^{i h_L H_L dt}$ for first order, and each one can be parallelized individually via linearity, as expressed in \cref{eq:rotation_output}. For commutators we could parallelize over the Hamiltonian as well, assigning a single thread to each pair $(H_i, O_j)$ of
\begin{equation}
  [H, O] = \sum_{i, j} h_i c_j [H_i, O_j].
\end{equation}
For practical reasons it is advantageous to assign to each thread the entire commutator $[H, O_j]$, as threads can be synchronized more efficiently; see \cref{sec:gpu-architecture} for details on our GPU implementation. To measure how efficiently commutators are processed we divide the largest number of strings held during a simulation by its runtime, giving a throughput in strings per second. Moving our Liouvillian from 64 CPU threads to an H100 raises this throughput by 13.8 and 21.3 times for the 1D and 2D Heisenberg models, see \cref{tab:throughput_ratios}. Multiplying the throughput by the number of ``interactions'' with $H$, meaning a commutator for the Liouvillian or a full Trotter step, measures how many strings each method processes per unit of work and gives a descriptive model for the runtime of a simulation, see \cref{eq:runtime-prediction} and \cref{fig:runtime_prediction}. Per interaction, the Liouvillian on an H100 has 1.5 to 6.2 times the throughput of Monoprop, see \cref{tab:pass_costs}, indicating it is more efficient than the best CPU-based Trotter implementations.

The GPU acceleration we observe for commutators does not appear to directly transfer to Trotter rotations. We provide an analysis in \cref{sec:gpu-trotter} using a decomposition into fixed and variable costs. We perform this analysis using cuPauliProp, NVIDIA's GPU implementation~\cite{bayraktar2023cuquantumsdkhighperformancelibrary}, on an H100 using data from simulations of the one- and two-dimensional Heisenberg models and Methane. We provide further data in \cref{sec:gpu-comparison} and a comparison with BlueQubit, the only other GPU Pauli propagation simulator we found in the literature, in \cref{sec:gpu-kicked} using their simulation of IBM's 127-qubit kicked Ising circuit~\cite{Mazumder2026BenchmarkingZeroSetup}. This benchmark exhibits heavy truncation effects, and we do not observe significant throughput advantages for either GPU method compared to Monoprop. Overall, outside of the BlueQubit experiment, we observe throughput advantages in only a single system we simulated, the 1D Heisenberg model, and every other system exhibits GPU slowdowns both in terms of real runtime and throughput, with runtimes up to 12.3 times longer. The throughput advantage observed on the 1D Heisenberg model is a 6\% improvement found after maximizing over all simulations taken. When comparing simulations at the same configurations, we find that most throughput advantages are achieved whenever large truncation effects occur and the final operator size is significantly smaller than the peak number of strings observed, which reduces the runtime. The CPU implementation we used does not remove strings during truncation, meaning the results appear to be attributable to algorithmic choices more so than GPU acceleration. It is unclear if these performance gaps are fundamental but we speculate that the anticommutation indices used in high performance Trotter implementations may be difficult to engineer on GPUs.

We now describe the hardware and metrics we use to compare methods across these systems. For Trotter we primarily used Monoprop version 0.9.2 on an exclusive CPU node containing two AMD EPYC 7502 processors with 256 GB of shared RAM. To run Trotter on a GPU we used cuPauliProp from version 26.6.0 of NVIDIA's cuQuantum library running on a single H100 with 80 GB of device memory. For the Liouvillian we used the same H100 for all of our data but include a comparison to a multi-threaded CPU implementation and a multi-GPU comparison in \cref{sec:gpu-liouvillian}. To understand truncation error across a wide variety of systems, some beyond the capabilities of exact state vector simulations, we introduce a single metric based on the relative change of the time independent quantity $\tr(H O(t)) = \tr(H O)$. Letting $\tilde{O}(t)$ denote an arbitrary approximation to $O(t)$, we define
\begin{equation}
  \mathcal{E}(t) := \frac{\tr(H \tilde{O}(t)) - \tr(H O)}{\tr(H O)},
  \label{eq:error_definition}
\end{equation}
which crucially does not require an exact reference to compute. Any deviation in this quantity from zero arises from algorithmic error or truncation error as the exact evolution $O(t)$ yields $\mathcal{E}(t) = 0$. As propagation signals tend to be highly oscillatory, we take the root mean square over $K$ measured times
\begin{equation}
  \Erms = \sqrt{\frac{1}{K} \sum_{k = 1}^{K} \mathcal{E}(t_k)^2}
  \label{eq:rms_error_definition}
\end{equation}
to create a single error number. This error metric is not perfect: it does not capture errors in directions other than $H$, requires $\tr(H O) \neq 0$, and does not capture state dependent effects. However, we find it is more than adequate for our purposes and comparisons with exact state vector references can be found in \cref{sec:exact-reference}. Our comparisons against exact references on the Heisenberg model show that the choice of state can determine which method is more accurate, and can therefore change some conclusions about Heisenberg models. In addition to this error metric we also compare the propagation methods on their wall clock runtime and the number of strings they store, which is a proxy for the memory used, therefore giving us a complete performance picture over space, time, and accuracy.

The rest of this paper presents the collected data for each model in three separate sections. This presentation is fairly regular to ease the comparisons between different physical models. \Cref{sec:heisenberg} contains information regarding both 1D and 2D Heisenberg models. \Cref{sec:chemistry} contains results regarding Methane and Lithium Hydride simulations. \Cref{sec:syk} studies the SYK model for values of $n$ from 8 to 20. Each of these sections typically contains a few key figures, starting with performance plots as a function of $\chi$, while plots of $\mathcal{E}(t)$ that give a sense of how each method behaves over time are collected in \cref{sec:time-series}. We then provide two interpretive figures of this data, one demonstrating the runtime as a function of error so the reader can get a sense of performance at fixed error and the other showing the ratio of the Trotter performance to the Liouvillian in a heatmap for ease of comparison. For each Hamiltonian our standard experiment was to run a simulation to $t = 1.5$ for a chosen observable, typically a bond between sites or the largest term in the Hamiltonian, and then track the error $\mathcal{E}(t)$ for log spaced values of $\chi$ between $10^{-4}$ and $10^{-6}$. We chose these values as they are frequently the limits for very coarse Pauli propagation experiments and very accurate ones respectively. For Trotter we typically ran exploratory simulations around $dt = 0.01$ and adjusted step sizes up or down based on the runtime and errors that were observed. Different systems resulted in different tunings, but one consistency we did achieve is that for most systems the Trotter simulations studied contain a similar number of strings as the Liouvillian simulations. After comparisons across Hamiltonians we study the performance differences when moving from CPU to GPU for both Trotter and Liouvillian methods in \cref{sec:gpu}. Finally, we conclude in \cref{sec:conclusion}. The appendices provide further technical details on our evaluation methods in \cref{sec:ja-evaluation}, implementation information in \cref{sec:gpu-architecture}, extra GPU data on Trotter in \cref{sec:gpu-comparison}, simulation data using exact state vector references in \cref{sec:exact-reference}, and the time series of the error $\mathcal{E}(t)$ in \cref{sec:time-series}.

\section{Heisenberg Model}
\label{sec:heisenberg}

The Heisenberg model is a local lattice model that is designed to capture quantum mechanical effects of spin in magnetic materials. Each spin is placed on a grid point and nearest neighbors are coupled via two qubit Pauli strings, with explicit parametrizations given in \cref{eq:heisenberg_1d} and \cref{eq:heisenberg_2d}. As these Hamiltonians are local we expect Trotter methods to perform particularly well here~\cite{childs2018toward,childs2021theory}. There is evidence that for fermionic models locality can clearly advantage Trotter methods, leading them to outperform other simulation techniques for quantum computers~\cite{schubert2023trotter,su2021nearlytight}. We observe the benefits of locality here as well, with Trotter performing better relative to the Liouvillian for both Heisenberg models compared to chemistry. Looking just at Heisenberg models we also observe better relative performance for Trotter in one dimensional lattices than in two dimensions.

\subsection{1D Heisenberg}
\label{sec:1d-single}

The first model we studied in detail is the 1D Heisenberg model, which we parametrize as
\begin{equation}
  H = \sum_{i = 1}^{n - 1} J_x X_i X_{i + 1} + J_y Y_i Y_{i + 1} + J_z Z_i Z_{i + 1} + h \sum_{i = 1}^{n} Z_i.
  \label{eq:heisenberg_1d}
\end{equation}
This model is relatively simple with only nearest-neighbor connectivity but displays a phase transition for certain settings of $J_x$, $J_y$, and $J_z$. We chose a relatively simple setting with $J_x = J_y = J_z = 1$ and $h = 0.5$ on a chain of $n = 24$ sites, giving the Hamiltonian 93 terms with $\sum_i \abs{h_i} = 81$. The observable we propagated was a single edge $O = Z_{11} Z_{12}$ in the middle of the chain. One-dimensional chains are where tensor networks are expected to be strongest, and on 1D Fermi-Hubbard quench dynamics Hartnett et al.\ found Pauli and Majorana propagation less accurate than matrix product operators in every case they ran, though with an early CPU release of PauliPropagation.jl limited to four threads~\cite{hartnett2026fast}. Begušić and Chan~\cite{beguvsic2025real} found the two methods gave comparable answers for computing diffusion constants on a similar 1D model.

\begin{figure}[!htbp]
  \centering
  \includegraphics[width=\linewidth]{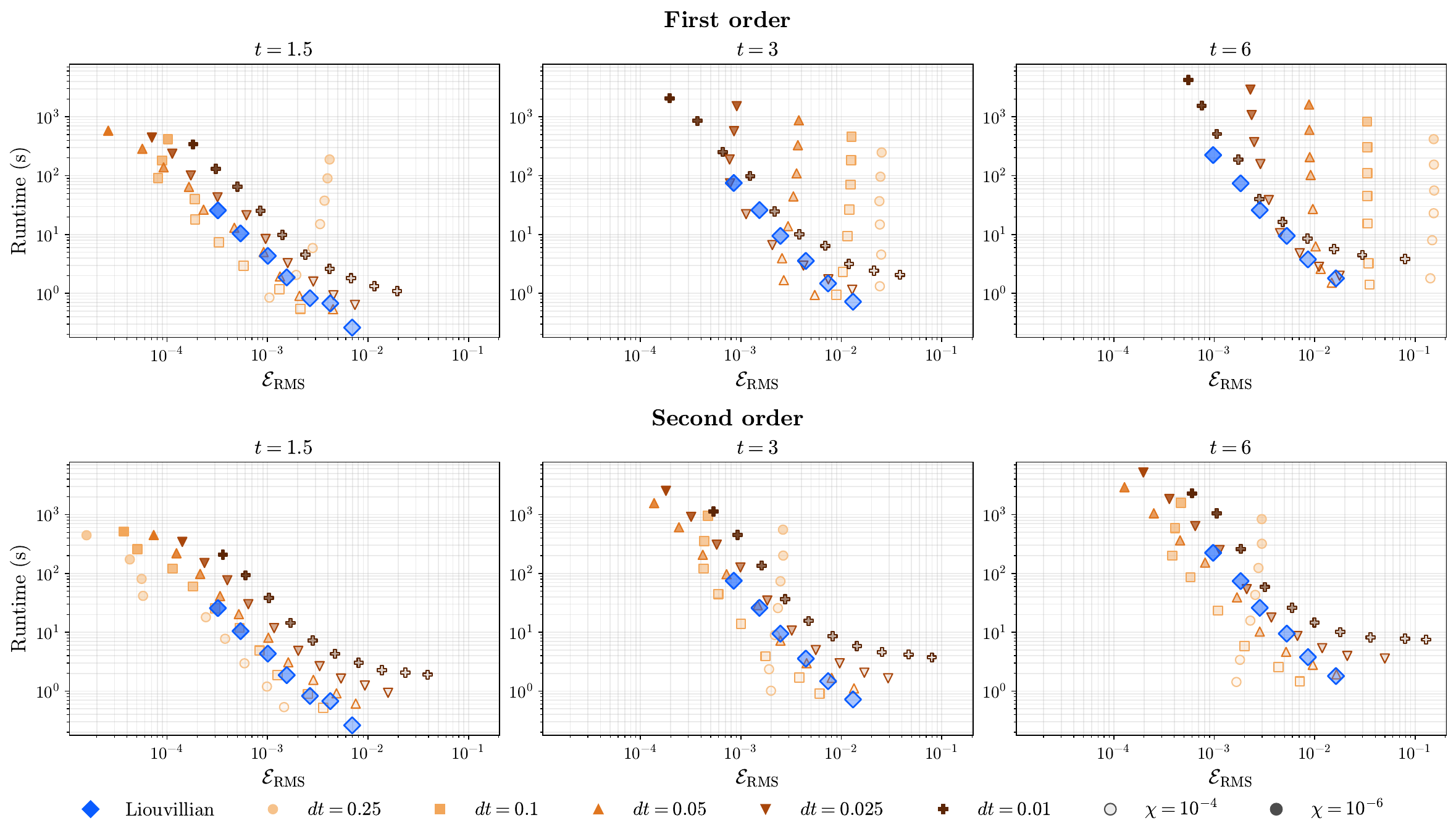}
  \caption{Runtime against RMS error $\cal{E}_{\rm RMS}$ for the 1D Heisenberg model at $t = 1.5$, 3 and 6 with one point per cutoff $\chi$.}
  \label{fig:heisenberg_1d_times_cost}
\end{figure}

To tune our simulators we used $\Lambda = \sum_i \abs{h_i} = 81$ and $\varepsilon = 10^{-10}$ for the Liouvillian, which yielded polynomials of degree $D = 140$, $265$ and about $520$ at $t = 1.5$, $3.0$, and $6.0$ respectively, and step sizes of $dt = 0.01$, $0.025$, $0.05$, $0.1$ and $0.25$ for Monoprop. These step sizes were determined by increasing $dt$ from a starting value of $dt = 0.01$ until Trotter error was clearly observed at $t = 1.5$. This is difficult to see directly in the raw $\mathcal{E}(t)$ plots and the $\chi$ performance figure but is most visible in \cref{fig:heisenberg_1d_collapse} and \cref{fig:heisenberg_1d_times_cost}. These larger values of $dt$ lead to lower truncation error through $\chi / dt$, which then leads to a larger number of strings held and memory limits are reached faster. At $t = 6.0$ we see that all but one of the step sizes we chose are primarily limited by step size error for first order Trotter, while second order has better error performance at this value of $t$. The largest step size we studied, $dt = 0.25$, reached a lowest cutoff of $\chi \approx 7 \times 10^{-6}$, and smaller values of $dt$ reached lower cutoffs. The Liouvillian began to run out of memory at the same value of $\chi$ as first order Trotter at $dt = 0.25$, due to the lower capacity of the H100 and slightly larger overhead per string of the Liouvillian.

\begin{figure}[!htbp]
  \centering
  \includegraphics[width=\linewidth]{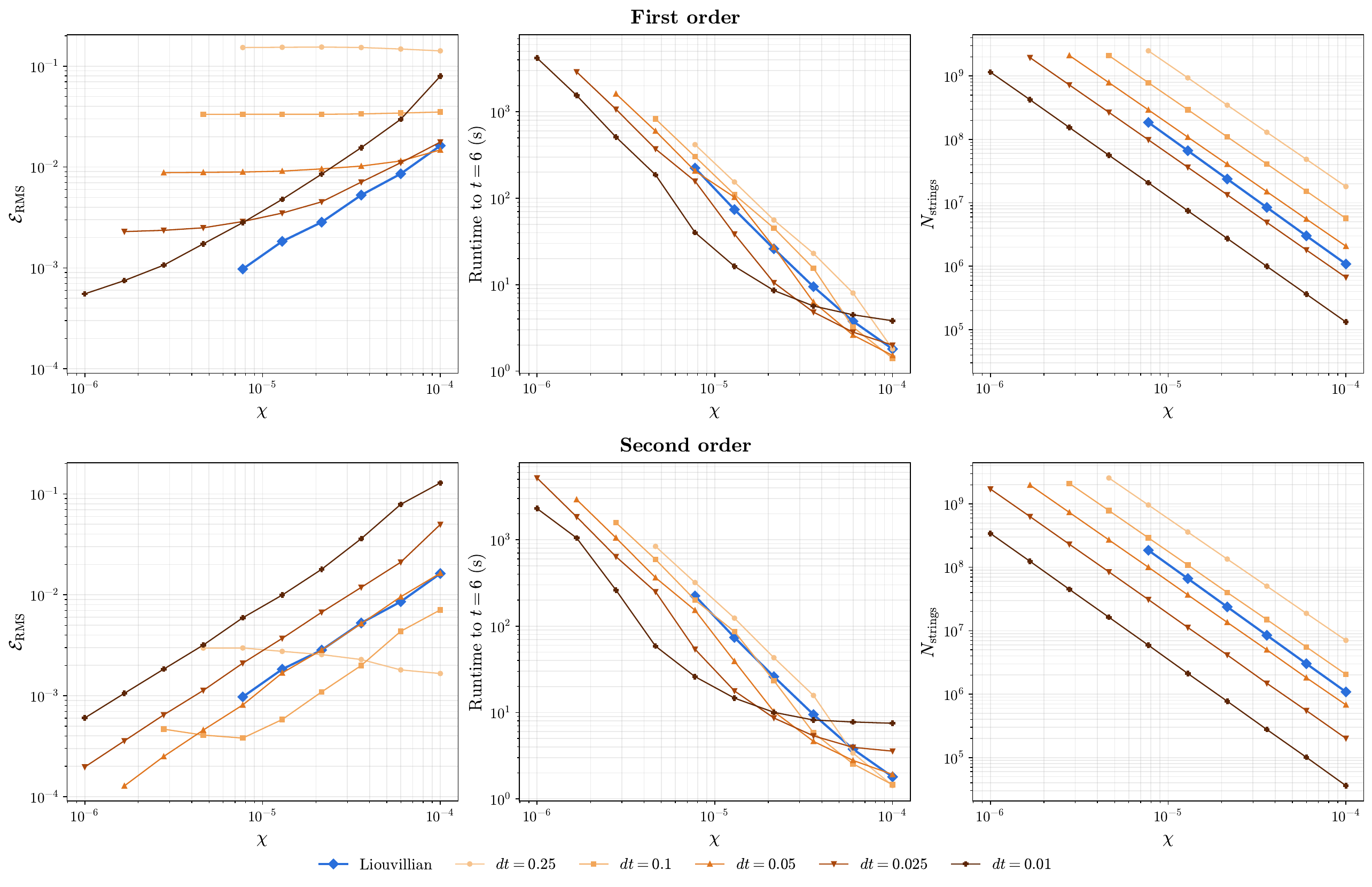}
  \caption{The RMS error $\cal{E}_{\rm RMS}$, runtime and peak number of strings as a function of $\chi$ for the 1D Heisenberg model up to $t = 6$.}
  \label{fig:heisenberg_1d_strings_cutoff}
\end{figure}

We also remind the reader that this system is one of the two simulations in total where cuPauliProp runs faster than Monoprop, which we analyze further in \cref{sec:gpu-trotter}. We note that the speedup advantages observed only appear for heavily truncation limited runs and are not significant enough to change any high level conclusions we draw between the Liouvillian and Trotter. We refer the reader to \cref{fig:heisenberg_1d_cupauliprop} for its runtimes relative to Monoprop and \cref{fig:heisenberg_1d_cupauliprop_cost} for a runtime versus error plot between cuPauliProp and our Liouvillian implementation. In addition to large truncation error these GPU improvements for Trotter also only appear at step sizes that are significantly limited by Trotter error and are not competitive with either better tuned Trotter methods or the Liouvillian. As a result we did not include this data as it would only clutter the presentation.

The time series data that can be found in \cref{fig:heisenberg_1d_single_drift} demonstrates that at later values of $t$ the largest step sizes are limited by significant algorithmic error, which is somewhat oscillatory. This Trotter error can also be observed in \cref{fig:heisenberg_1d_collapse} where it is clearest for first order at larger values of $t$. This plot compares the RMS error $\Erms$ to the heuristic truncation ratio $\chi / dt$. We find the ratio is remarkably predictive. For second order Trotter at $t = 1.5$ all step sizes have very close agreement across all values of $\chi$. As $t$ increases this ratio begins to break down for the largest step sizes, indicating we have found the step sizes that balance truncation and algorithmic errors at these values of $\chi$.

\begin{figure}[!htbp]
  \centering
  \includegraphics[width=\linewidth]{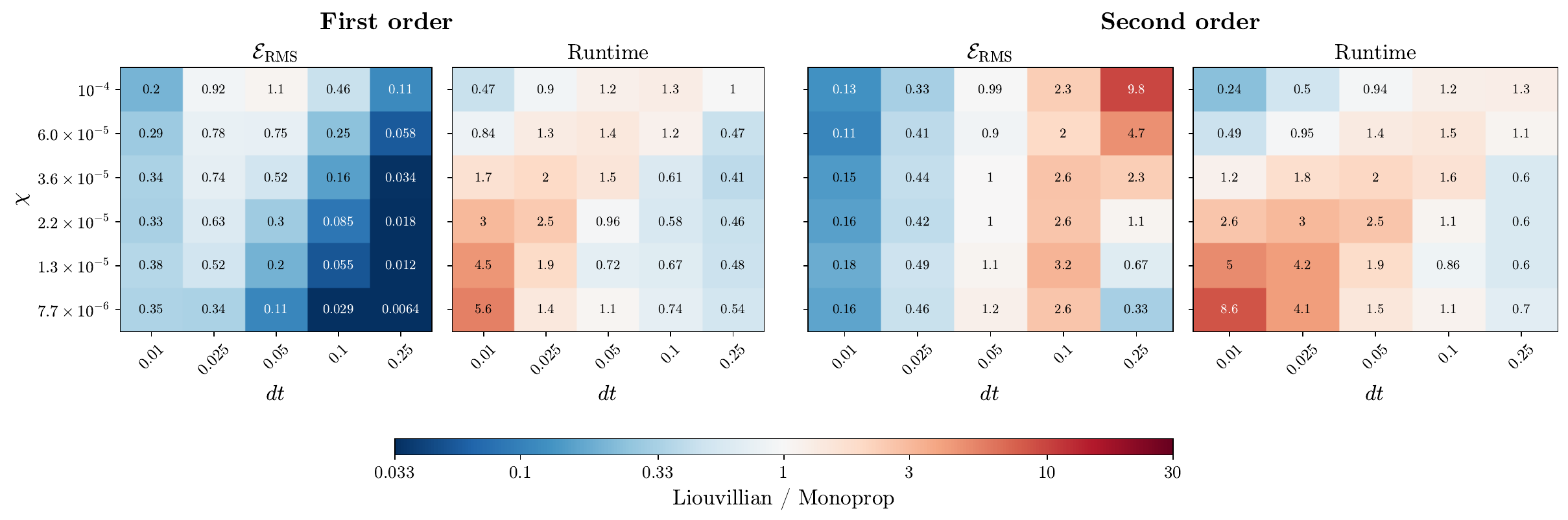}
  \caption{Ratios of the RMS error $\cal{E}_{\rm RMS}$ and runtime of the Liouvillian to Monoprop at equal $\chi$, first order on the left and second order on the right, for the 1D Heisenberg model at $t = 6$. Each row indicates a single value of $\chi$ and each column a Trotter step size. Blue cells favor the Liouvillian and red cells favor Monoprop.}
  \label{fig:heisenberg_1d_heatmaps}
\end{figure}

The performance plots with respect to $\chi$ in \cref{fig:heisenberg_1d_strings_cutoff} indicate one of the clear advantages of the Liouvillian. Without any tuning it is able to match the errors of the balanced step sizes that we obtained and can be seen clearly for first order Trotter. The comparison for first order may not be fair, however, as the plots include the data for $t = 6.0$. Similar behavior can be seen in the error plots for second order Trotter as well though, with the Liouvillian almost perfectly matching the error of $dt = 0.05$, the largest step size that is only truncation limited. This matching in error does not come at increased runtime or number of strings, where we observe the Liouvillian to be in the middle of the pack of all step sizes we studied at both orders. One interesting observation is that the runtime scaling with respect to $\chi$ in these limits also appears to be the same for the Liouvillian as Trotter, even though the two methods run on different hardware. This can be seen as roughly comparable throughput values of number of strings processed per second, which we analyze further in \cref{sec:gpu}.

The runtime performance at fixed error plots in \cref{fig:heisenberg_1d_times_cost} below demonstrate these arguments even more clearly. For $t = 1.5$ the Liouvillian is in the middle of many step sizes for first order and each of these becomes significantly worse as $t$ increases. At $t = 1.5$ the Liouvillian matches the performance of $dt = 0.05$. Naively assuming that Trotter error scales as $t \cdot dt$, we would expect it to match $dt = 0.025$ at $t = 3.0$. This is what we observe for the largest values of $\Erms$ but we note that this step size appears to become truncation bound at the lowest values of $\Erms$. This can be observed by an increase in runtime as $\chi$ decreases (indicated by the opacity) without a comparable decrease in error, leading to a vertical line. This demonstrates that the precise balancing between truncation and algorithmic errors cannot be predicted from the algorithmic errors alone and can be further seen in \cref{fig:heisenberg_1d_collapse}. For instance, taking a step size that is truncation bound at $\chi = 10^{-5}$ at $t = 1.5$ and halving it does not lead to a truncation bound step size at $t = 3.0$. Similar behavior can be seen for second order Trotter just delayed in $t$. Further, constant factors appear to benefit second order Trotter more and a few of the step sizes observed clearly outperform the Liouvillian.

The performance data collected in \cref{fig:heisenberg_1d_strings_cutoff} is presented as heatmaps in \cref{fig:heisenberg_1d_heatmaps}. The specific quantities shown are ratios between Monoprop and the Liouvillian for both $\Erms$ and runtime. This allows for a better visualization of the performance of Trotter across various step sizes, which form the columns of each grid. Blue cells indicate the Liouvillian is favored, red indicates Trotter, and the darkness of the color indicates the relative value of the ratio. Here the tuning becomes rather apparent in the second order error grid of \cref{fig:heisenberg_1d_heatmaps}, where $dt = 0.1$ favors Trotter at every cutoff, $dt = 0.05$ is roughly even, and the smaller step sizes favor the Liouvillian, as does $dt = 0.25$ at the smallest cutoffs. Comparing with the shorter times in \cref{fig:heisenberg_1d_times_cost}, the Liouvillian appears to perform more favorably in accuracy as $t$ increases, most noticeably for first order. Which one of these metrics is more important depends on the specific application that propagation is being used for.

\subsection{2D Heisenberg}
\label{sec:2d-single}

\begin{figure}[!htbp]
  \centering
  \includegraphics[width=\linewidth]{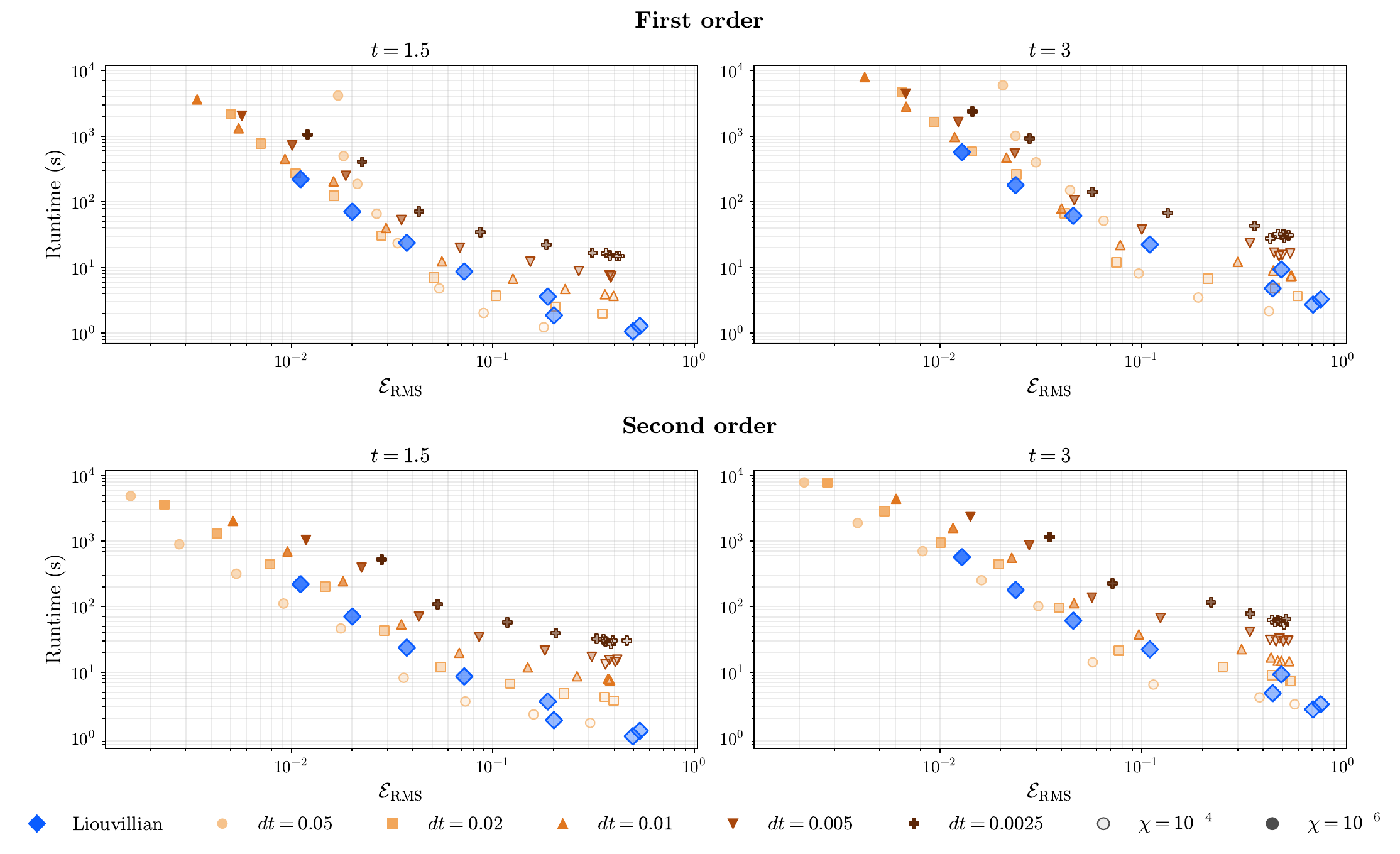}
  \caption{Runtime against RMS error $\cal{E}_{\rm RMS}$ for the 2D Heisenberg model at $t = 1.5$ and 3 with one point per cutoff $\chi$.}
  \label{fig:heisenberg_2d_single_cost}
\end{figure}

The second model we studied is the same Heisenberg model on an open $8 \times 8$ square lattice of $n = 64$ sites,
\begin{equation}
  H = \sum_{\langle i, j \rangle} J_x X_i X_j + J_y Y_i Y_j + J_z Z_i Z_j + h \sum_{i = 1}^{n} Z_i,
  \label{eq:heisenberg_2d}
\end{equation}
where $\langle i, j \rangle$ runs over the 112 nearest-neighbor bonds of the lattice. We kept the couplings of the 1D case, $J_x = J_y = J_z = 1$ and $h = 0.5$, and the Hamiltonian has 400 terms with $\sum_i \abs{h_i} = 368$. As each site now interacts with 4 neighbors instead of 2, we expect more complicated dynamics and the Liouvillian to be slightly more favored here than in 1D. This is roughly what we observe with the Liouvillian more closely matching the best Trotter step sizes we studied in the runtime versus error performance plots in \cref{fig:heisenberg_2d_single_cost}.

\begin{figure}[!htbp]
  \centering
  \includegraphics[width=\linewidth]{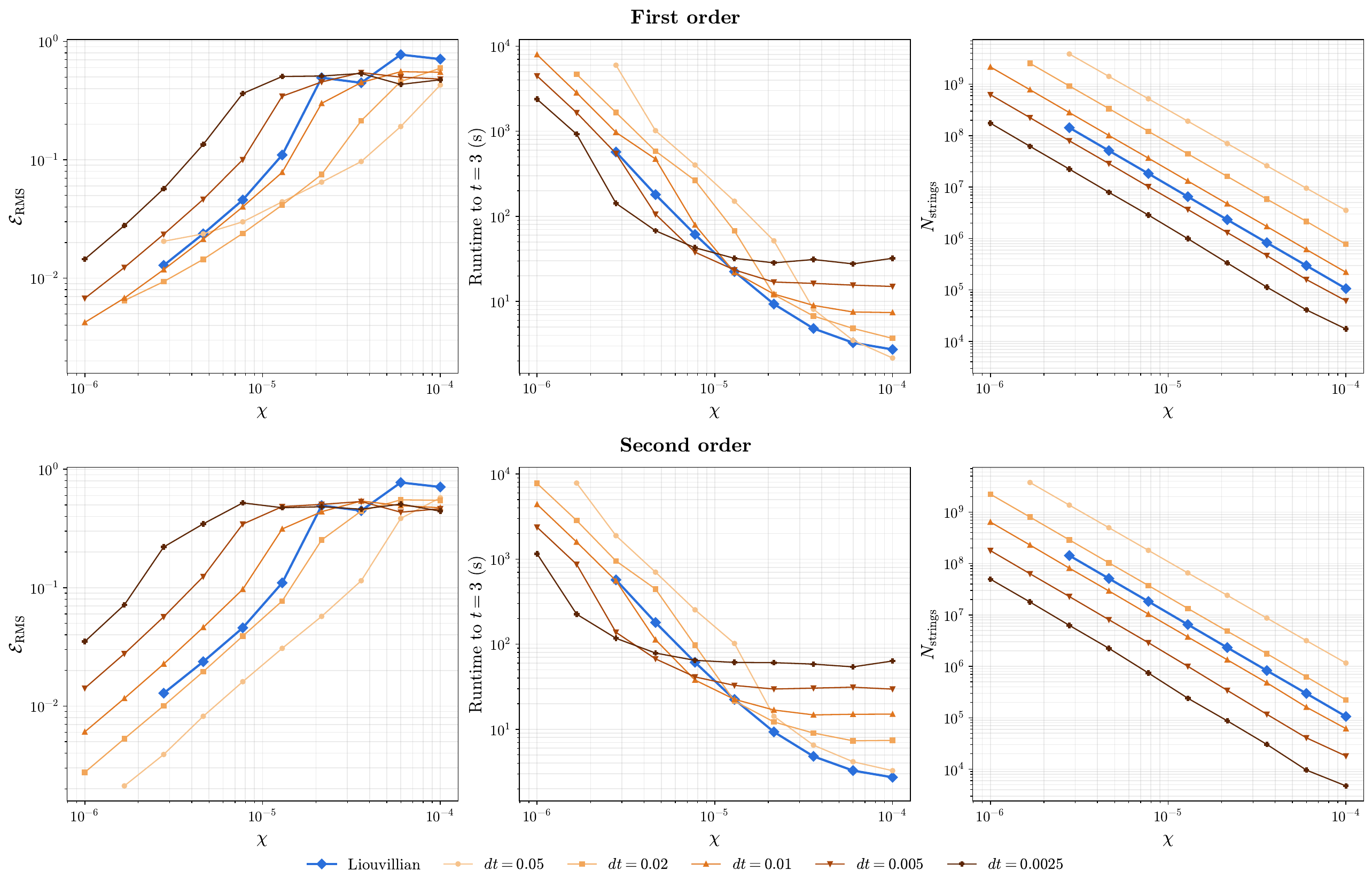}
  \caption{The RMS error $\cal{E}_{\rm RMS}$, runtime, and peak number of strings as a function of $\chi$ for the 2D Heisenberg model up to $t = 3$.}
  \label{fig:heisenberg_2d_strings_cutoff}
\end{figure}

For this model we only studied evolutions up to time $t = 3.0$ in two batches, one for $t = 1.5$ and one for $t = 3.0$. The time series results of \cref{fig:heisenberg_2d_single_drift} and the $\chi$ dependency plots in \cref{fig:heisenberg_2d_strings_cutoff} are presented for the $t = 3.0$ data. The observable that we used is a single edge between sites $O = Z_{27} Z_{28}$, where sites are numbered increasing left to right starting from the bottom left corner. For the Liouvillian we found $\Lambda = \sum_i \abs{h_i} = 368$ to be sufficient and used the standard setting of $\varepsilon = 10^{-10}$, yielding polynomials of degree $D = 581$ and $1152$ at the two times. For Monoprop we started with a step size of $dt = 0.01$ and increased until $dt = 0.05$ where we began to run out of memory, due to too small a value of $\chi / dt$. We then obtained a few more accurate step sizes by reducing $dt = 0.01$ by factors of 2 to obtain $dt = 0.005$ and $dt = 0.0025$. The trends we observe seem to suggest that better second order performance could be obtained with larger step sizes but the first order data indicates that there may not be much more room for improvement before algorithmic errors begin to accumulate.

The time series data in \cref{fig:heisenberg_2d_single_drift} shows the Liouvillian converging faster at smaller values of $\chi$ than at larger ones. Another observation is that the first order $dt = 0.05$ error does not seem to decrease much going from the middle column to the rightmost. Both of these observations can be seen in the RMS data below where the Liouvillian appears to make minor improvements at $\chi = 10^{-4}$ but drops considerably after about $\chi = 9 \times 10^{-5}$. The first order Trotter curve for $dt = 0.05$ exhibits a slowdown in convergence to the exact value, indicating the limits of this step size. A slightly less pronounced flattening can be seen in $dt = 0.02$ but all other step sizes appear to be truncation limited at these values of $t$ and $\chi$.

\begin{figure}[!htbp]
  \centering
  \includegraphics[width=\linewidth]{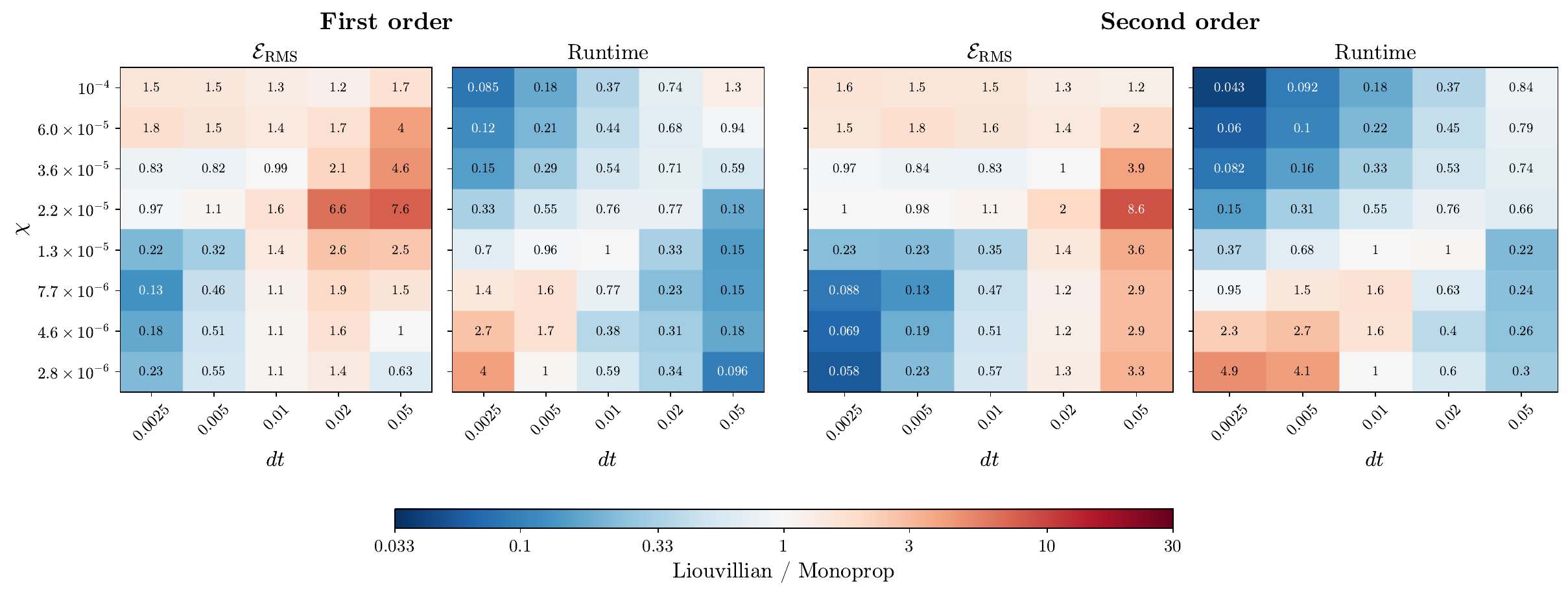}
  \caption{Ratios of the RMS error $\cal{E}_{\rm RMS}$ and runtime of the Liouvillian to Monoprop at equal $\chi$, first order on the left and second order on the right, for the 2D Heisenberg model at $t = 3$. Each row indicates a single value of $\chi$ and each column a Trotter step size. Blue cells favor the Liouvillian and red cells favor Monoprop.
  }
  \label{fig:heisenberg_2d_heatmaps}
\end{figure}

The space, time, and error plots in \cref{fig:heisenberg_2d_strings_cutoff} demonstrate a few notable trends. The first is that the transition from truncation limited to Trotter error limited can be observed in the plot for $\Erms$ at first order. Looking at the curve for $dt = 0.05$ we start to see a plateau in error as $\chi$ decreases. Moving to second order we expect the algorithmic errors to be lower and this is exactly what we find, where increasing $dt$ then decreases $\chi / dt$ and therefore decreases the error. The second is that we observe a runtime crossover among the various step sizes in the middle column, especially for second order Trotter. At $\chi = 10^{-4}$ we see a clear gradation where increasing the step size reduces the number of rotations to perform and therefore reduces the runtime. However as $\chi$ decreases to about $2 \times 10^{-6}$ we see the exact opposite and the smallest step sizes complete the fastest. This corresponds with an increase in the number of strings and indicates that the costs per rotation begin to dominate. In this regime Monoprop and the Liouvillian appear to have similar slopes in runtime versus $\chi$, consistent with prior observations in the 1D Heisenberg scenario.

When comparing the Liouvillian to Trotter in the runtime at fixed error plots in \cref{fig:heisenberg_2d_single_cost} we see that the Liouvillian is roughly equal to the best Trotter step sizes for first order and is slightly outperformed by second order. This gap also appears to be getting smaller as $t$ goes from 1.5 to 3.0, however this could merely indicate that better step sizes could be chosen for this time. In particular the second order gaps shrink noticeably between step sizes, indicating the window for an optimal step size may be smaller as time increases. A similar window of optimality in the step size can be seen in the error for first order Trotter in the heatmaps of \cref{fig:heisenberg_2d_heatmaps} at $\chi = 2.8 \times 10^{-6}$. In total, comparing with $t = 1.5$ in \cref{fig:heisenberg_2d_single_cost}, the Liouvillian appears only slightly more favorable in accuracy at $t = 3$, a weaker version of the trend seen in the 1D Heisenberg model.

\section{Quantum Chemistry}
\label{sec:chemistry}

Quantum chemistry is different from the prior Heisenberg studies in that electronic structure Hamiltonians exhibit all-to-all connectivity. However, given effects such as screening, a $1/r$ decay, and the use of molecular orbitals as opposed to atomic orbitals, the coefficients typically have some structure where there is a small number of large terms and a long tail of smaller interactions. There are a number of benchmark systems, such as Hydrogen chains and Jellium, that are typically studied to test the scalability of chemistry methods to a large number of modes. As we are more interested in determining if structural properties have an impact on the simulations we decided to instead simulate two small to medium sized molecules with two different basis sets. This allows us to determine if the advantages we see are simply a result of a poor basis; we find that the advantages we see in Methane with the STO-6G basis hold for Lithium Hydride in the cc-pVDZ basis. One constraint that limited the number of molecules we simulated is the runtime cost. For Lithium Hydride a poorly tuned step size takes around 15 minutes of compute time per value of $\chi$. Across multiple step sizes and two decades of $\chi$ this means each molecule can take on the order of a day of runtime across multiple nodes. For each of the molecules, we computed the Hamiltonian in a Majorana basis using pySCF and then converted the Hamiltonian to Pauli operators using the Jordan-Wigner encoding. The long Jordan-Wigner strings this produces are not an issue, as we do not truncate based on Hamming weight for any terms in the operator. We did this so that we could continue comparing the performance of Pauli based simulators as opposed to suddenly switching to Majorana based implementations.

Across both molecules we observe a consistent pattern of significantly faster runtimes for the Liouvillian where fixed costs dominate, namely at large values of $\chi$. For Lithium Hydride there is not a single instance of $\chi$ and $dt$ in which a Trotter step size finished faster than the Liouvillian, specifically the runtime of the Liouvillian is 3.7 to 70.2 times faster than Trotter across both orders and all step sizes. The gap between the fastest Trotter run and the Liouvillian does decrease as $\chi$ approaches $10^{-6}$, where the Liouvillian is still 3.4 to 15.5 times faster. This convergence is more pronounced in Methane, in which all simulations converge to nearly the same runtime. Across both orders and all $\chi$ the errors between the Liouvillian and Trotter are fairly close, although for Methane there appears to be a regime which is rather unstable. At $\chi = 10^{-5}$ Trotter exhibits a 12 times lower error but at $\chi = 10^{-6}$ the Liouvillian has up to a 16 times lower error compared to second order Trotter. The speedups observed in Methane at large truncation cutoffs, $\chi = 10^{-4}$ specifically, are comparable to Lithium Hydride and the Liouvillian is 4.9 to 101.4 times faster than Trotter across both orders and all step sizes.

Overall this demonstrates that the Liouvillian can provide nearly two orders of magnitude faster runtimes for comparable errors in quantum chemistry, with the performance gap remaining when moving from a small Methane (STO-6G) molecule to a medium sized Lithium Hydride (cc-pVDZ). This runtime advantage appears to be the result of significantly lower fixed costs for the Liouvillian, indicating that at even larger Hamiltonians the advantages could increase. However, runtime convergence at low $\chi$ and large operator sizes suggest that this advantage could diminish. Further studies are needed to determine when and where these crossovers may occur. Although Lithium Hydride in cc-pVDZ basis contains 11 times more terms it is unclear if any advantages result from structural properties of the Hamiltonian, for instance if commutator structures are worse for Methane than Lithium Hydride. A clear comparison between the two methods that smoothly varied just the number of orbitals, without changing other properties such as molecular geometry, could be insightful.

\subsection{Methane}
\label{sec:methane-single}

The smaller of our two molecules is Methane in the STO-6G basis with a bond length of 1.087~\AA. With no frozen core there are 9 spatial orbitals and 18 spin orbitals. This gives a Hamiltonian with 18 qubits and 6,916 terms including the identity. Subtracting the identity offset yielded a one norm of the coefficients of $\sum_i \abs{h_i} = 66.3$. Compared to the 400 terms of the $8 \times 8$ Heisenberg model it has fewer qubits but 17 times as many terms. We used the above one norm of the coefficients of $66.3$ for our value of $\Lambda$ which resulted in a Jacobi-Anger polynomial of degree 117 at $\chi = 10^{-4}$, rising to 124 at $\chi = 10^{-6}$. We used Trotter step sizes of $dt = 0.1$, $0.05$, $0.02$, $0.01$, and $0.005$, as we observed diminishing returns for first order Trotter during configuration runs. For the observable we chose $O = Y_2 Z_3 \cdots Z_{15} Y_{16}$ which has a coefficient $-0.138$ and is part of a hopping term between two spin orbitals. This observable was chosen by sampling a random term from the largest off-diagonal terms, where the probability of sampling a term was proportional to the magnitude of the coefficient. More observables and comparisons with exact references can be found in \cref{sec:exact-reference}.

The comparison between Trotter and Liouvillian here is performed similarly to prior sections. We ran each method on a variety of values of $\chi$ to $t = 1.5$. This model exhibits a more jagged behavior with respect to $\chi$ for both simulators. For step sizes that are slightly too large we see that $\Erms$ exhibits a dip where the error drops and then increases as $\chi$ decreases. For the Liouvillian we observe a much smaller dip at larger $\chi$ followed by a sudden drop in error between $\chi = 4 \times 10^{-6}$ and $\chi = 2.8 \times 10^{-6}$. This drop caused us to increase the resolution of the $\chi$ axis to resolve it as fully as possible. We do not have a proposed mechanism that explains or predicts such a sudden decrease in error, but we believe it could be tied to the use of $\tr(H \tilde{O}(t))$ as the error metric. If a pathway through $T_k(\cL)$ that could reach a significant term in $H$ is dropped early on then decreasing $\chi$ may only uncover this pathway at a smaller value of $\chi$. Lithium Hydride does not exhibit such a drop in error and the state dependent simulations, which also contain simulations of two other observables, also have a smoother dependence on $\chi$. One interesting observation is that the final errors of $\Erms = 4.4 \times 10^{-4}$ at $\chi = 10^{-6}$ are close to final errors observed in many of the state dependent simulations, indicating that rather than artificially low error for the $\Erms$ metric at low $\chi$ we could instead be observing artificially high error at intermediate values of $\chi$, which would explain the rather slow decline in the intermediate regime.

\begin{figure}[!htbp]
  \centering
  \includegraphics[width=\linewidth]{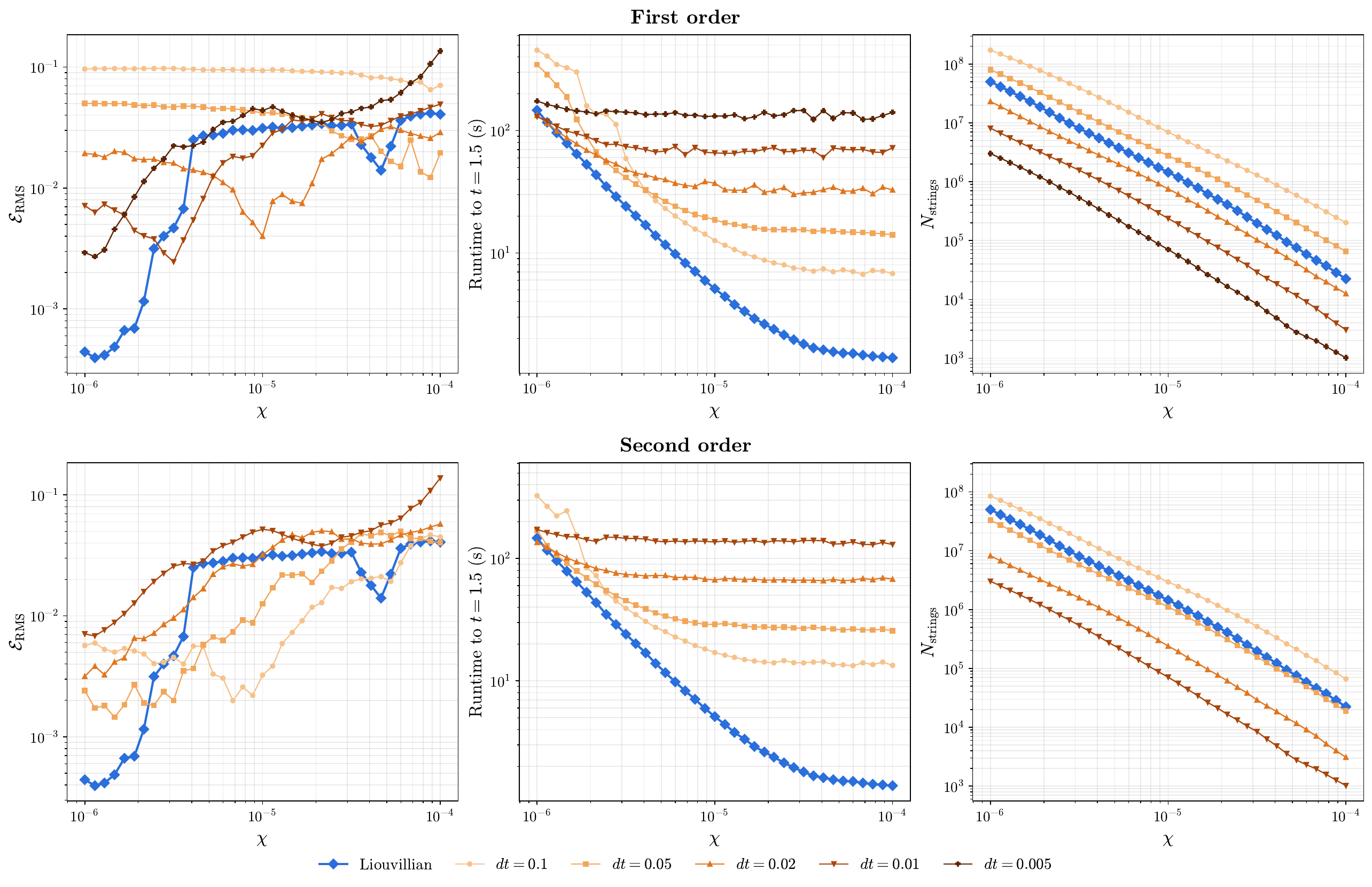}
  \caption{The RMS error $\cal{E}_{\rm RMS}$, runtime and peak number of strings as a function of $\chi$ for Methane at $t = 1.5$.}
  \label{fig:methane_single_rms}
\end{figure}

In the time series data in \cref{fig:methane_single_drift} we see that the errors are more oscillatory than the Heisenberg models. The Liouvillian also appears to drop most high frequency oscillations between $\chi = 10^{-4}$ and $\chi = 10^{-5}$ and accumulates error roughly linearly with $t$. The same plots also demonstrate that the largest step sizes we chose are clearly limited by algorithmic error, the errors for $dt = 0.1$ do not change between $\chi = 10^{-5}$ and $\chi = 10^{-6}$. This is reflected in \cref{fig:methane_single_rms} where the two largest values of $dt$ have the lowest runtimes but relatively flat errors as $\chi$ decreases. This figure demonstrates the advantages of the Liouvillian quite clearly. At large values of $\chi$ the runtime is significantly lower for the Liouvillian due to the high fixed costs of each rotation. As $\chi$ decreases and the runtimes begin to catch up the Liouvillian has a lower error than any Trotter run. The exact reference computations in \cref{sec:exact-reference} confirm this behavior for the Hartree-Fock state but for an excited state Trotter methods appear to provide more accurate answers by at most a factor of 3.5 at $\chi = 10^{-6}$. In terms of runtime the Liouvillian is faster for virtually every step size and observable across first and second order.

\begin{figure}[!htbp]
  \centering
  \includegraphics[width=\linewidth]{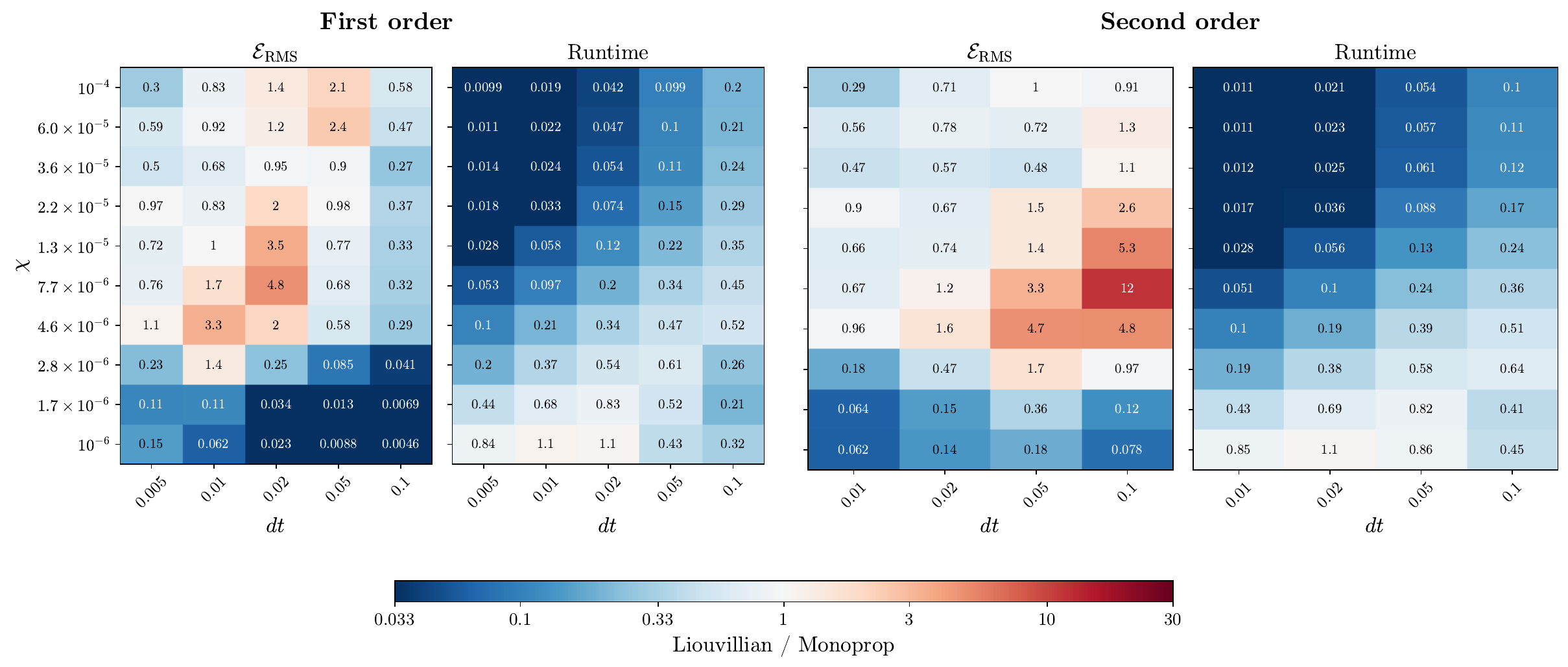}
  \caption{Ratios of the RMS error $\cal{E}_{\rm RMS}$ and runtime of the Liouvillian to Monoprop at equal $\chi$, first order on the left and second order on the right, for Methane at $t = 1.5$. Each row indicates a single value of $\chi$ and each column a Trotter step size. Blue cells favor the Liouvillian and red cells favor Monoprop.}
  \label{fig:methane_single_heatmaps}
\end{figure}

For the heatmaps in \cref{fig:methane_single_heatmaps} we see the effects of the cliff between $\chi = 4 \times 10^{-6}$ and $\chi = 2.8 \times 10^{-6}$, where the Liouvillian becomes much more accurate than Trotter. Before the cliff we observe that first order Trotter clearly has a window around $dt = 0.01$, $0.02$ where it outperforms the Liouvillian in terms of accuracy. For second order we observe a few step sizes that appear better than the Liouvillian for a large range of $\chi$, however the largest of these step sizes $dt = 0.1$ appears to be limited by Trotter error as it does not converge in error beyond $\chi \approx 10^{-5}$. The runtime heatmap is consistent with the previous two figures and demonstrates that the Liouvillian is significantly faster at large values of $\chi$ and eventually Trotter methods catch up as $\chi$ approaches $10^{-6}$.

\FloatBarrier
\subsection{Lithium Hydride}
\label{sec:lih-single}

The larger of our two molecules is Lithium Hydride in the cc-pVDZ basis using a bond length of 1.595~\AA. This basis yields 77,954 terms in a Hamiltonian across 19 spatial orbitals and 38 spin orbitals, or 38 qubits after a Jordan-Wigner encoding. The one norm of the coefficients is $\Lambda = 188.7$ and yields a Jacobi-Anger polynomial of degree $D = 307$ at $\chi = 10^{-4}$, rising to 317 at $\chi = 10^{-6}$. Although the molecule has fewer nuclei, the larger basis set allows for more accurate chemistry and thus is more demanding computationally. We are unable to obtain exact state vector references for this molecule as the number of qubits is twice that of Methane (STO-6G) and beyond our state vector simulator. For the observable we chose the hopping term $O = X_4 Z_5 \cdots Z_9 X_{10}$ of $H$, which has a coefficient of $0.153$.

For this system we used the same step sizes as for Methane, which resulted in surprisingly similar performance. The time series data in \cref{fig:lih_single_drift} demonstrates that each method appears to occupy a middle ground in oscillatory behavior between the Heisenberg models and Methane. The oscillations appear to be higher in frequency than for Methane with some step sizes ending very close to the true answer at $t = 1.5$ for the lower two cutoff columns. By the time the cutoff reaches $10^{-6}$ most of the propagations converge to a similarly incorrect trajectory with an overlap that decreases with $t$. In these time series plots we can also see that for first order Trotter the step size $dt = 0.1$ does not appear to change its trajectory from $\chi = 10^{-4}$ to $10^{-6}$, therefore showing an upper bound on the feasible step size. Decreasing $dt$ then raises truncation errors initially, which then decrease with $\chi$ according to $\chi / dt$, along with raising the runtime across most values of $\chi$.

\begin{figure}[!htbp]
  \centering
  \includegraphics[width=\linewidth]{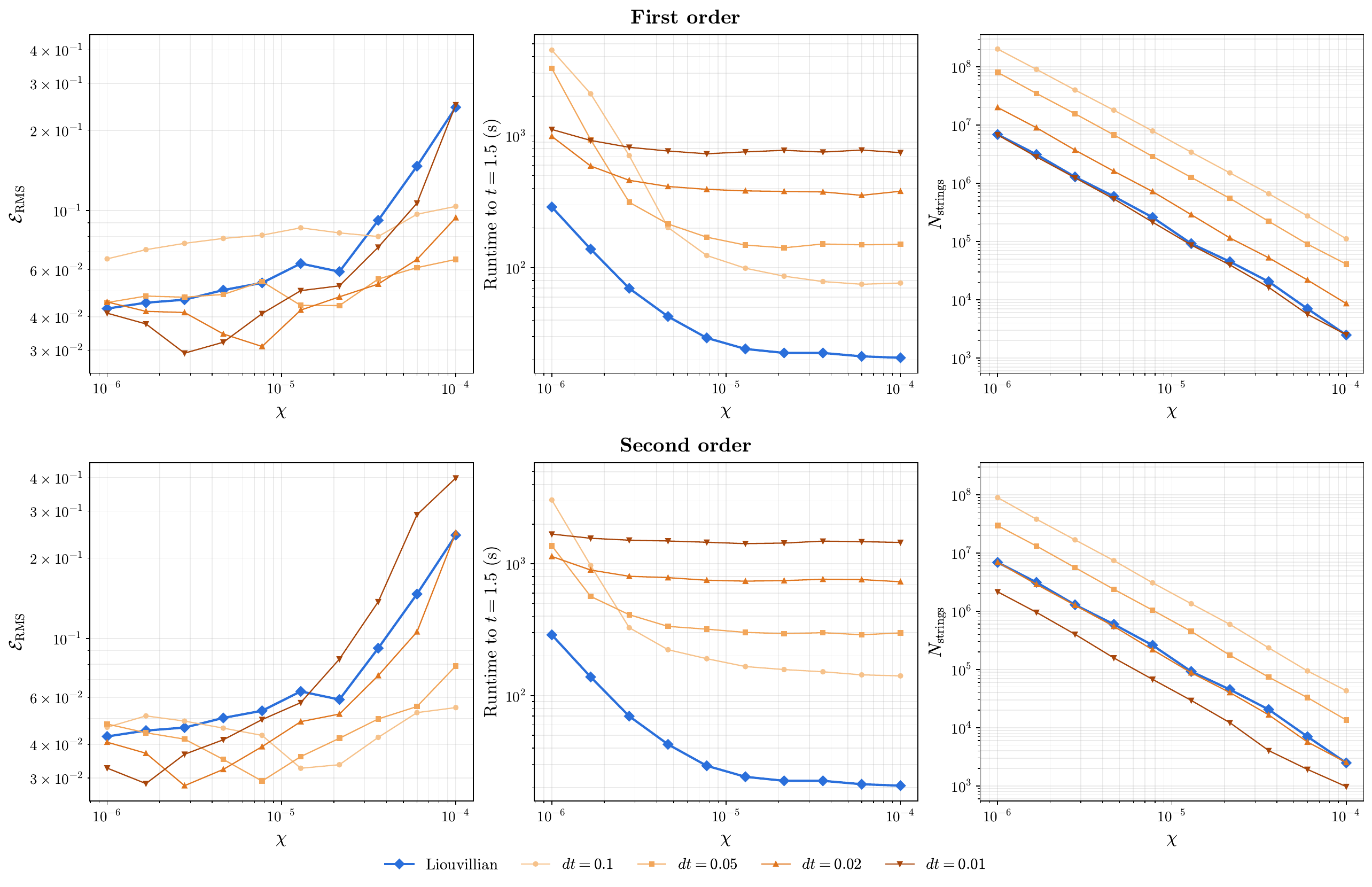}
  \caption{The RMS error $\cal{E}_{\rm RMS}$, runtime and peak number of strings as a function of $\chi$ for Lithium Hydride at $t = 1.5$.}
  \label{fig:lih_single_rms}
\end{figure}

\begin{figure}[!htbp]
  \centering
  \includegraphics[width=\linewidth]{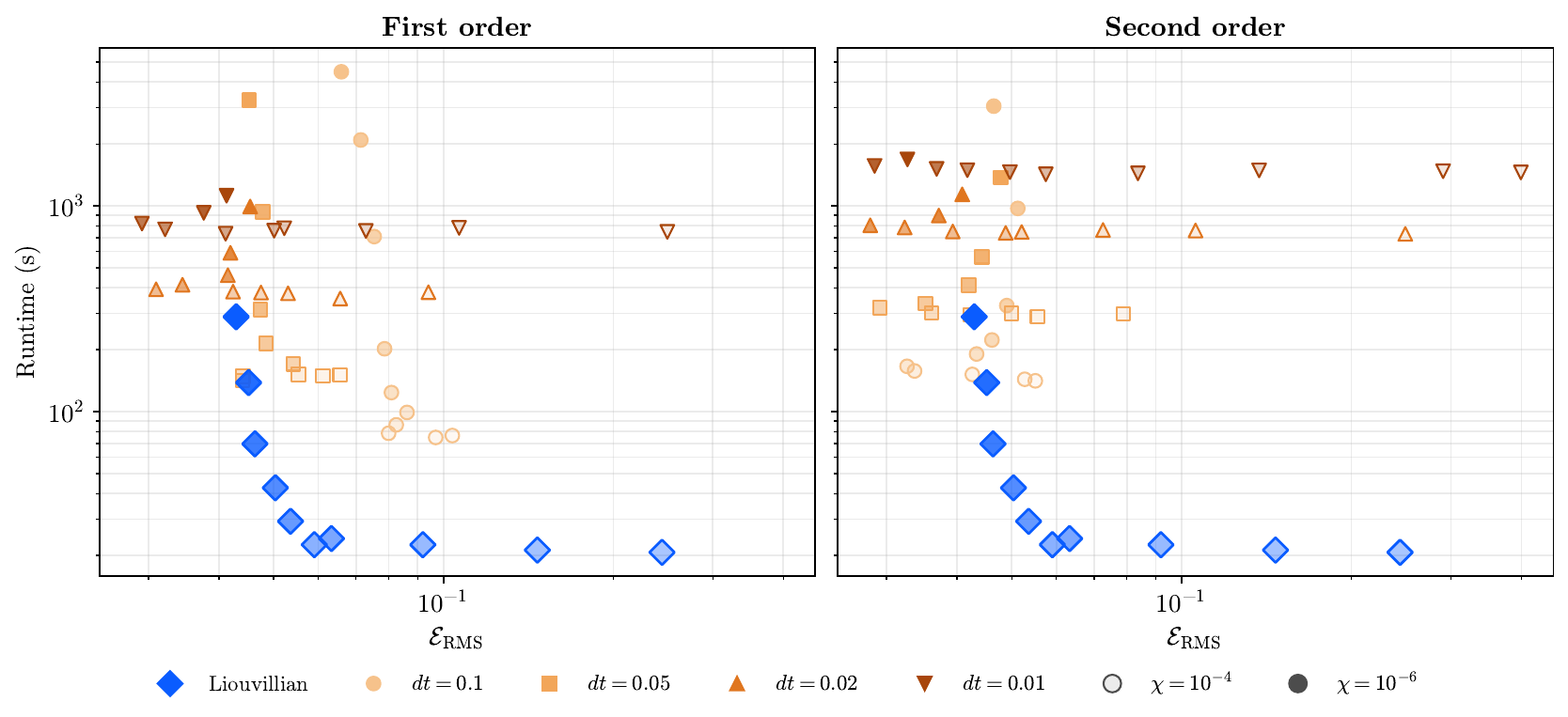}
  \caption{Runtime against RMS error $\cal{E}_{\rm RMS}$ for Lithium Hydride at $t = 1.5$ with one point per cutoff $\chi$.}
  \label{fig:lih_single_cost}
\end{figure}

The performance plots in \cref{fig:lih_single_rms} show that having 11 times as many terms in the Hamiltonian greatly affects Trotter formulas. The higher fixed costs are seen most clearly in the flat lines across $\chi$ in the runtime column, particularly for second order, where for $\chi = 10^{-4}$ the runtime of the Liouvillian is anywhere from 6.8 to 70.2 times faster with errors at most 4.4 times worse. At the smaller end of the $\chi$ curves the runtimes appear to converge somewhat and the Liouvillian's gains are reduced, at $\chi = 10^{-6}$ the Liouvillian is only 3.9 to 10.6 times faster than all second order Trotter step sizes we measured. Moreover, the error across the entire $\chi$ axis is remarkably stable: the error is at most 3.7 times lower for first order Trotter and 4.4 times lower for second order. These error wins for Trotter also seem to occur for step sizes that do not change much across $\chi$, indicating a Trotter error bottleneck at these values of $dt$. Which method would be preferred in other simulations becomes a question of priorities. If relatively inaccurate simulations at large $\chi$ are sufficient then the Liouvillian can provide significant runtime gains. For more accuracy one may be able to run a large step size at large $\chi$ as well and achieve answers in a similar runtime as the Liouvillian at the smallest values of $\chi$, although an intermediate value of $\chi$ seems to provide similar errors at faster runtimes. Runtime versus error plots in \cref{fig:lih_single_cost} provide guidance for making such tradeoffs.

\begin{figure}[!htbp]
  \centering
  \includegraphics[width=\linewidth]{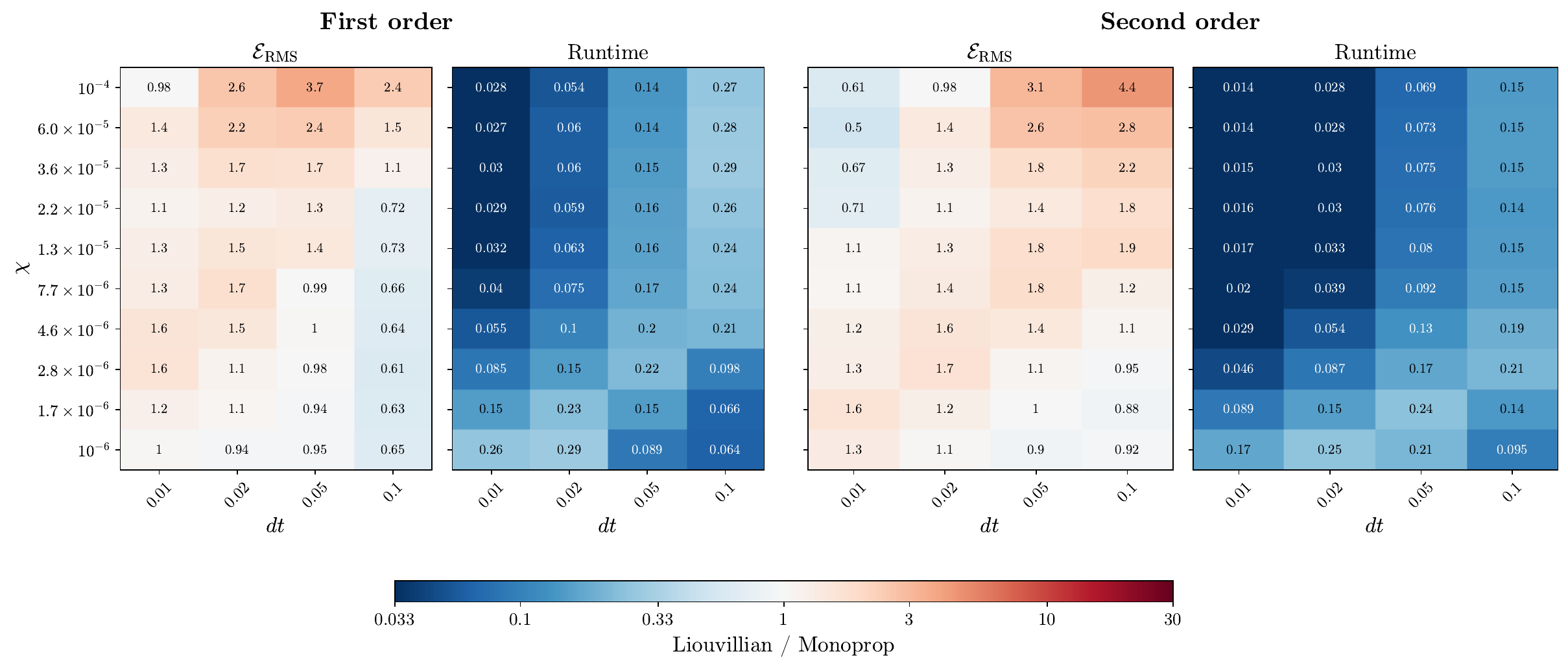}
  \caption{Ratios of the RMS error $\cal{E}_{\rm RMS}$ and runtime of the Liouvillian to Monoprop at equal $\chi$, first order on the left and second order on the right, for Lithium Hydride at $t = 1.5$. Each row indicates a single value of $\chi$ and each column a Trotter step size. Blue cells favor the Liouvillian and red cells favor Monoprop.}
  \label{fig:lih_single_heatmaps}
\end{figure}

\section{SYK Model}
\label{sec:syk}

The system with the most complex dynamics we study is the SYK model, the form we use is given for $2n$ Majorana operators $c_i$, such that $c_i^2 = I, \{ c_i, c_j \} = 2 \delta_{i,j}$, as
\begin{equation}
  H_{\rm SYK} = \sum_{i_1 < i_2 < i_3 < i_4} J_{i_1, i_2, i_3, i_4} c_{i_1} c_{i_2} c_{i_3} c_{i_4},
\end{equation}
where the indices $i_1,\ldots, i_4$ range from 1 to $2n$. The coefficients $J_{i_1, i_2, i_3, i_4}$ are i.i.d Gaussian random variables with mean 0 and variance $6 J^2 / n^3$, we use $J = 1.0$ for all simulations. This is similar to the model given by Kobrin et al. \cite{kobrin2021many} except our standard deviation is a factor of 8 times larger and our Majorana operators are normalized to square to the identity. To use this Hamiltonian in Pauli propagation software we then map the resulting Majorana Hamiltonian to Pauli strings on $n$ qubits using the Jordan-Wigner encoding.

\begin{figure}[!htbp]
  \centering
  \includegraphics[width=\linewidth]{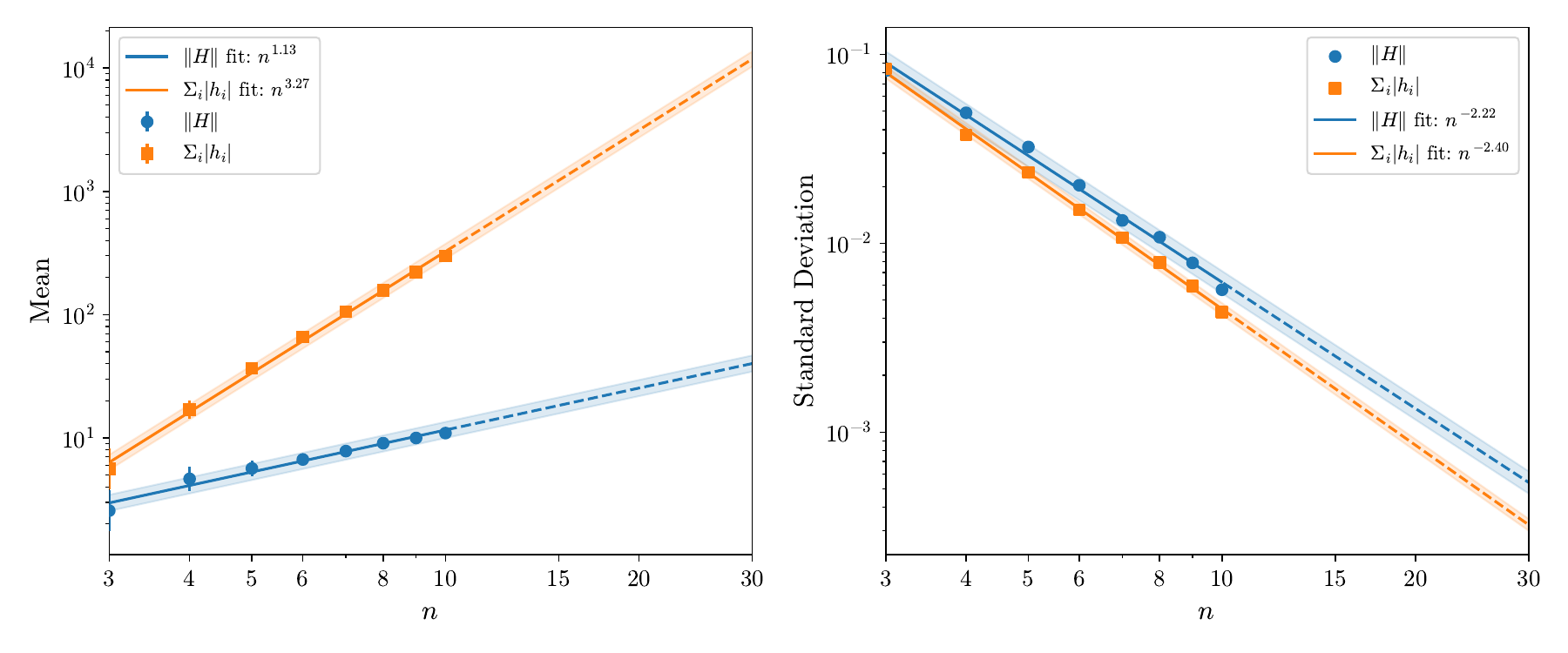}
  \caption{Mean and standard deviation of the log of the spectral norm $\log_{10} \norm{H}$ and the coefficient one norm $\log_{10} \sum_i \abs{h_i}$ over 100 disorder realizations at each $n$. The left plot shows the mean over these 100 samples along with a power-law fit, error bars on the data indicate 2 standard deviations. The right hand side plot shows power-law fits to the standard deviation. In both plots the shaded region indicates a factor of 2 times the RMS error of the fit.}
  \label{fig:syk_norm_fit}
\end{figure}

\begin{figure}[!htbp]
  \centering
  \includegraphics[width=\linewidth]{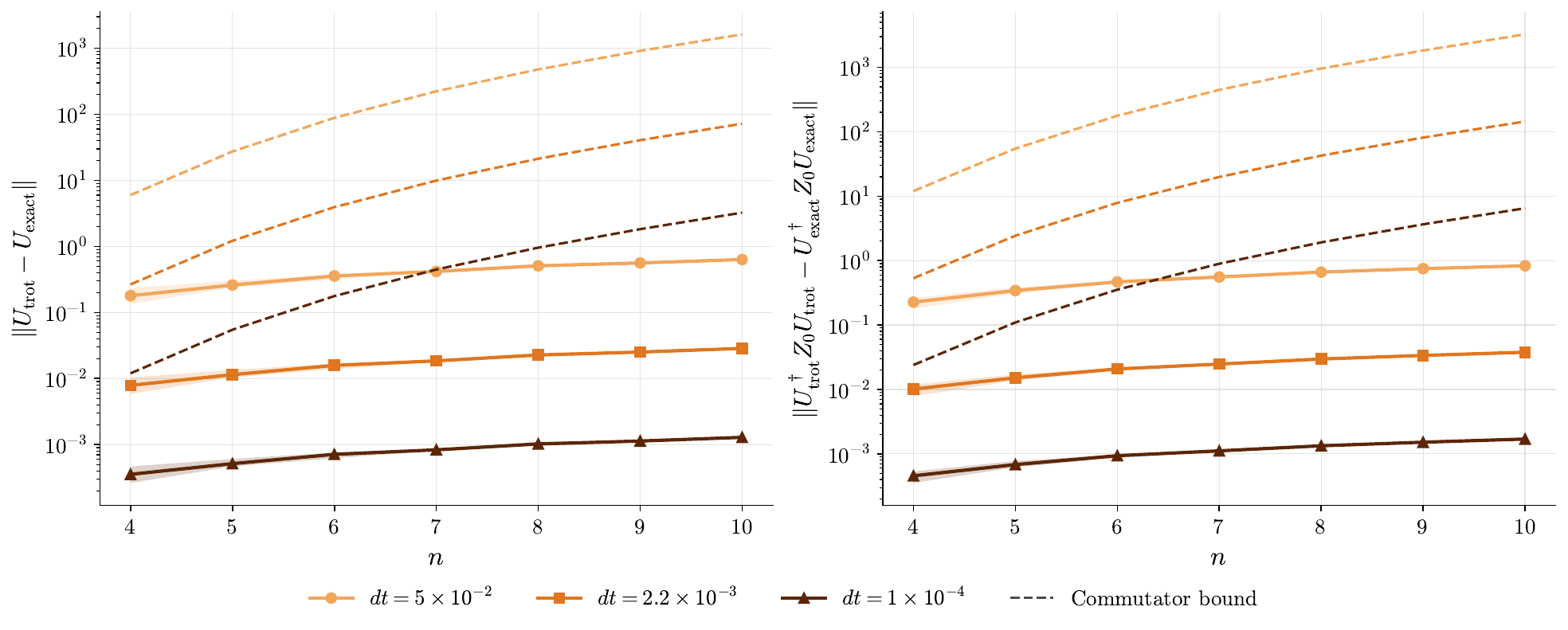}
  \caption{First order Trotter error at $t = 1.5$ computed via exact diagonalization of dense matrices for the propagator. The left hand side shows the spectral norm error and the right hand side the Trotter error in a Heisenberg evolved operator $Z_0$. Both plots use 5 samples of the SYK Hamiltonian and show the mean and total range observed. The observable $Z_0$ was included to demonstrate closeness of a specific observable to worst case bounds suggested by spectral norm estimates alone. The dashed line is the commutator bound of Childs et al.~\cite{childs2021theory}.}
  \label{fig:syk_trotter_step}
\end{figure}

This model is a random ensemble of Hamiltonians and was developed to study scrambling dynamics of randomly interacting magnets~\cite{sachdev1993gapless} and black holes~\cite{kitaev2015simple,maldacena2016remarks}. This Hamiltonian is a fermionic Hamiltonian and typically consists of all four-body Majorana operators with i.i.d.\ Gaussian coefficients. We study this system across a number of fermionic modes from $n = 8$ to $n=20$. Due to to simulation costs we could only obtain data for a single ensemble sample at each $n$ and do not study any averages. As this model exhibits strongly typical behavior, meaning the separation between worst case samples and the average case is small, we do not believe this should be an issue. As there is no commutator structure to take advantage of and the Trotter step sizes required are very small, which we explore for small $n$ in \cref{fig:syk_trotter_step}. This model is also the one system where we did not use the standard one norm for our normalization $\Lambda$, instead opting for a statistical estimator of $2 \norm{H}$, as shown in \cref{fig:syk_norm_fit}, as this quantity is reliably described via random matrix theory~\cite{roberts2018operator}. For the observables studied we simply chose the term in the Hamiltonian that had the largest magnitude coefficient.

\begin{figure}[!htbp]
  \centering
  \includegraphics[width=\linewidth]{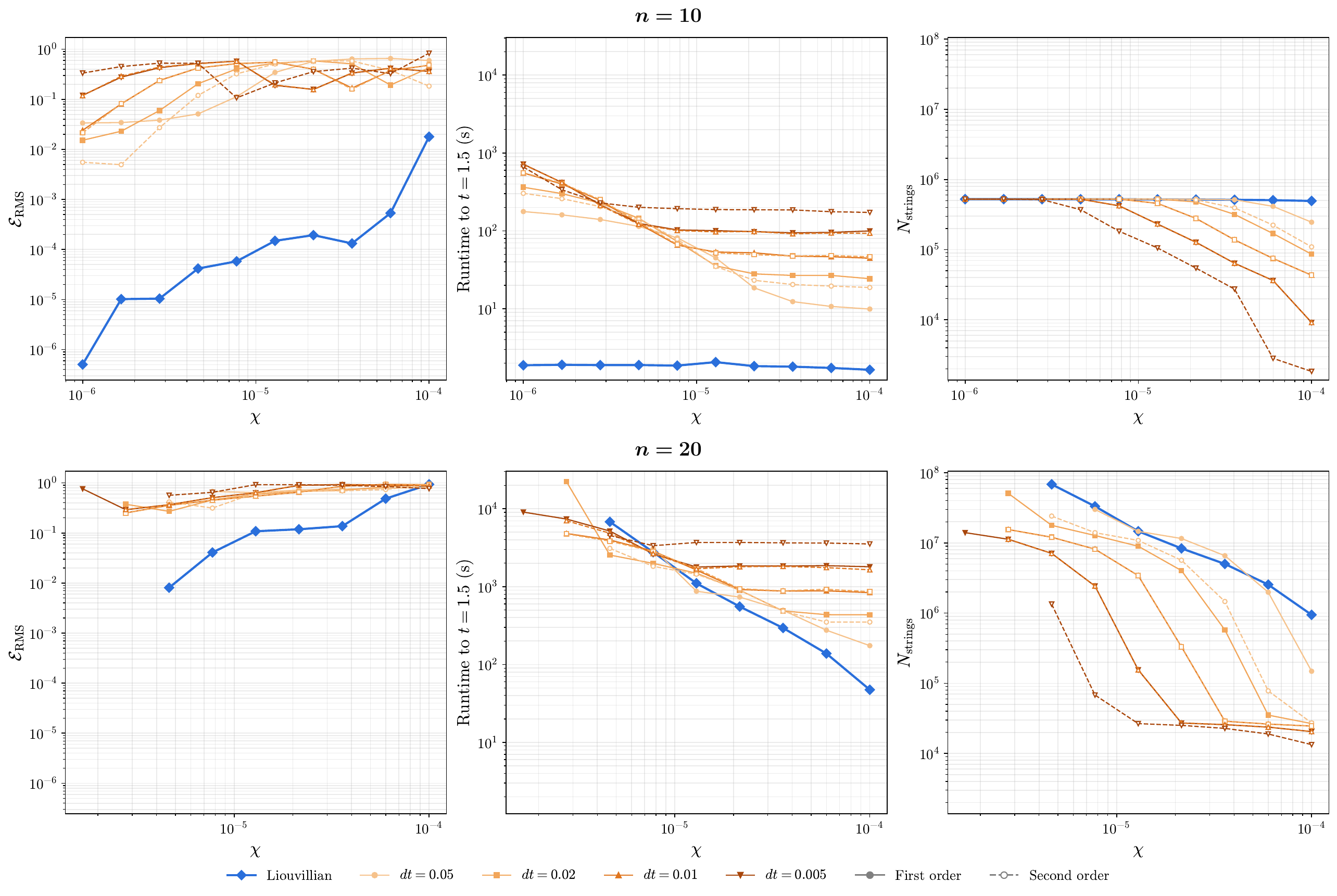}
  \caption{The RMS error $\cal{E}_{\rm RMS}$, runtime and peak number of strings as a function of $\chi$ for the SYK model at $t = 1.5$ with $n = 10$ (top) and $n = 20$ (bottom). Filled markers and solid lines indicate first order Trotter and hollow markers and dashed lines second order.}
  \label{fig:syk_single_rms_cutoff}
\end{figure}

The Trotter step sizes chosen were partially informed by the exact references computed at $n= 10$ in \cref{fig:syk_trotter_step}. The smallest step size we could reasonably simulate across all values of $n$ was $dt = 0.005$, which for $n=10$ has a worst case spectral norm error of around $0.1$. For second order Trotter we expect these errors to be lower by a few orders of magnitude, as second order trotter scales as $t \cdot dt^2$ compared to $t \cdot dt$, but we do not have any concrete numerics. Investigating the plot of $\cal{E}_{\rm RMS}$ for $n=10$ in \cref{fig:syk_single_rms_cutoff} suggests that the true error for this particular metric may be lower, as larger step sizes of $dt = 0.05$ have lower error than $dt = 0.005$ as $\chi$ decreases. There is also some evidence to suggest that at $n=10$ we have reached truncation limited errors, as we observe improvements to $dt = 0.05$ when moving from first to second order Trotter at low $\chi$ and the opposite changes at $dt = 0.005$. We also observe that the operators saturate the conserved parity sector available as each step size reaches an upper limit in number of strings as seen in the rightmost column of \cref{fig:syk_single_rms_cutoff}. By $n=20$ we observe little deviation in error as $\chi$ decreases, indicating the simulations are primarily limited by Trotter error at these system sizes.

\begin{figure}[!htbp]
  \centering
  \includegraphics[width=\linewidth]{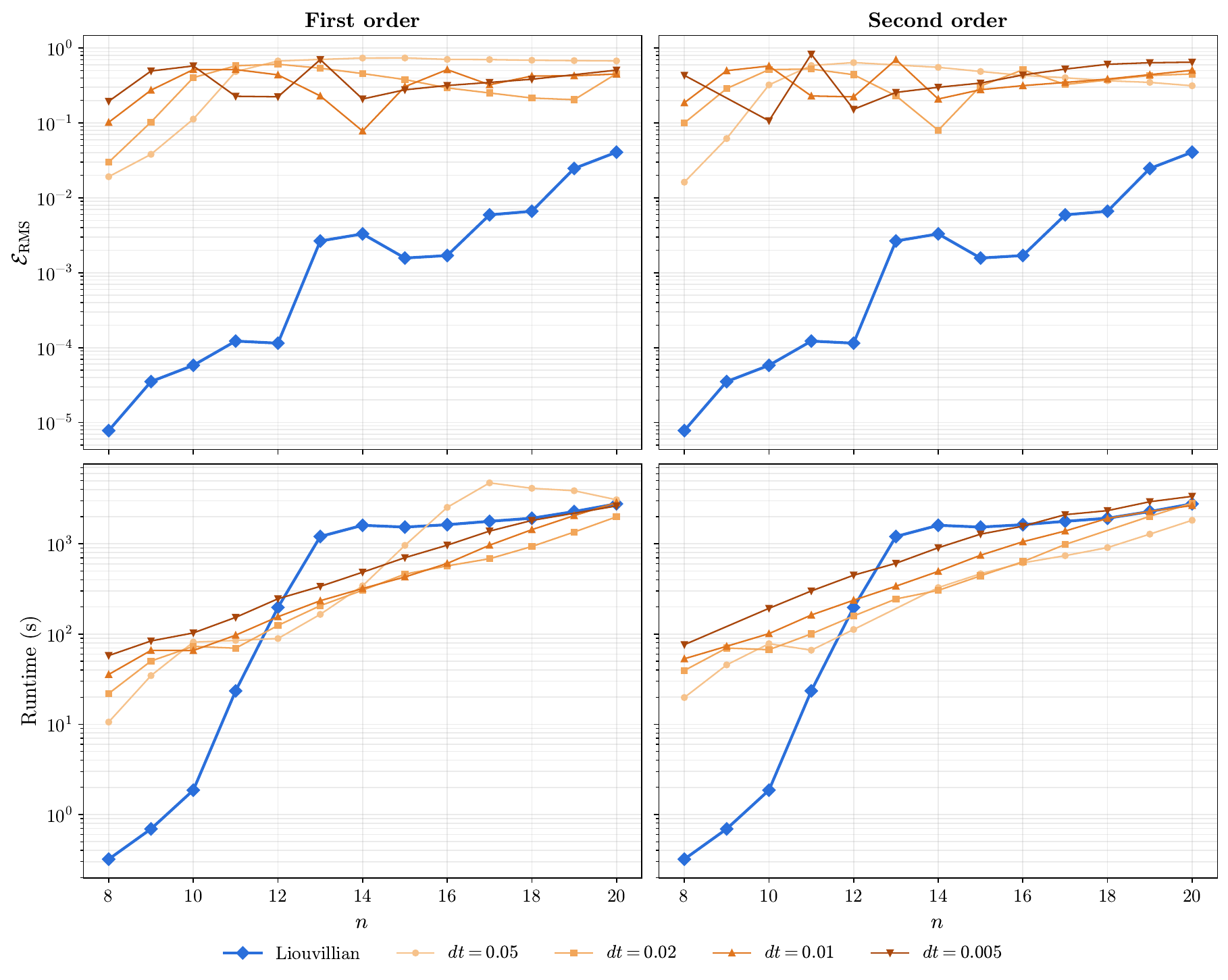}
  \caption{RMS error $\cal{E}_{\rm RMS}$ and runtime for the SYK model as a function of $n$ at $\chi = 7.74 \times 10^{-6}$. Second order at $dt = 0.005$ for $n = 9$ was corrupted and not included.}
  \label{fig:syk_single_n}
\end{figure}

As a result of this Trotter limited error this system is where we observe the best performance of the Liouvillian with respect to Trotter. The smallest value of $\chi$ that completed for all values of $n$ was $7.7 \times 10^{-6}$ and much of the data collected is displayed at this cutoff. For instance, in \cref{fig:syk_single_n} one can see that for the exactly simulable regime $n = 8$ the Liouvillian provides an error estimate that is 2,000 times more accurate than either first or second order Trotter. Most step sizes also do not reach errors below $\Erms = 0.1$, which is around the estimates we predict from \cref{fig:syk_trotter_step}. We were unfortunately not able to reduce the step size much further due to compute constraints. At $\chi = 10^{-6}$ a single step size of $dt = 0.005$ on $n = 16$ modes took 4.8 hours to complete, with runtimes increasing as step size decreases and $n$ increases. Given that we study a range of $\chi$ these parameter sweeps rapidly become computational expensive.

\begin{figure}[!htbp]
  \centering
  \includegraphics[width=\linewidth]{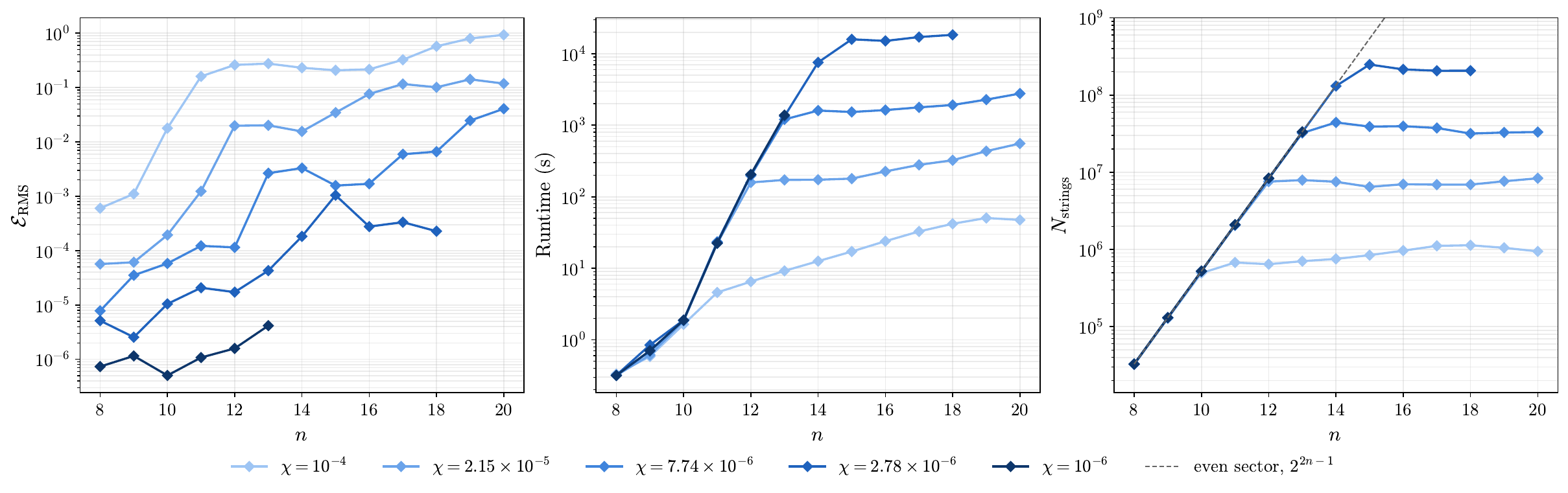}
  \caption{RMS error $\cal{E}_{\rm RMS}$, runtime, and peak number of strings of the Liouvillian for the SYK model as a function of $n$. Each line indicates a different value of $\chi$ and we see that decreasing $\chi$ leads to smaller errors along with larger operators and longer runtimes. The plateaus observed appear to be a result of truncation causing simulations to deviate from the full parity conserved sector of size $2^{2 n - 1}$. }
  \label{fig:syk_liouvillian_n}
\end{figure}

Given the wide range of system sizes and amount of data collected we do not display any time series data of the error $\mathcal{E}(t)$. Due to the random nature of the Hamiltonian we hope the reader will remain assured that these time series plots appear as essentially noise. The rest of the data is presented differently from previous sections. We show both Trotter orders in the same panels of \cref{fig:syk_single_rms_cutoff}, with one row each for $n = 10$ and $n = 20$, to allow for comparisons across system sizes within a single figure. Then we provide a summary of the error and runtime at $\chi = 7.74 \times 10^{-6}$ across all values of $n$ in \cref{fig:syk_single_n}. Here we see that for a fixed value of $\chi$ the advantages of the Liouvillian appear to decrease as $n$ increases, both in terms of runtime and error. By $n = 13$ the Liouvillian is actually slower than the Trotter step sizes we studied, although the error is one to two orders of magnitude lower. The plateau in runtime is due to the single choice of $\chi$ for all values of $n$. In \cref{fig:syk_liouvillian_n} we see that the number of strings closely tracks the total number of even Majorana strings until truncation effects kick in. At the largest size, $n = 20$, the smallest cutoff the Liouvillian completed was $\chi = 4.64 \times 10^{-6}$. There its error is 33 to 70 times lower than every Trotter run that completed, while Trotter runs 1.3 to 2.7 times faster.

\section{GPU Acceleration}
\label{sec:gpu}

In this section we review the evidence for GPU acceleration of both Trotter and the Liouvillian. GPUs operate by running many more threads than a CPU, in groups that execute in lockstep and share a small cache, trading flexibility for parallelism and memory bandwidth. In CUDA a group of 32 threads is a warp, and warps are scheduled on streaming multiprocessors, each with its own small cache, which run at roughly half the clock rate of a CPU core. When threads of a warp take different branches the warp runs each branch in turn while the others sit idle, so performance is best when every thread performs the same instruction. Accelerating a task with a GPU therefore relies on highly parallel computations that perform the same operations and take advantage of high memory bandwidth. The prototypical example is graphics processing, where tens of billions of vertices are transformed every second, each independently.

On the surface the core task performed by Pauli propagation exhibits favorable features of parallelism. Due to linearity we can split an observable over a large number of Pauli strings to be processed separately $e^{i X \theta} \left(\sum_i c_i O_i\right) e^{-i X \theta} = \sum_i c_i \left(e^{i X \theta} O_i e^{-i X \theta}\right)$. The division of the task into separate computational units depend on whether a CPU or GPU is being used, for now we discuss the CPU. A typical approach used by Monoprop~\cite{miller2026monoprop} and Propaq~\cite{belagali2026propaqpythonpackageheisenberg} is to divide the operator up into separate pieces, called shards, that live in their own memory space. A single thread then owns and processes the rotations for its given shard, it does not have to access the memory of another shard. This split memory approach resolves many of the central issues of multithreaded programming, such as data races and lock contention, but does have communication issues between shards. A given term $(c_i, O_i)$ is typically assigned to a shard based on the hash value of the Pauli string $O_i$, which gives a unique pseudorandom number to each string that can be used as a shard ID. If a rotation $e^{i X \theta} O_i e^{-i X \theta}$ produces a string $O_j$ that belongs to another thread it must be sent to the owning shard. Sharding is typically far easier to implement and for problems with low communication overheads can be plenty sufficient, as they avoid the synchronization problems of shared memory. For Pauli propagation the communication overhead leads to parallelization gains that are not linear, meaning doubling the threads does not halve the runtime, but in practice going from 1 thread to 64 has been observed to yield a 25 to 30 times speedup~\cite{belagali2026propaqpythonpackageheisenberg}.

At first glance this speedup suggests that a GPU, which keeps hundreds of thousands of threads active against the 64 threads of our CPU node, should do even better. However, the sharding model described above does not map well to a GPU. On a CPU each shard is owned by a single thread, which is what removes the need for locks or atomics. On a GPU the smallest unit that could own a shard is a streaming multiprocessor, which runs up to 2,048 threads at once, so threads within a shard must still coordinate with atomics. Nor can a shard live in the streaming multiprocessor's own memory, as its 228 KB of shared memory is far smaller than a shard of an operator with $10^8$ strings, so every shard sits in the same global memory as the others. Sharding then gains the GPU neither locality nor freedom from atomics, while still paying to send nearly every new product to another shard.

Mapping the parallelism structure of existing Pauli propagation methods onto a GPU is therefore not straightforward. To the best of our knowledge there are two published GPU implementations at the time of writing, cuPauliProp by NVIDIA~\cite{bayraktar2023cuquantumsdkhighperformancelibrary} and BlueQubit~\cite{Mazumder2026BenchmarkingZeroSetup}. Neither is open source, so we do not know how they address these problems, though we expect a lock-free hash table similar to the one in \cref{sec:gpu-architecture} to be a reasonable starting point. For Trotter, in \cref{sec:gpu-trotter}, we find evidence that cuPauliProp has not solved these problems completely as it gains little in throughput from the GPU. The few speedups we observe over Monoprop appear to come from differences in truncation that leave cuPauliProp with smaller operators. The number of strings processed per second favors cuPauliProp by at most 55\% and throughput advantages are seen in only 33 of the 385 runs we can match between the two. In simulations with at least $10^7$ strings at the observable's peak size Monoprop's median throughput is 1.8 to 7 times higher, depending on the Hamiltonian, despite the H100 having about 8 times the memory bandwidth of our CPU node. The Liouvillian, in contrast, maps well onto a GPU. Going from 1 CPU thread to 64 gives speedups of 35 to 37 times at the two smaller cutoffs at $t = 1.5$, comparable to those reported for Trotter~\cite{belagali2026propaqpythonpackageheisenberg}, and a single H100 is a further 12.8 to 18.5 times faster than those 64 threads. Finally, for the largest simulations that fit on a single H100, moving from 1 to 8 GPUs is a further 2.8 times faster.

To compare the CPU and GPU implementations of each propagation method we will study them through fixed and variable costs, which we compute for Trotter in \cref{sec:gpu-trotter} and the Liouvillian in \cref{sec:gpu-liouvillian}. Verification that the two different software packages for Trotter compute the same quantity, along with more data on runtime and number of strings held, can be found in \cref{sec:gpu-comparison}. Computing the fixed costs is relatively easy, we find the overhead of a single rotation to be about 4 to 5 times higher on cuPauliProp than on Monoprop. The variable costs are a bit more challenging. We study a proxy that we compute, which we call the throughput, defined as the ratio of the largest number of strings the observable holds throughout the simulation divided by the runtime. This gives a rough number of strings processed per second heuristic that works well when the observable sizes are large and truncation effects are at a minimum. As Monoprop does not remove truncated strings from its table it will continue to process the peak number of strings while cuPauliProp will have a lower number of strings after the peak, leading to lower runtimes and therefore artificially larger throughputs. Although this is clearly not a perfect metric it is sufficient for detecting GPU acceleration if it occurs, as we observe order of magnitude throughput improvements for the GPU Liouvillian over CPU but none for Trotter. A better metric would record the number of strings processed along with the time taken at each rotation or commutator, but we do not have such fine grained benchmarking data. A rough proxy could be obtained by taking the throughput and multiplying it by the number of ``interactions'' with $H$, for instance the number of Trotter steps or commutators used. We will use this below to verify this fixed and variable cost analysis.

\begin{figure}[!htbp]
  \centering
  \includegraphics[width=\linewidth]{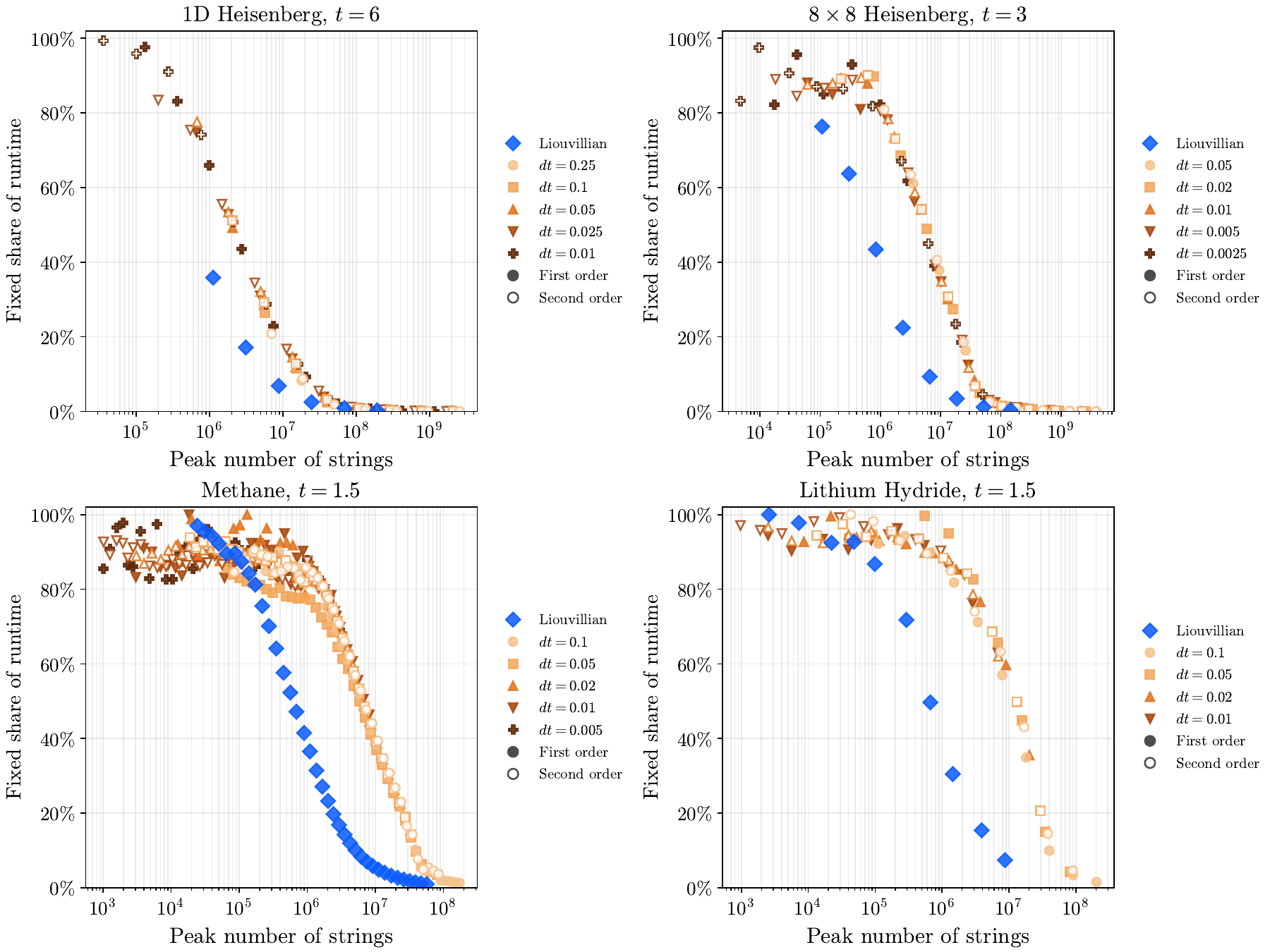}
  \caption{The percent of runtime spent on fixed costs as a function of the peak number of strings held in a simulation across the condensed matter and chemistry systems studied. Step sizes and specific markers used vary from system to system. Trotter data is collected from Monoprop.}
  \label{fig:fixed_share_strings}
\end{figure}

We find that this runtime decomposition into fixed and variable costs fits our data well, with the Liouvillian matching a bit better than Monoprop. The first observation we see in \cref{fig:fixed_share_strings} is that determining the percent of the runtime that is spent on fixed costs appears to follow a remarkably consistent distribution across Trotter step sizes, when viewed against the number of strings held by the observable. Here the different points in the scatterplot come from varying the truncation cutoff $\chi$. This plot solely demonstrates that as the operator becomes large the fixed costs become a negligible contributor to the total runtime, with a nearly vanishing ratio near $10^8$ strings. The Liouvillian sits to the left of the Trotter curve as it has lower fixed costs overall.

\begin{figure}[!htbp]
  \centering
  \includegraphics[width=\linewidth]{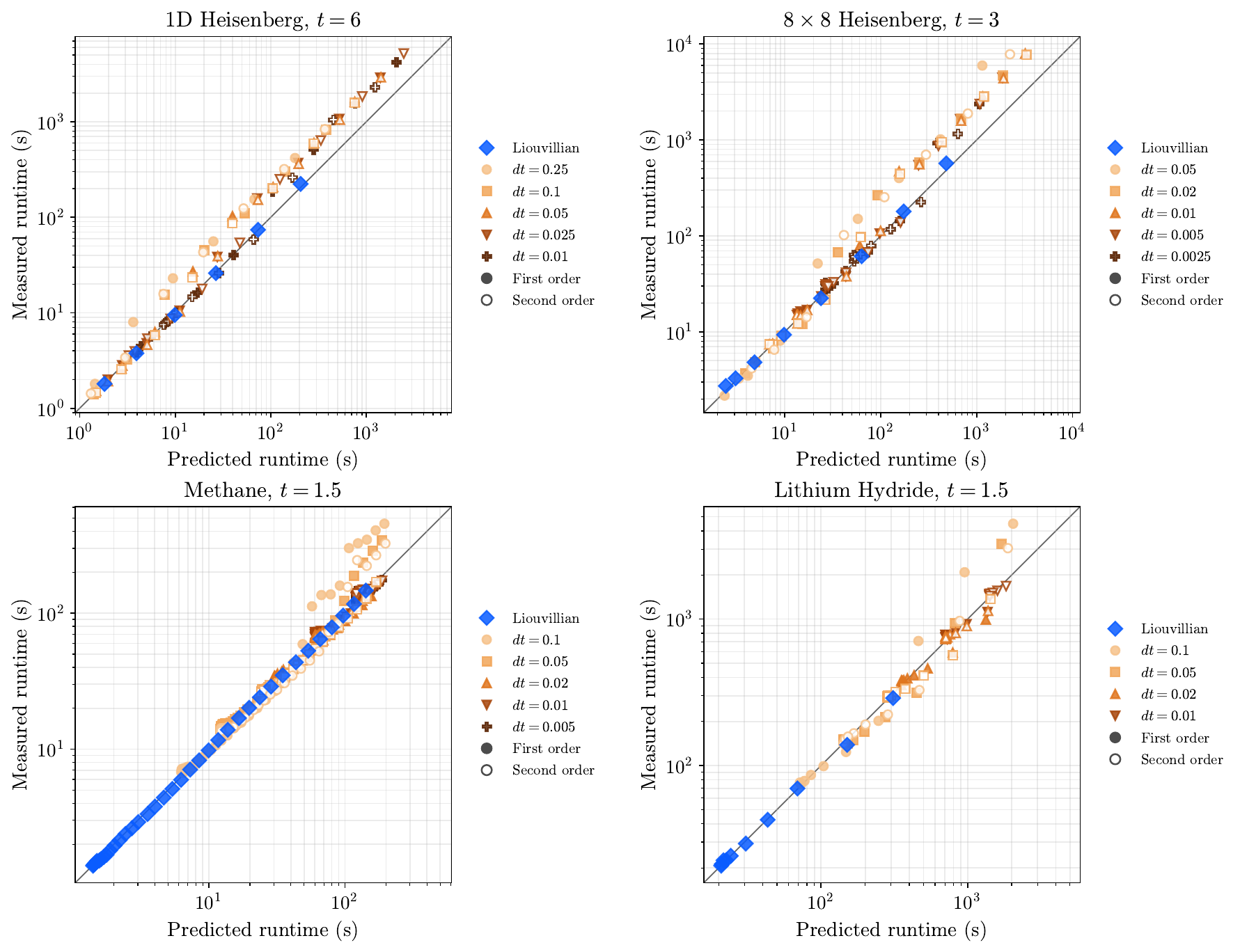}
  \caption{Measured runtime of every run of the Liouvillian on one H100 and Monoprop on a 64-core CPU node against the runtime predicted by its number of passes over $H$ times the sum of the fixed cost per $H$ and its peak number of strings times the time per string per $H$. Both costs are measured separately for each method on each system: the fixed cost per $H$ is the lowest runtime per pass of any run, and the time per string per $H$ the lowest runtime divided by the passes and the peak number of strings of any run. The diagonal marks agreement.}
  \label{fig:runtime_prediction}
\end{figure}

As mentioned, the throughput is determined by dividing the peak number of strings observed by the total runtime. To get a sense of how quickly each method completes a full interaction with the operator, meaning a single Trotter step or commutator, we can multiply this throughput by the number of interactions to get a normalized quantity of how fast each method is processing the entire operator. To check that this is a valid model we can then predict the runtime with the following expression
\begin{equation}
  \text{Runtime} = \text{Num.\ Interactions w/ } H \times \left(\text{Fixed cost per } H + \text{Peak strings} \times \text{Time per string per } H\right),
  \label{eq:runtime-prediction}
\end{equation}
where ``Num.\ interactions w/ $H$'' indicates either a first order Trotter step, a commutator, or one half of a second order Trotter step, and the Time per string per $H$ is the reciprocal of the throughput per $H$. We can then plot the measured runtime against this prediction using throughput quantities, computed in later sections, to obtain \cref{fig:runtime_prediction}. Here we see most methods appear to follow this prediction quite well, with Trotter estimates taking consistently longer than predicted at larger operator sizes. To quantify how well this model works we compute two errors over all runs $j$ of a method on a given system, both in log scale of the measured to predicted runtime. The first is an RMS error, which gives the typical factor by which a run misses its prediction in either direction,
\begin{equation}
  \text{RMS} = \exp\left( \sqrt{ \frac{1}{\text{Num.\ runs}} \sum_j \log^2 \frac{\text{Measured runtime}_j}{\text{Predicted runtime}_j} } \right),
  \label{eq:prediction-rms}
\end{equation}
and the second is a bias, which is above one when runs take longer than predicted on average and below one when they are faster,
\begin{equation}
  \text{Bias} = \exp\left( \frac{1}{\text{Num.\ runs}} \sum_j \log \frac{\text{Measured runtime}_j}{\text{Predicted runtime}_j} \right).
  \label{eq:prediction-bias}
\end{equation}
A perfect model gives one for both, and the values for each method and system are given in \cref{tab:pass_costs}.

\begin{table}[!htbp]
  \footnotesize
  \setlength{\tabcolsep}{3pt}
  \begin{tabular}{lcccccccc}
    \toprule
    \multirow{2}{*}{\textbf{System}} & \multicolumn{3}{c}{\textbf{Fixed cost per $H$ (ms)}} & \multicolumn{3}{c}{\textbf{Throughput per $H$ ($10^6$ strings/s)}} & \multicolumn{2}{c}{\makecell{\textbf{Prediction error}\\ \textbf{(RMS / bias)}}} \\
    \cmidrule(lr){2-4} \cmidrule(lr){5-7} \cmidrule(l){8-9}
    & Monoprop & Liouvillian & \makecell{Monoprop over\\ Liouvillian} & Monoprop & Liouvillian & \makecell{Liouvillian over\\ Monoprop} & Monoprop & Liouvillian \\
    \midrule
    1D Heisenberg, $t = 6$ & 6.21 & 1.26 & 4.9 & 334 & 492 & 1.5 & 1.71 / 1.47 & 1.04 / 1.00 \\
    $8 \times 8$ Heisenberg, $t = 3$ & 22 & 1.83 & 12 & 203 & 348 & 1.7 & 1.74 / 1.37 & 1.09 / 1.03 \\
    Methane, $t = 1.5$ & 402 & 11.5 & 35 & 13.7 & 50 & 3.7 & 1.20 / 1.06 & 1.03 / 0.98 \\
    Lithium Hydride, $t = 1.5$ & 4,700 & 67.5 & 70 & 1.54 & 9.55 & 6.2 & 1.22 / 1.01 & 1.04 / 0.99 \\
    \bottomrule
  \end{tabular}
  \caption{Measured fixed costs and throughput per Trotter step or commutator. These quantities are used to model the runtimes recorded for each simulator as seen in \cref{fig:runtime_prediction}. Prediction errors indicate how well these numbers model the runtimes measured over all simulations. Errors are computed in log scale of measured to predicted runtimes as described in \cref{eq:prediction-rms,eq:prediction-bias}.}
  \label{tab:pass_costs}
\end{table}

\subsection{Trotter}
\label{sec:gpu-trotter}

We start our comparison for Trotter methods by determining the fixed costs of each method. These costs accrue from tasks such as anticommutation queries and kernel launches that must be computed and are typically independent of the size of the operator. By investigating the performance at large values of $\chi$ across the systems we recorded cuPauliProp data for we see a clear trend. As the number of strings in the operator decreases the runtime per rotation asymptotes to a minimum of 240--280 microseconds for cuPauliProp and 55--67 microseconds for Monoprop. The cuPauliProp GPU overhead matches expectations of near millisecond overheads of kernel dispatch and host synchronization. More rigorous profiling is needed to determine precisely the overheads incurred by moving to a GPU, but these numbers serve as a useful heuristic.

\begin{figure}[!htbp]
  \centering
  \includegraphics[width=\linewidth]{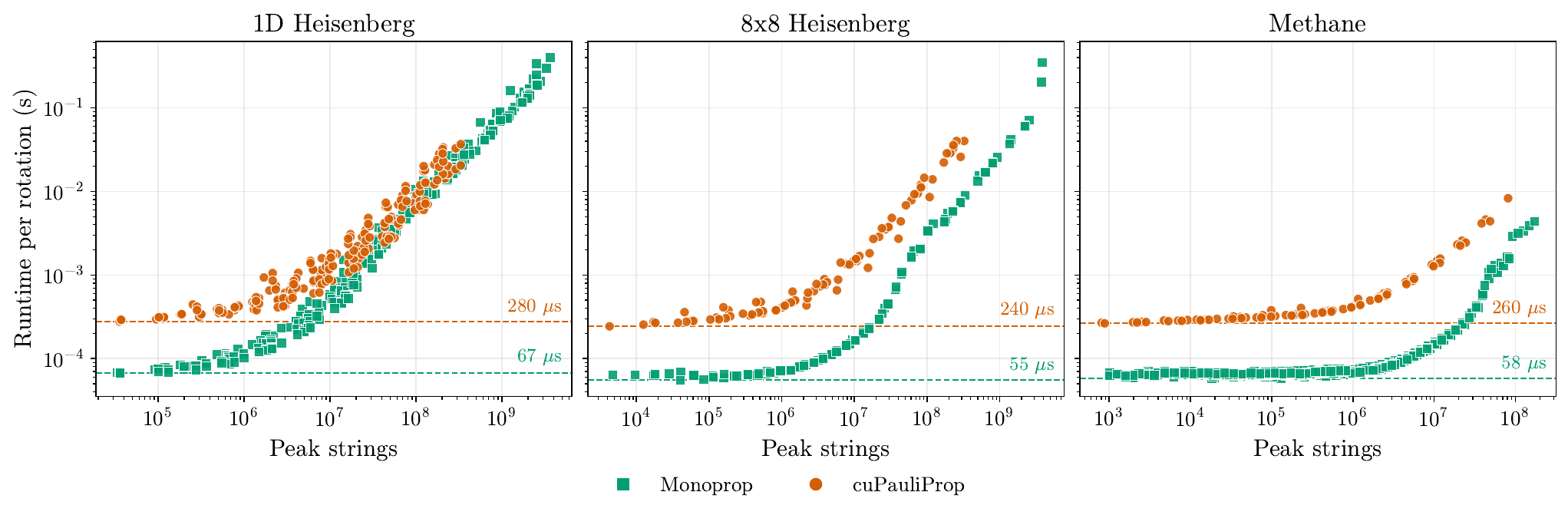}
  \caption{Total runtime divided by number of rotations collected for Monoprop on 64 CPU threads and cuPauliProp on an H100. All simulation times $t$ and coefficient cutoffs $\chi$ are used for each model. Dashed lines are a minimum taken over each method.}
  \label{fig:cupauliprop_fixed_cost}
\end{figure}

\begin{figure}[!htbp]
  \centering
  \includegraphics[width=\linewidth]{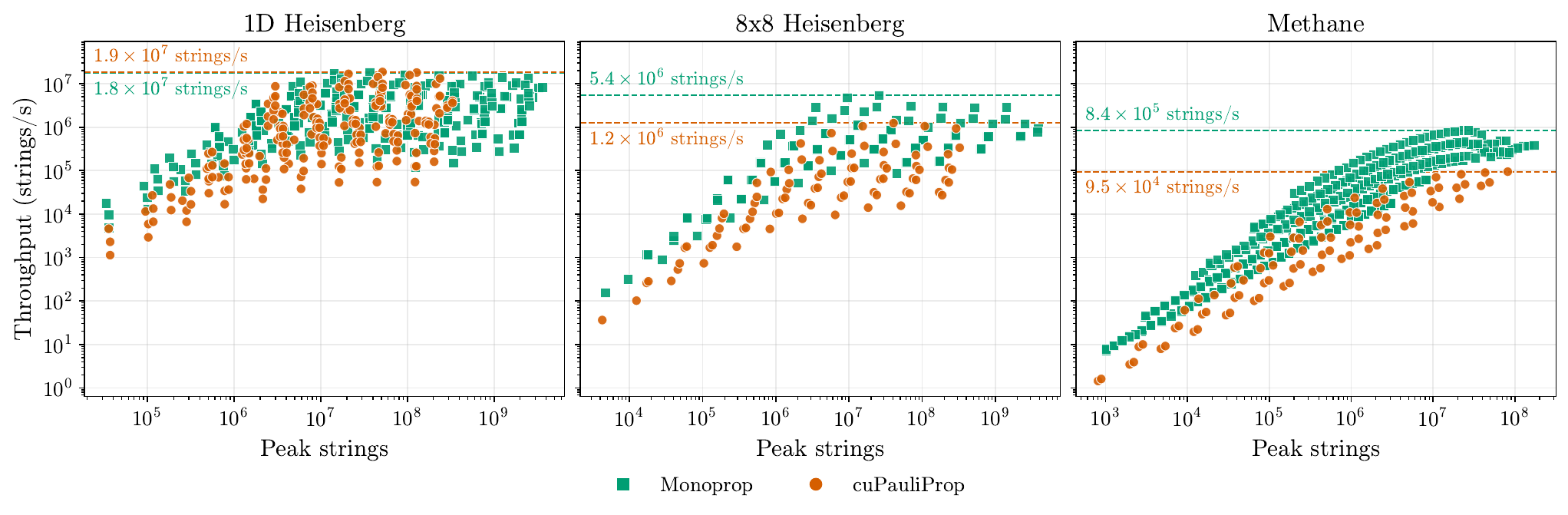}
  \caption{Throughput of cuPauliProp on a H100 and  Monoprop on a 64-core CPU node, dashed lines indicate maximum achieved over all simulations for each method respectively. Scatterplot data includes all collected values of $t$ and $\chi$ for the 1D Heisenberg chain, the $8 \times 8$ Heisenberg lattice and Methane. Note that the maximum throughput achieved by cuPauliProp may not have been achieved by the same simulation configuration for the maximum throughput configuration for Monoprop. Throughput comparisons at equal simulation configurations can be found in \cref{tab:trotter_step_throughput}.}
  \label{fig:cupauliprop_throughput}
\end{figure}

The throughput of each simulator measures the variable cost best when the fixed cost is negligible, which occurs during simulations with many strings and few rotations. The largest operator of a completed cuPauliProp run comes from second order Trotter on the 1D Heisenberg chain with $t = 6$, $dt = 0.25$, $\chi = 7.74 \times 10^{-6}$, and 4,464 individual rotations over 24 Trotter steps. cuPauliProp peaks at 331 million strings and finishes in 91.4 seconds, a throughput of $3.6 \times 10^6$ strings per second. Monoprop peaks at 960 million, as it never removes rows from its hash table, and finishes in 319 seconds, yielding a throughput of $3.0 \times 10^6$. The completed run with the highest cuPauliProp throughput gives $1.9 \times 10^7$ strings per second at a peak of 51.5 million strings. At that same simulation Monoprop records a throughput of $1.5 \times 10^7$ strings per second at 231.6 million strings held. In both runs the fixed cost is at most 9\% of cuPauliProp's runtime and 0.3\% of Monoprop's, so these throughputs measure the variable cost. In these two runs its throughput is 20 and 27\% above Monoprop's. The largest gain at a fixed simulation is 55\%, for second order Trotter at $t = 1.5$ with $dt = 0.25$ and $\chi = 1.29 \times 10^{-5}$, where both operators are still growing at the final time: cuPauliProp holds 106 million strings at $1.6 \times 10^7$ strings per second and Monoprop 183 million at $1.0 \times 10^7$. Performing a scatter plot that records each completed run's throughput against the number of strings, seen in \cref{fig:cupauliprop_throughput}, demonstrates that Monoprop is not only competitive but outperforms cuPauliProp in two out of the three systems we studied. \Cref{tab:trotter_step_throughput} breaks this comparison down by step size, matching each cuPauliProp run to the Monoprop run of the same simulation.

\begin{figure}[!htbp]
  \centering
  \includegraphics[width=\linewidth]{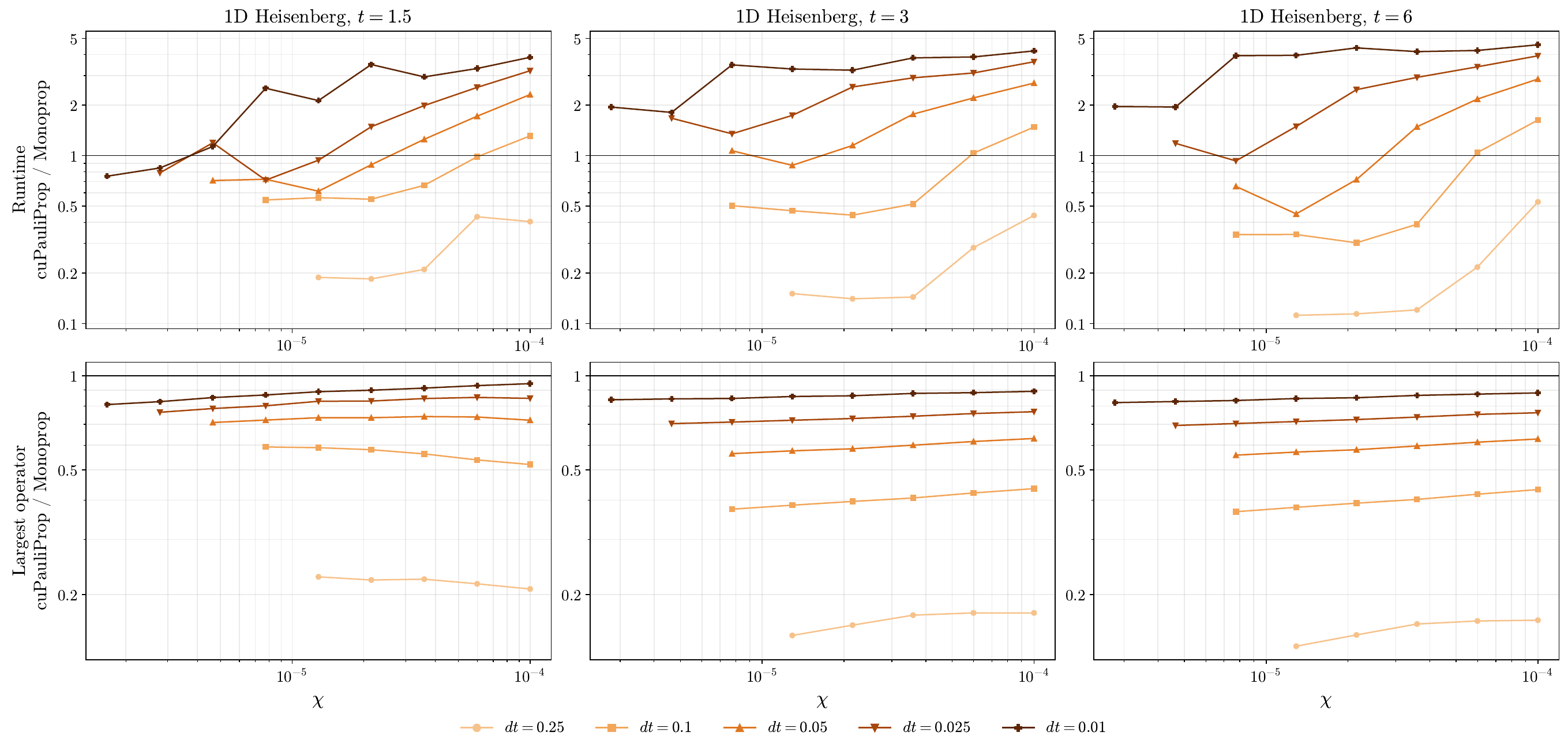}
  \caption{Runtime (top) and largest operator (bottom) ratios for simulating the 1D Heisenberg model using first order Trotter to various times $t$ with cuPauliProp on one H100 and Monoprop on a 64-core CPU node. Below the line at 1, cuPauliProp is faster or holds fewer strings.}
  \label{fig:heisenberg_1d_cupauliprop}
\end{figure}

\begin{table}[!htbp]
  \footnotesize
  \setlength{\tabcolsep}{2.5pt}
  \begin{tabular}{lccccccc}
    \toprule
    \multirow{2}{*}{\textbf{Hamiltonian}} & \multirow{2}{*}{\textbf{Order}} & \multirow{2}{*}{$dt$} & \multirow{2}{*}{\makecell{\textbf{More than}\\ $10^7$ \textbf{strings}}} & \multicolumn{2}{c}{\textbf{cuPauliProp higher}} & \multirow{2}{*}{\makecell{\textbf{Throughput ratio}\\ \textbf{(min / median / max)}}} & \multirow{2}{*}{\makecell{\textbf{Peak / final strings}\\ \textbf{(median / max)}}} \\
    \cmidrule(lr){5-6}
    & & & & all & $\geq 10^7$ & & \\
    \midrule
    1D Heisenberg & 1 & 0.25 & 9/15 & 8/15 & 8/9 & 0.98 / 1.21 / 1.34 & 9.8 / 13 \\
    & 1 & 0.1 & 12/18 & 7/18 & 7/12 & 0.74 / 1.04 / 1.29 & 8.7 / 34 \\
    & 1 & 0.05 & 10/19 & 2/19 & 2/10 & 0.51 / 0.84 / 1.27 & 3.6 / 31 \\
    & 1 & 0.025 & 10/22 & 1/22 & 1/10 & 0.42 / 0.62 / 1.12 & 1.7 / 14 \\
    & 1 & 0.01 & 10/25 & 1/25 & 1/10 & 0.21 / 0.43 / 1.07 & 1.2 / 2.4 \\
    & 2 & 0.25 & 12/18 & 7/18 & 7/12 & 0.77 / 1.15 / 1.55 & 11 / 66 \\
    & 2 & 0.1 & 10/19 & 3/19 & 3/10 & 0.50 / 0.81 / 1.19 & 3.7 / 35 \\
    & 2 & 0.05 & 12/22 & 1/22 & 1/12 & 0.28 / 0.59 / 1.09 & 1.8 / 15 \\
    & 2 & 0.025 & 12/25 & 1/25 & 1/12 & 0.22 / 0.44 / 1.03 & 1.3 / 3.1 \\
    & 2 & 0.01 & 10/28 & 2/28 & 2/10 & 0.19 / 0.47 / 1.13 & 1.0 / 1.8 \\
    \midrule
    $8 \times 8$ Heisenberg & 1, 2 & 0.05--0.0025 & 35/84 & 0/84 & 0/35 & 0.09 / 0.19 / 0.41 & 1.6 / 95 \\
    \midrule
    Methane & 1, 2 & 0.1--0.005 & 11/90 & 0/90 & 0/11 & 0.08 / 0.18 / 0.30 & 1.0 / 1.0 \\
    \bottomrule
  \end{tabular}
  \caption{Throughput statistics compared at equal simulation configurations. The fourth column records how many simulations have peak string sizes larger than $10^7$ strings, a limit chosen to filter small simulations. The cuPauliProp higher column records the number of configurations in which cuPauliProp has a higher throughput, both for all simulations and for only large simulations where throughput should be a significant portion of runtime. The final column is a measure of the effects of truncation at these large simulations, recording how many strings are contained in the peak size of the operator over the operator at the end of the simulation. Minimum values of this last column are $1$, as peak sizes cannot be below final sizes.}
  \label{tab:trotter_step_throughput}
\end{table}

The above throughput considerations point to the unfortunate conclusion that any runtime gains observed by cuPauliProp appear to be the result of different truncation strategies and are not a fundamental acceleration via GPU hardware. A known side effect of truncation in Pauli propagation techniques is that a large enough step size will eventually lead to a decay of all strings for any fixed $\chi$. To see this, note that a rotation on a string must multiply the coefficient of that string by at most $\cos(2 h_i dt) < 1$, meaning the amplitude decays exponentially with the number of applied rotations. This is then observed as the number of strings held in a simulation peaking in the middle and then slowly decaying to 0. This decay is avoided by Monoprop by not dropping any strings and this then leads to faster runtimes for cuPauliProp, which does remove strings. \Cref{fig:heisenberg_1d_cupauliprop} shows cuPauliProp's runtime and largest operator relative to Monoprop's on the chain. The simulation where cuPauliProp is the fastest relative to Monoprop is $\chi = 1.29 \times 10^{-5}$ at $t = 6$, first order Trotter at $dt = 0.25$ for the 1D Heisenberg model. Here cuPauliProp completes the simulation 8.9 times faster than Monoprop, in 17.3 seconds compared to 154.2 seconds, which is also reflected in the operator size: the final operator stored by cuPauliProp is 11.9 million strings compared to Monoprop's 935.6 million. cuPauliProp reached a peak of 127.9 million strings at $t = 1.5$, indicating a 10 times reduction in size from its peak, which roughly correlates with the speedup observed. Truncation effects are clearly correlated with throughput advantages, as seen in \cref{tab:trotter_step_throughput} where decreases in peak over final number of strings occur in the same step sizes in which throughput decreases occur as well.

Given the complexity of Pauli propagation implementations it is challenging to determine if this lack of GPU acceleration is intrinsic to Trotter techniques or is a byproduct of specific implementation choices. As cuPauliProp and BlueQubit are closed source we cannot inspect either. BlueQubit only offers its GPU simulator as a paid service and so was not included in our comparisons. The evidence we do have on their performance, presented from their benchmark~\cite{Mazumder2026BenchmarkingZeroSetup} in \cref{sec:gpu-kicked} below, points to similar throughputs but with fixed costs lower than cuPauliProp's and higher than Monoprop's. From our own experimentation with Trotter and from Monoprop's own documentation~\cite{miller2026monoprop} it appears that one of the significant innovations that leads to such fast performance of CPU implementations is the development of efficient anticommutation indices. These data structures essentially store the ``transpose'' of the operator. Instead of storing which qubits a given string has active, the anticommutation index stores for each qubit the strings that have it active. For instance, $O = X_0 + Z_0 X_1$ would have 4 qubit rows, one $X$ and one $Z$ per qubit, and the first string would be present in the $X$ row for qubit zero and the second string would be present in the $Z$ row for qubit zero and the $X$ row for qubit one. More precisely, both Propaq~\cite{belagali2026propaqpythonpackageheisenberg} and Monoprop~\cite{miller2026monoprop} store this index in a Roaring bitmap fashion~\cite{chambi2016roaring} where each qubit row can be stored in either a dense or sparse representation based on the number of strings for that qubit. This allows them to query a rotation's $H_i$ to determine which strings in the table anticommute with it with $k$ bitmap operations, where $k$ is the Hamming weight of the Pauli string $H_i$. Using this reduces memory traffic significantly as the entire operator does not need to be scanned, and therefore loaded from memory to the CPU, every rotation. Although it is possible to test whether cuPauliProp implements such a data structure by performing a single rotation and changing the number of strings in the operator, we did not perform this test and can neither confirm nor deny the use of such a data structure.

The throughputs in \cref{fig:cupauliprop_throughput} are consistent with anticommutation indices providing an advantage for Monoprop. Among runs with more than $10^7$ peak strings the median throughput of Monoprop is 1.8 times that of cuPauliProp on the 24-qubit chain and 5.5 times on the 64-qubit lattice. Every rotation in these circuits acts on one or two qubits, so only strings active on those qubits can anticommute with it. When the strings act on few qubits, the share of the operator that anticommutes with a given rotation falls roughly as one over the number of qubits. Monoprop proves this for evenly spread operators and measures it on a kicked Ising chain, where a gate anticommutes with 15\% of the strings at 32 qubits but only 0.46\% at 1024, and its time per string falls accordingly while that of a code that scans every string grows~\cite{miller2026monoprop}. With an anticommutation index the work of a rotation grows with the number of anticommuting strings, while a scan of the whole operator grows with all of them, so an implementation without an index should fall further behind as the number of qubits grows. The gap grows by a factor of about 3 from the chain to the lattice, close to the ratio of 64 to 24 qubits. We do not draw the same comparison for Methane, where many of the runs are dominated by the fixed costs of its 6,915 rotations per step, and where the Jordan-Wigner encoding gives the Hamiltonian long strings for which an index saves less~\cite{miller2026monoprop}. The chain and lattice also differ in connectivity, step sizes and operator structure, so we take this as consistent with, rather than evidence for, the absence of an anticommutation index in cuPauliProp.

Accelerating Trotter on a GPU therefore seems to require highly parallelized anticommutation indices that can operate efficiently under aggressive truncation strategies. One of the conclusions drawn from Monoprop is that not eliminating any rows, i.e.\ not truncating strings already stored, from the operator hash table allows it to keep row numbers stable in the anticommutation index. This is beneficial because, if a row is removed from a hash table, it must first be swapped with the last element in the table or all rows above it must be moved downward to keep the rows contiguous. This would be a bottleneck for a parallelized hash table. Either multiple threads that truncate at the same time must claim the last row for swapping, or a separate kernel must apply the removals and swaps in a batch after each rotation. This batching procedure could be efficient, but it may add to already high fixed costs. Even without the row removal issues that truncation causes, updating an anticommutation index with new rows presents potential thread conflicts. If two new strings are created that share an active qubit, for instance suppose $X_0 Z_1 Z_2 Z_3$ and $X_0 X_1 X_2 X_3$ are created by different threads operating in parallel, they both have to update the $X_0$ qubit row in the anticommutation index, potentially at the same time. We can only speculate how significant this thread contention could be, but every string that anticommutes with $H_i$ must be active on the support of $H_i$, so the new strings of a rotation all update the rows of the same few qubits and there is reason to suggest it may be significant. With or without truncation, it appears that implementing this crucial data structure for improving GPU based Trotter propagation methods could be challenging.

\subsection{Liouvillian}
\label{sec:gpu-liouvillian}

The main unit of work for Trotter based propagations, an individual rotation by $e^{i h_i H_i dt}$, presents a bottleneck for parallelization. Not only is the work performed by rotating a given term $(c_i, O_i)$ cheap, as only one complex coefficient needs to be updated and a new Pauli string created through a few bitwise exclusive-or operations, but each gate $H_i$ anticommutes with a vanishingly small percentage of terms in the operator~\cite{miller2026monoprop}. The Liouvillian instead organizes the computational work around commutators $[H, O]$, which are significantly larger individually than rotations but provide a better match for parallel hardware. In this section we demonstrate how increasing levels of parallelization, first through increasing CPU threads, then moving to a single GPU, and finally to multiple GPUs, improve simulator performance. For multiple GPUs we adopt the sharding approach used to parallelize over CPU threads. For brevity we do not plot any error or overlap data as each of these hardware implementations computes nearly identical quantities. Across the 1 to 64 CPU threads and the 1 to 8 H100s the error $\mathcal{E}(t)$ varies by at most $11 \chi$, which is about an order of magnitude less than $\mathcal{E}(t)$ itself. We analyze each of these hardware configurations through the same fixed and variable cost analysis performed in \cref{sec:gpu-trotter}.

\begin{figure}[!htbp]
  \centering
  \includegraphics[width=\linewidth]{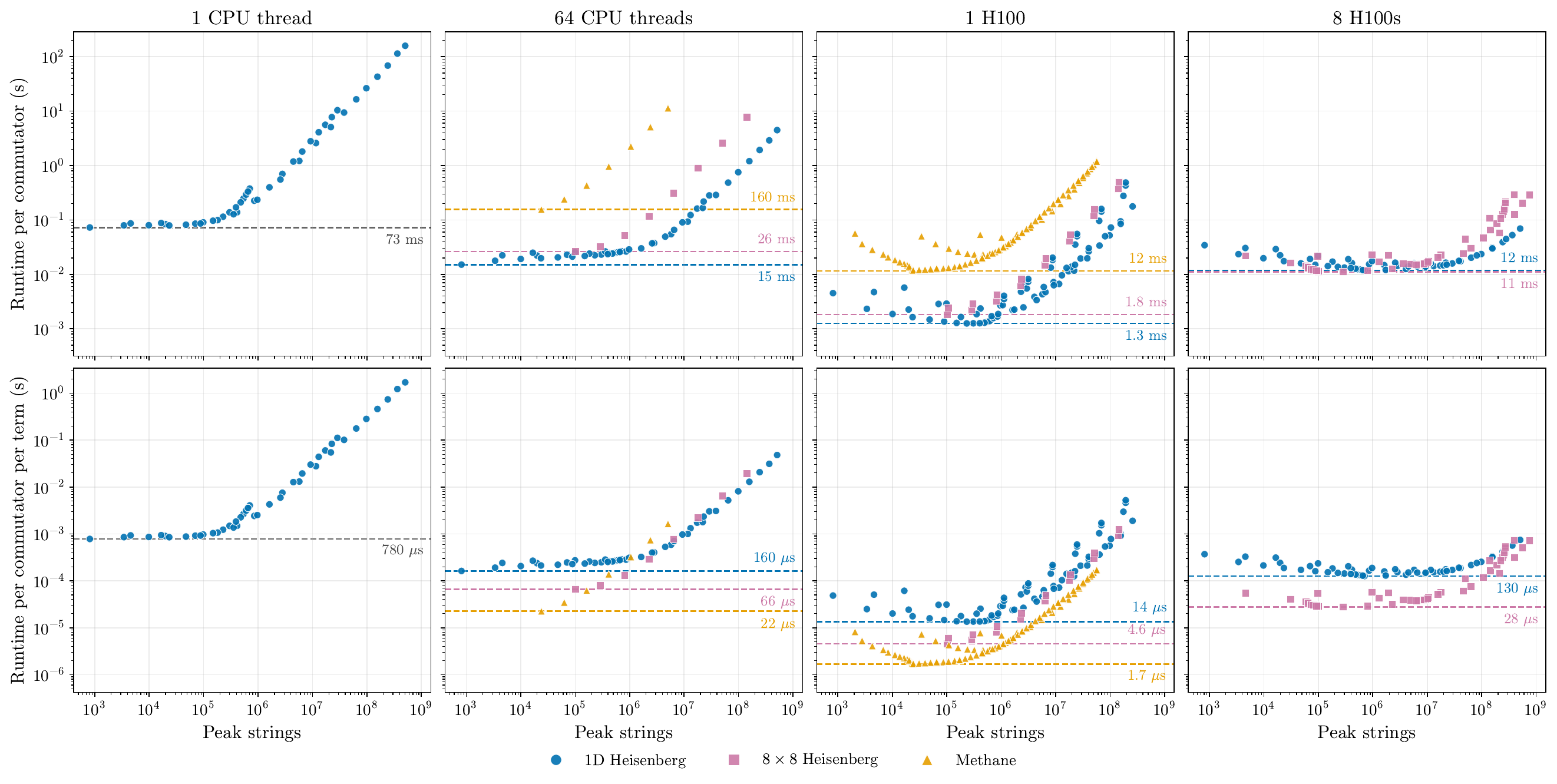}
  \caption{Runtime per commutator of the Liouvillian on one CPU thread, 64 CPU threads, one H100 and 8 H100s against the peak number of strings. The bottom row divides the top row by the number of terms in the Hamiltonian, 93 for the 1D Heisenberg chain, 400 for the $8 \times 8$ Heisenberg lattice and 6,915 for Methane, to determine an estimated fixed cost per term. Data is collected across many final times and truncation cutoffs $\chi$, with each point a separate run. The 1D Heisenberg chain is presented on every device, the $8 \times 8$ Heisenberg lattice on 64 CPU threads and the H100s, and Methane on 64 CPU threads and one H100. The dashed lines indicate the lowest value achieved on each configuration.}
  \label{fig:liouvillian_fixed_cost}
\end{figure}

To start we define the parallel structure we use for both the CPU and GPU implementations. On the CPU we use a sharded structure as described in \cref{sec:gpu}. The operator $O$ is split into distinct parts $O = \sum_s O^{(s)}$ and a given thread owns a single shard $O^{(s)}$, as determined by the hash function of each Pauli string. The commutator then parallelizes over shards as $[H, O] = \sum_s [H, O^{(s)}]$ with new terms $[H_i, O_j]$ being communicated to respective owner shards via outboxes in shared memory. The GPU, described in \cref{sec:gpu-architecture}, instead assigns each thread a single Pauli string $O_j$ of $O = \sum_j c_j O_j$ and computes the entire commutator $[H, O_j]$. This much larger unit of work per thread is beneficial for three reasons. First, each string is read from memory only once per commutator. A thread keeps $O_j$ and $c_j$ in registers while testing them against every term of $H$, compared to Trotter which must load each $(c_j, O_j)$ separately for each rotation it anticommutes with. Second, this kernel is capable of hiding memory latency as well as a GPU allows, we observe a warp occupancy of 99.6\%. This means every thread of the GPU is being used and waiting on a load from device memory, see \cref{sec:gpu-architecture} for details of this kernel. Third, the fixed cost is paid once per commutator rather than once per term of $H$, which on one H100 brings it to 14 microseconds per term of the 1D Heisenberg chain against 240 to 280 microseconds per cuPauliProp rotation (\cref{fig:liouvillian_fixed_cost}, \cref{fig:cupauliprop_fixed_cost}). A whole commutator costs as little as 1.3 milliseconds, about the cost of five rotations and consistent with the five individual kernel launches the Liouvillian makes per commutator (scale, commute, add, truncate, and measure).

\begin{figure}[!htbp]
  \centering
  \includegraphics[width=\linewidth]{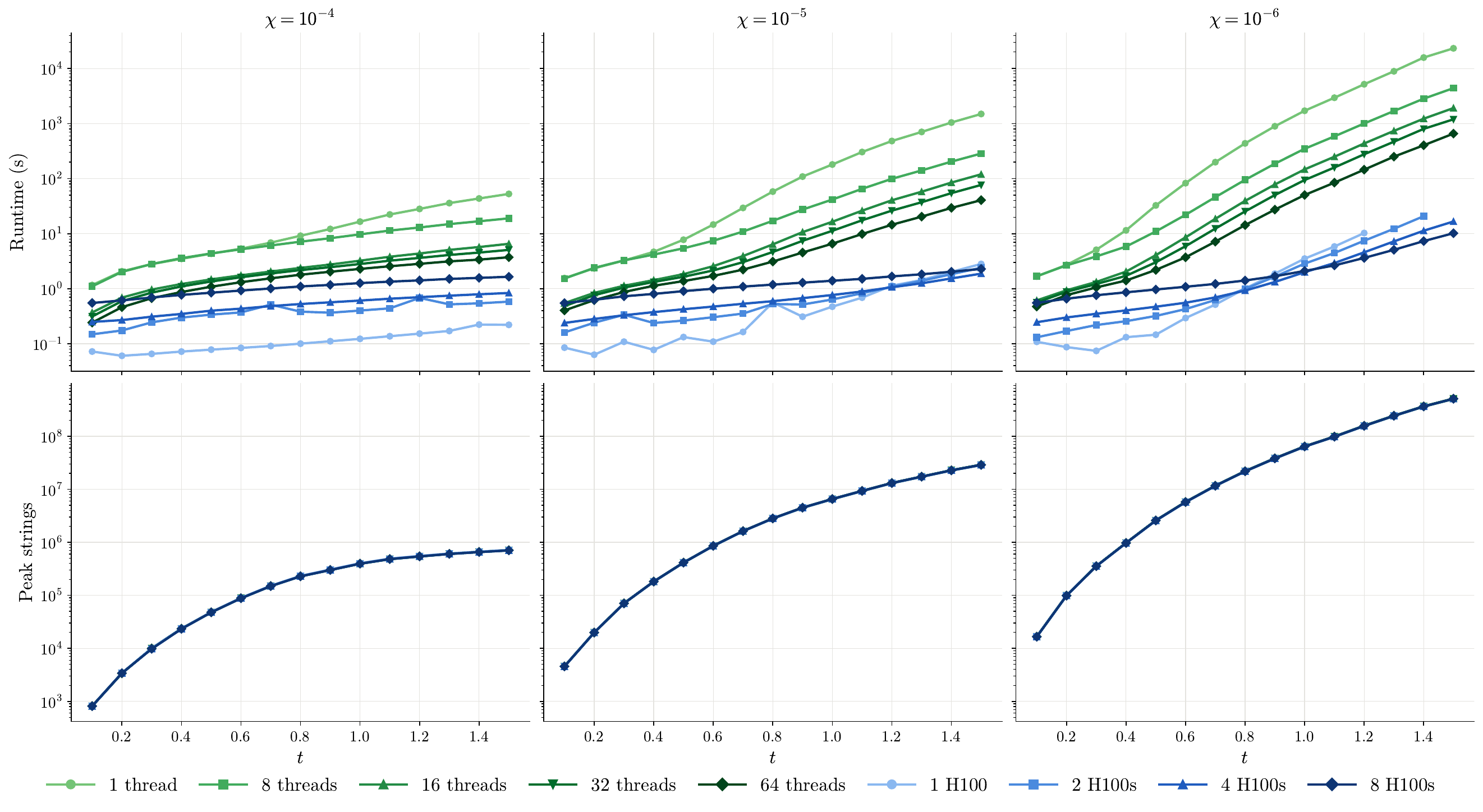}
  \caption{Runtime (top) and peak number of strings (bottom) of the Liouvillian as a function of $t$ on 1 to 64 CPU threads (green) and on 1, 2, 4 and 8 H100s (blue) for the 24 site Heisenberg chain with $O = Z_4 Z_5$. The peak number of strings for each method overlap, indicating they compute the same operators up to negligible differences. Runs that ran out of memory are left out.}
  \label{fig:liouvillian_devices_time}
\end{figure}

The runtime and number of strings data we record for the 1D Heisenberg can be seen for both CPU and GPU implementations in \cref{fig:liouvillian_devices_time}. As the operators simulated grow we observe clear separations in runtime between the number of threads in CPU implementations along with the number of GPUs used, indicating that throughput starts to impact runtime more than fixed costs. At the largest operator that each hardware configuration completed, $t = 1.2$ and $\chi = 10^{-6}$, going from 1 CPU thread to 64 gave a speedup of 35.6, a parallel efficiency of 56\%. Moving further a single GPU provides a further speedup of 14.1 times faster than 64 CPU threads, and sharding over 8 GPUs provides an additional speedup of 2.8 on top of the previous one. In total, 8 H100 GPUs provide a 1,431.0 times speedup over a single CPU thread, indicating significant advantages to parallelism.

One of the first advantages we observe in increasing parallelism is that the fixed costs per commutator decrease while adding more threads. Seen in \cref{fig:liouvillian_fixed_cost}, the minimum time taken per commutator exhibits a clear minimum as the number of strings processed in a simulation decreases. To see why, consider a minimal simulation that requires computing the commutator of $H$ with an observable $O$ containing only 64 strings. With one thread each pair $[H_i, O_j]$ must be checked, whereas with 64 threads the work can be divided into $[H, O_j]$ per thread. The benefits of this can be seen as the runtime per commutator goes from 73 to 15 milliseconds (ms). Although this indicates a speedup, the fact that the speedup is a little less than 5 times for an increase in threads by 64 times indicates that communication costs may be adding significant overhead. When moving to a single GPU we observe a further reduction in the fixed costs to 1.3 ms, further verifying the benefits seen in the CPU case, and again communication costs bite into improvements when moving to 8 GPUs, as these costs increase to 11 ms.

\begin{table}[!htbp]
  \begin{tabular*}{0.75\linewidth}{l@{\extracolsep{\fill}}rrrr}
    \toprule
    \multirow{2}{*}{$\chi$} & \multicolumn{4}{c}{\textbf{Runtime in seconds (speedup over the previous column)}} \\
    \cmidrule(l){2-5}
    & 1 CPU thread & 64 CPU threads & 1 H100 & 8 H100s \\
    \midrule
    $10^{-4}$ & 28.1 & 2.8 (9.9) & 0.153 (18.5) & 1.41 (0.11) \\
    $10^{-5}$ & 482.4 & 14.5 (33.2) & 1.13 (12.8) & 1.67 (0.68) \\
    $10^{-6}$ & 5,180.1 & 145.4 (35.6) & 10.3 (14.1) & 3.62 (2.8) \\
    \bottomrule
  \end{tabular*}
  \caption{Runtime of the Liouvillian to $t = 1.2$ on one CPU thread, 64 CPU threads, one H100 and 8 H100s for the 24 site Heisenberg chain with $O = Z_4 Z_5$. $t=1.2$ was chosen as it was the last value of $t$ that each configuration completed a $\chi = 10^{-6}$ simulation. Each speedup is over the column to its left.}
  \label{tab:liouvillian_devices}
\end{table}

We argue that the runtime per commutator is not quite the appropriate fixed cost regime when comparing to Trotter. Because Trotter, especially a GPU implementation, has fixed cost overheads \emph{per rotation} we should instead compare the fixed costs per term of $H$. We compute this by dividing the runtime per commutator in the first row of \cref{fig:liouvillian_fixed_cost} by the number of terms in $H$ to get row 2. Moving across columns does not affect relative ratios between hardware implementations of the Liouvillian, as we are just scaling the numbers, but it does change the comparison to Trotter. At the largest system we have GPU fixed cost data for, Methane with 6,916 terms, a single H100 is capable of processing a full commutator in a minimum of 12 ms, giving a compute overhead per term of 1.7 microseconds. Compared to Monoprop's 58 microseconds per rotation this is a 34 times reduction and compared to cuPauliProp's 260 microseconds this is a 153 fold reduction.

\begin{figure}[!htbp]
  \centering
  \includegraphics[width=\linewidth]{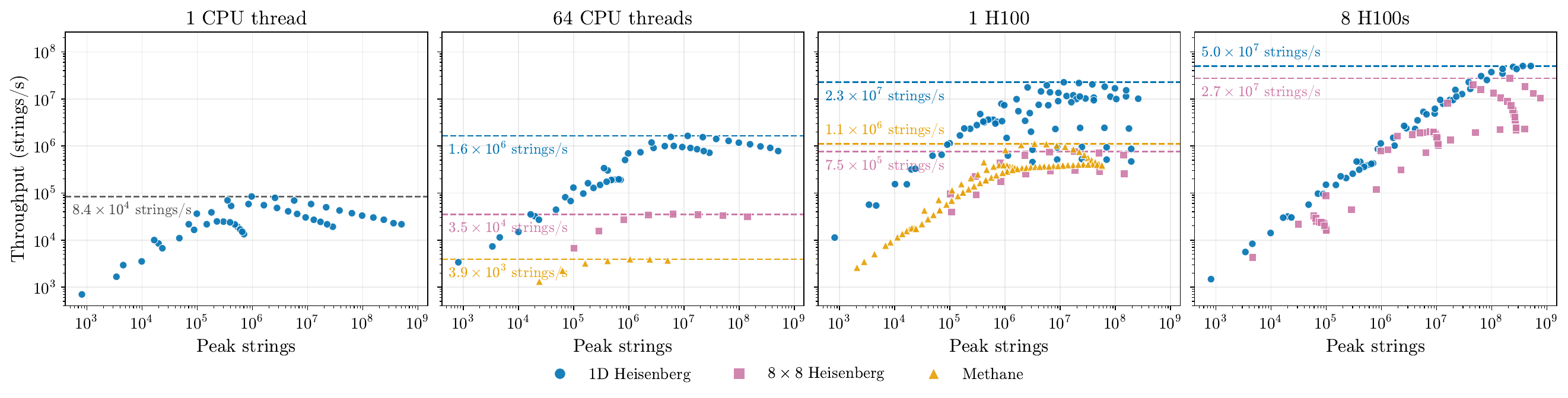}
  \caption{Throughput of the Liouvillian as a function of the peak number of strings with one point per run configuration over all completed times $t$ and cutoffs $\chi$. Dashed lines indicate the maximum throughput on each device per Hamiltonian. The nonlinear increase for 8 H100s on the $2 \times 2$ Heisenberg model over 1 H100 does not have a clear explanation, although we note that larger operator sizes were achieved due to more memory available.}
  \label{fig:liouvillian_throughput}
\end{figure}

Although reduced fixed costs can help explain the speedups observed for the largest Hamiltonians, such as Lithium Hydride where a Liouvillian on a single H100 runs 6.8 to 70.2 times faster than Monoprop on 64 CPU threads, it does not capture the benefits observed once the operators become large relative to $H$. For this we need to understand the variable costs. The throughput, as shown in \cref{fig:liouvillian_throughput}, demonstrates clear advantages when increasing the parallelism within the CPU, which we measured for the 1D Heisenberg chain, and when moving from 64 CPU threads to a GPU, which we measured for the 1D Heisenberg chain, the $8 \times 8$ Heisenberg lattice and Methane. We also compare the single H100 throughputs of all three with the Trotter throughputs computed in \cref{sec:gpu-trotter}.

Tabulating the ratio we see that the Liouvillian is very similar to Monoprop for the 1D Heisenberg and Methane models but has lower throughput than Monoprop and cuPauliProp on the $8 \times 8$ Heisenberg lattice. One thing to note is that the throughput for the Trotter based methods contains an implicit maximization over all step sizes and does contain large step sizes that have significantly higher error. An accurate comparison would only compare throughput for simulations that achieve the same error, but for the purpose of demonstrating GPU acceleration of the Liouvillian our data is sufficient.

\begin{table}[!htbp]
  \setlength{\tabcolsep}{7pt}
  \begin{tabular}{lcccccc}
    \toprule
    \multirow{2}{*}{\textbf{Hamiltonian}} & \multicolumn{3}{c}{\textbf{Trotter}} & \multicolumn{3}{c}{\textbf{Liouvillian}} \\
    \cmidrule(lr){2-4} \cmidrule(lr){5-7}
    & 64 CPU threads & 1 H100 & GPU speedup & 64 CPU threads & 1 H100 & GPU speedup \\
    \midrule
    1D Heisenberg & $1.80 \times 10^7$ & $1.86 \times 10^7$ & 1.04 & $1.63 \times 10^6$ & $2.25 \times 10^7$ & 13.8 \\
    $8 \times 8$ Heisenberg & $5.39 \times 10^6$ & $1.24 \times 10^6$ & 0.23 & $3.54 \times 10^4$ & $7.54 \times 10^5$ & 21.3 \\
    Methane & $8.38 \times 10^5$ & $9.48 \times 10^4$ & 0.11 & $3.93 \times 10^3$ & $1.12 \times 10^6$ & 285 \\
    \bottomrule
  \end{tabular}
  \caption{Highest throughput in strings per second, not normalized by Trotter steps or number of commutators, for Trotter and the Liouvillian on 64 CPU threads and one H100, with the speedup of the H100 over the 64 CPU threads for each. Large increases in throughput for Methane may be attributable to the number of terms in the Hamiltonian as Methane has roughly 17 and 74 times as many terms as the $8 \times 8$ and 1D Heisenberg models respectively. No claims in this paper rely on this particularly high throughput increase.}
  \label{tab:throughput_ratios}
\end{table}

\section{Conclusion}
\label{sec:conclusion}

Pauli propagation has developed from theoretical insights in quantum complexity theory to a capable and general purpose quantum simulator. These capabilities have been developed primarily through the simulation of Trotter circuits, which has built the limitations of Trotter-Suzuki formulas into Pauli propagation simulators. For instance, the coupling between truncation effects and step sizes has been well documented~\cite{beguvsic2025real} and makes choosing a step size challenging. The decomposition that Trotter introduces into many small rotations means that extra fixed costs of GPU kernels compound for Hamiltonians that require small step sizes, and as a result there have yet to be convincing GPU speedups demonstrated~\cite{monoprop_benchmarks}. Throughout we have shown that by utilizing a different expression for the Heisenberg evolution $O(t)$ a different propagation algorithm can be implemented that solves many of these issues. This algorithm is more amenable to GPU acceleration, provides significant speedups for large hamiltonians, such as quantum chemistry and the SYK model, and eliminates any extra algorithmic tuning.

One of the primary difficulties we encountered with our implementation of the Liouvillian is the complexity of the engineering required along with limitations of device memory. Although a CPU implementation that could take advantage of larger memory is possible, we found the method particularly well suited to a GPU implementation with a 12.8 to 18.5 times runtime speedup of a single H100 over 64 threads on two AMD EPYC 7502 processors (\cref{tab:liouvillian_devices}). As a result, most of the simulations we benchmarked had to fit on the 80 GB of device memory on the H100 system, as opposed to the 256 GB of memory accessible to a CPU node. Although this could be potentially alleviated with staging of an operator between host and device memory or sharding an operator over multiple GPUs, the communication adds overheads that only pay off for the largest operators, where 8 GPUs gave up to a 2.8 times speedup (\cref{tab:liouvillian_devices}). For simplicity we ran our comparisons on a single GPU. Although the 80 GB may only seem to be roughly a third of the 256 GB available to a CPU node we found that the additional overheads required of the Liouvillian, at least 136 bytes per string for our GPU implementation compared to at most 66 for Monoprop, made this ratio roughly 3 times worse and led to almost an order of magnitude smaller total number of strings available.

The limited device memory led us to deliberately study relatively short times at higher accuracies. As this method is relatively new, we decided that understanding how the accuracy of the method scales with the truncation cutoff $\chi$ was more important in establishing the validity of the techniques than understanding low accuracy $t$ scaling. We did manage to determine some promising initial results for scaling $t$ for the Heisenberg model but did not approach $t \approx 100$ values that physicists may be interested in~\cite{beguvsic2025real}. We believe that this limitation to device memory can be overcome, first through more efficient hash table design as outlined in \cref{sec:gpu-architecture} and second through better sharding of the operator over multiple memory stores. For instance, the use of linear hash functions to assign operators to multiple nodes in~\cite{miller2026monoprop} could be used to segment an operator over pages in host memory. The application of a commutator $[H, O_j]$ then would have a deterministic effect on which terms of a page $O_j$ end up in other pages. Similarly an operator could be segmented by the value of the Pauli strings on a few particularly chosen qubits. An application of the commutator could then be divided by the effect of each term $H_i$ on these qubits and appropriate pages could be loaded onto the GPU in advance. Although these are hypothetical proposals, given the ease of parallelization of computing commutators we believe there is sufficient flexibility in overcoming the constraints imposed by GPU memory.

Another potential avenue for improvement, of both Trotter and Liouvillian based propagations, would be the utilization of randomized simulations. For instance, the fixed costs associated with the long tails of quantum chemistry Hamiltonians could be a core contributor to inflated runtimes. This has been a known problem in algorithms for quantum computers and recently proposed methods combine Trotter with randomized rotations to greatly reduce the number of rotations~\cite{hagan2023composite}. These methods were recently shown to be gate optimal for particular systems by Zlokapa, Allen, and Harrow~\cite{zlokapa2026optimal}. These techniques could be directly applied to Pauli propagation and preliminary studies re-introducing randomness back into Pauli propagation from the initial developments of Rall~\cite{rall2019pauli} have shown promise~\cite{rudolph2026pushingmemorybarrierpropagation}. We note that the randomness introduced by Rudolph et al.~\cite{rudolph2026pushingmemorybarrierpropagation} is geared towards truncation and not over the rotations applied. It is unclear if randomizing over the rotations performed, as is done in quantum algorithms~\cite{campbell2018random}, would make Trotter relatively more competitive in chemistry settings over the Liouvillian, as similar ideas could be applied to make computing commutators potentially more efficient as well.

A further advantage of the Liouvillian, which does not carry over naively to Trotter, is the extension to bases in which only the commutator structure is known. The method needs only commutators $[H_i, O_j]$ and the addition of terms $\sum_j c_j O_j$, and since addition is performed by the hash table, the only new primitive is the commutator. Although we studied Pauli operators in this paper the extension to Majorana operators is very straightforward, as Majorana strings also either commute or anticommute. If they anticommute, then $[M_i, M_j] = 2 M_i M_j$. This can clearly be extended to various bases where only the commutator structure $[B_i, B_j] = \gamma_{ijk} B_k$ is known, for instance angular momentum for quantum rotors~\cite{sachdev1995quantum,sachdev1999quantum}. This does not appear to carry over naturally to Trotter unless the rotation $e^{i B_i \theta} O_j e^{-i B_i \theta}$ can be computed similarly. The identity $B_i^2 = I$ might fail in this new basis, and with it the standard reduction $e^{i B_i \theta} = \cos(\theta) I + i \sin(\theta) B_i$. The reduction to commutators could be done in a similar manner as our overall reduction
\begin{equation}
  e^{i B_i \theta} O_j e^{-i B_i \theta} = \sum_k c_k(\theta) T_k(\cL_{B_i}) \circ O_j,
\end{equation}
but this would most likely be an inefficient version of the Jacobi-Anger expansion of the total Hamiltonian.

A potentially promising application of these techniques is in the simulation of open quantum systems. As noted in the introduction, similar ideas to Pauli propagation have been used to simulate a Lindblad equation using a Runge-Kutta solver~\cite{broers2026exclusive}. The Lindblad master equation modifies Liouville's equation with dissipative terms and can be written in diagonal form as
\begin{equation}
  \frac{d}{dt} \rho = -i [H, \rho] + \sum_i \gamma_i \left(L_i \rho L_i^{\dagger} - \frac{1}{2} \left(L_i^{\dagger} L_i \rho + \rho L_i^{\dagger} L_i\right)\right) := \cL_{\mathrm{open}} \circ \rho,
\end{equation}
where $L_i$ are user-chosen jump operators and constitute a significant design problem when developing open systems algorithms. This is essentially a modification of the Liouvillian superoperator to $\cL_{\mathrm{open}}$ and the solution can be expressed $\rho(t) = e^{t \cL_{\mathrm{open}}} \circ \rho$ which could then similarly be approximated via a Jacobi-Anger approximation. This is a bit more challenging than the methods we explored for the time-independent Schrödinger equation, as the superoperator is now not necessarily Hermitian, but given the applicability of the Jacobi-Anger expansion to imaginary time evolution this could provide a structured approach to estimating thermal properties of quantum systems. Extensions of Pauli propagation have been developed for estimating ground states via variational approaches~\cite{shrikhande2026stronglycorrelated,monaco2026pretraining} and imaginary time evolutions~\cite{gomezlurbe2026imaginary,rudolph2026thermal}, but direct simulation of open system dynamics has remained sparse, with the closest work treating noisy circuits, where local noise channels damp high-weight strings~\cite{fontana2025classical,schuster2024polynomial,angrisani2026arbitrary,teng2025symmetry}.

Overall, we have demonstrated that utilizing the Jacobi-Anger expansion improves upon existing Trotter based dynamics in both practical and algorithmic ways. Practically, the Liouvillian simulator does not require tuning an accuracy parameter that is as tightly coupled to the truncation error as the Trotter step size $dt$ is to $\chi$. This eliminates the risk of choosing a step size that is too large and paying the price in unknown algorithmic error or one that is too small and losing both runtime and truncation error. Algorithmically, the Liouvillian requires fewer commutators with $H$ than Trotter requires first order steps in systems, such as quantum chemistry and the SYK model, that do not exhibit commutator structure within the Hamiltonian terms. Finally, organizing the work around commutators $[H, O]$, which have a highly parallel structure, allows us to take advantage of GPU acceleration to provide significant runtime improvement for these complex systems.

\bigskip
\noindent\textbf{Data Availability}

\noindent Data is available on request and currently under internal processes to be open sourced along with an implementation of the algorithms used.

\medskip
\noindent\textbf{Acknowledgements}
I would like to thank Nathan Wiebe for valuable discussions and feedback during the development of this manuscript, along with his observation that these techniques can be extended to linear bases that Trotter may not be able to simulate in a Pauli propagation framework, as well as Joonho Lee for his generosity and hospitality hosting me during parts of this research. This material is based upon work supported by the
U.S. Department of Energy, Office of Science, National
Quantum Information Science Research Centers, Quantum Science Center (QSC), and PNNL’s Quantum Algorithms and Architecture for Domain Science (QuAADS)
Laboratory Directed Research and Development (LDRD)
Initiative. Pacific Northwest National Laboratory is a multi-program national laboratory operated under Contract No.\ DE-AC05-76RL01830. Compute resources were provided via PNNL Institutional Computing.
\medskip

\noindent\textbf{AI Usage Statement}

\noindent This project began as a hand-coded CPU implementation of Pauli propagation via the Jacobi-Anger approximation of $e^{-i H t}$ for use in studying convergence rates of repeated interactions models. Various models of Claude (Opus 5, Sonnet 5, Opus 5.5 and Sonnet 5.5) were then used to study GPU accelerations of the contractions resulting from the decomposition of $\bra{\psi} e^{i H t} O e^{-i H t} \ket{\psi}$ into Chebyshev polynomials $T_k(H)$. While investigating the use of this GPU implementation in the Hastings-Haah-Kothari-Low (HHKL) lattice algorithm~\cite{Haah_2021} Claude was asked to brainstorm optimizations of these kernels, specifically using the Jacobi-Anger approximation, in which the Liouvillian was suggested. A CPU variant was then written by myself, including the hash table design outlined in \cref{sec:gpu-architecture}, and CUDA and Metal variants of the code were then developed by Claude. These implementations were then iteratively optimized with the use of Claude. GPU code was validated against hand-coded CPU implementations and exact references. The manuscript was written by myself with feedback from Claude. The theorems of \cref{sec:ja-evaluation} were developed iteratively after Claude pointed out a mistake in the intuition that spectral norm bounds carried over to the superoperator trivially. All plots were generated by Claude. I have reviewed all data and take full responsibility for the contents of this manuscript.

\bibliography{bib}

\appendix
\crefalias{section}{appendix}
\crefalias{subsection}{subappendix}

\section{Jacobi-Anger Evaluation}
\label{sec:ja-evaluation}

In this appendix we provide details for how we evaluate the Jacobi-Anger expansion of \cref{eq:ja_definition}. We first show that the degree bound of Gilyén et al.~\cite{gilyen2019quantum} for the propagator $e^{i H t}$ carries over to the Liouvillian, which fixes the algorithmic error before a simulation starts. We then describe the two evaluation methods we implemented, a forward recursion that records the overlap of every Chebyshev polynomial and Clenshaw's algorithm, and study the error each of them accumulates from truncation. We compare the two methods at the end of this appendix, finding the forward evaluation method favorable.

Both methods rely on the recursive definition of the Chebyshev polynomials, which we apply to the normalized Liouvillian $\tL := \cL / \Lambda$,
\begin{equation}
  \begin{aligned}
    T_0(\tL) \circ O &:= O \\
    T_1(\tL) \circ O &:= \tL \circ O \\
    T_k(\tL) \circ O &:= 2 \tL \circ T_{k - 1}(\tL) \circ O - T_{k - 2}(\tL) \circ O.
  \end{aligned}
  \label{eq:chebyshev_superoperator_def}
\end{equation}
Given these polynomials we can compute the overlap $\tr(M \cdot O(t))$ with an operator $M$ via linearity
\begin{equation}
  f(t) = \tr(M \cdot O(t)) \approx J_0(\Lambda t) \tr(M O) + 2 \sum_{k = 1}^{D} i^k J_k(\Lambda t) \cdot \tr(M \cdot T_k(\tL) \circ O).
\end{equation}
To compute these traces we use the fact that Pauli strings are orthogonal under the Hilbert-Schmidt inner product, $\tr(P \cdot Q) = 2^n$ if $P = Q$ and $0$ otherwise. If we write $M = \sum_i m_i M_i$ in the Pauli basis then the normalized trace $\tr(M \cdot T_k(\tL) \circ O) / 2^n$ is simply the sum of each $m_i$ times the coefficient of $M_i$ in $T_k(\tL) \circ O$, which requires one hash table lookup for every string of $M$. This makes the Frobenius norm $\norm{A}_2 = \sqrt{\tr(A^{\dagger} A)}$ the natural norm for this setting, as for $O = \sum_k c_k P_k$ we have $\norm{O}_2 = 2^{n/2} \left(\sum_k \abs{c_k}^2\right)^{1/2}$, which is the $\ell_2$ norm of the coefficients up to the factor $2^{n/2}$ that the normalized trace removes.

The normalization $\Lambda$ is needed to keep the Chebyshev polynomials $T_k(\tL)$ from blowing up. If $H \ket{v_i} = \lambda_i \ket{v_i}$, then the superoperator $\cL = [H, \cdot\,]$ has eigenvectors $\ketbra{v_i}{v_j}$ with eigenvalues $\lambda_i - \lambda_j$. The polynomial $T_k(\tL)$ has the same eigenvectors with eigenvalues $T_k((\lambda_i - \lambda_j) / \Lambda)$, which are bounded by one only if $(\lambda_i - \lambda_j) / \Lambda \in [-1, 1]$ for all $i$ and $j$. This means any $\Lambda \geq \lambda_{\max}(H) - \lambda_{\min}(H)$ is sufficient. For the Heisenberg models and the molecules we used $\Lambda = \sum_i \abs{h_i}$, which bounds $\norm{H}$ but is not guaranteed to bound the width of the spectrum, which can be as large as $2 \norm{H}$. For SYK we instead chose $\Lambda$ from an estimate of $\norm{H}$, as described in \cref{sec:syk}. In practice we found that a value of $\Lambda$ that is too small is easy to diagnose, as the polynomials $T_k(\tL) \circ O$ diverge quickly and the simulation typically ran out of memory before it could return.

\subsection{Algorithmic Error}
\label{sec:ja-degree}

Lemma 59 of Gilyén et al.~\cite{gilyen2019quantum} bounds the degree required for an $\varepsilon$ accurate approximation for $x \in [-1, 1]$ to the Jacobi-Anger expansion for the scalar function $x \mapsto e^{i \Lambda t x}$. Specifically, this lemma states that the polynomial
\begin{equation}
  \pJA(x) := J_0(\Lambda t) + 2 \sum_{k = 1}^{D} i^k J_k(\Lambda t) T_k(x)
\end{equation}
with degree $D \in \cO\left(\Lambda t + \frac{\ln(1/\varepsilon)}{\ln(e + \ln(1/\varepsilon) / \Lambda t)}\right)$ satisfies $\abs{\pJA(x) - e^{i \Lambda t x}} \le \varepsilon$ for every $x \in [-1, 1]$. To lift this definition to a polynomial of superoperators we write
\begin{equation}
  \PJA(\tL) := J_0(\Lambda t) \id + 2 \sum_{k = 1}^{D} i^k J_k(\Lambda t) T_k(\tL),
\end{equation}
where $\id$ is the identity superoperator $\id \circ O = O$. The goal of this section is to provide translations of the bounds on the scalar function $\pJA$ to error bounds on the superoperator polynomial.

\begin{theorem}[Jacobi-Anger approximation error]
  \label{thm:ja-error}
  Let $\Lambda \geq \lambda_{\max}(H) - \lambda_{\min}(H)$, which holds in particular for $\Lambda \geq 2 \norm{H}$, $\tL \circ O = \frac{1}{\Lambda} [H, O]$, and $D$ be such that $\abs{\pJA(x) - e^{i \Lambda t x}} \le \varepsilon$ for all $x \in [-1, 1]$. Then for every operator $O$
  \begin{equation}
    \norm{\PJA(\tL) \circ O - O(t)}_2 \le \varepsilon \norm{O}_2,
  \end{equation}
  and for every Hermitian operator $M$
  \begin{equation}
    \abs{\tr(M \PJA(\tL) \circ O) - \tr(M O(t))} \le \varepsilon \norm{M}_2 \norm{O}_2.
  \end{equation}
\end{theorem}
\begin{proof}
  We study the superoperator as a linear operator in a higher dimensional space through the column-stacking ``vec'' primitive, which preserves the Hilbert-Schmidt inner product, $\tr(A^{\dagger} B) = \overlap{\vect(A)}{\vect(B)}$, and therefore the Frobenius norm. Using the identity $\vect(A X B) = (A \tp B^{\top}) \vect(X)$ from Watrous~\cite{watrous2018theory} we have
  \begin{equation}
    \vect(\tL \circ O) = \frac{1}{\Lambda} \left(\vect(H O) - \vect(O H)\right) = \frac{H \tp I - I \tp H^{\top}}{\Lambda} \vect(O).
  \end{equation}
  Since this holds for every operator, each application of $\tL$ becomes a multiplication by the same matrix, so both the polynomial and the exact evolution $O(t) = e^{i \cL t} \circ O = e^{i \Lambda t \tL} \circ O$ vectorize to
  \begin{equation}
    \begin{aligned}
      \vect(\PJA(\tL) \circ O) &= P_{\mathrm{JA}}\left(\frac{H \tp I - I \tp H^{\top}}{\Lambda}\right) \vect(O) \\
      \vect(O(t)) &= e^{i t (H \tp I - I \tp H^{\top})} \vect(O).
    \end{aligned}
  \end{equation}
  The matrix $H \tp I - I \tp H^{\top}$ is Hermitian, since $H^{\top} = \overline{H}$ is Hermitian whenever $H$ is. The two terms commute and $H^{\top}$ has the same eigenvalues as $H$, so its eigenvalues are exactly the differences $\lambda_i - \lambda_j$ of eigenvalues of $H$, which all lie in $[-(\lambda_{\max} - \lambda_{\min}), \lambda_{\max} - \lambda_{\min}] \subset [-\Lambda, \Lambda]$. Dividing by $\Lambda$ places every eigenvalue $x$ in $[-1, 1]$, and since both $\pJA$ and $e^{i \Lambda t x}$ get applied to each eigenvalue of the same Hermitian matrix we have
  \begin{equation}
    \norm{P_{\mathrm{JA}}\left(\frac{H \tp I - I \tp H^{\top}}{\Lambda}\right) - e^{i t (H \tp I - I \tp H^{\top})}} = \max_{i, j} \abs{\pJA\left(\frac{\lambda_i - \lambda_j}{\Lambda}\right) - e^{i t (\lambda_i - \lambda_j)}} \le \varepsilon.
  \end{equation}
  Since ``vec'' preserves the Frobenius norm this gives
  \begin{equation}
    \begin{aligned}
      \norm{\PJA(\tL) \circ O - O(t)}_2 &= \norm{\left(P_{\mathrm{JA}}\left(\frac{H \tp I - I \tp H^{\top}}{\Lambda}\right) - e^{i t (H \tp I - I \tp H^{\top})}\right) \vect(O)} \\
      &\le \varepsilon \norm{\vect(O)} = \varepsilon \norm{O}_2,
    \end{aligned}
  \end{equation}
  and the bound on the overlap follows from the Cauchy-Schwarz inequality,
  \begin{equation*}
    \abs{\tr(M (\PJA(\tL) \circ O - O(t)))} = \abs{\overlap{\vect(M)}{\vect(\PJA(\tL) \circ O - O(t))}} \le \norm{M}_2 \norm{\PJA(\tL) \circ O - O(t)}_2. \qedhere
  \end{equation*}
\end{proof}

This result does not naively lift to a spectral norm. This is because $T_k(\tL)$ modifies the eigenvalues of the \emph{superoperator}, not the eigenvalues of a standard matrix. For matrices we can always write
\begin{equation}
  \norm{P_{\mathrm{JA}}(H) - e^{i \Lambda t H}} = \norm{P_{\mathrm{JA}}(\operatorname{eig}(H)) - e^{i \Lambda t \operatorname{eig}(H)}} = \max_i \abs{\pJA(\lambda_i(H)) - e^{i \Lambda t \lambda_i(H)}},
\end{equation}
as $H$ is Hermitian and can be diagonalized inside of the unitarily invariant norm. For $\PJA(\tL)$ we do not have this luxury, we would have to decompose $O$ in the eigenbasis of $\tL$ and apply a triangle inequality to each component. We can avoid this instead by noting that $\norm{O}_2 \le \sqrt{2^n} \norm{O}$ and adjusting the error of the Frobenius norm guarantee to absorb the cost. Since the degree of the Frobenius norm requirement scales logarithmically with $\varepsilon$, this means we only pay an additive cost of the log of the dimension, which is the number of qubits in the simulation. To make the argument simpler we drop the denominator of the logarithmic term, noting $\frac{\ln(1/\varepsilon)}{\ln(e + \ln(1/\varepsilon) / \Lambda t)} \le \ln(1/\varepsilon)$ for $\varepsilon < 1$.

\begin{corollary}[Spectral norm guarantee]
  \label{cor:ja-spectral-norm}
  Let $H$ act on $n$ qubits, let $\Lambda \geq \lambda_{\max}(H) - \lambda_{\min}(H)$, and let $D$ be such that $\abs{\pJA(x) - e^{i \Lambda t x}} \le \varepsilon 2^{-n/2}$ for all $x \in [-1, 1]$. Then for every operator $O$
  \begin{equation}
    \norm{\PJA(\tL) \circ O - O(t)} \le \varepsilon \norm{O},
  \end{equation}
  and the degree needed for this accuracy is $D \in \cO(\Lambda t + \ln(1/\varepsilon) + n)$.
\end{corollary}
\begin{proof}
  The first step is to relate the two norms. Since $\norm{X}_2^2$ is the sum of the squared singular values of $X$, and there are $2^n$ of them each at most $\norm{X}$, we have $\norm{X} \le \norm{X}_2 \le 2^{n/2} \norm{X}$. Applying \cref{thm:ja-error} with $\varepsilon 2^{-n/2}$ in place of $\varepsilon$ then gives
  \begin{equation}
    \begin{aligned}
      \norm{\PJA(\tL) \circ O - O(t)} &\le \norm{\PJA(\tL) \circ O - O(t)}_2 \\
      &\le \varepsilon 2^{-n/2} \norm{O}_2 \\
      &\le \varepsilon 2^{-n/2} 2^{n/2} \norm{O} = \varepsilon \norm{O}.
    \end{aligned}
  \end{equation}
  To bound the degree we note that replacing $\varepsilon$ with $\varepsilon 2^{-n/2}$ replaces $\ln(1/\varepsilon)$ with $\ln(1/\varepsilon) + (n/2) \ln 2$, so a degree $D \in \cO(\Lambda t + \ln(1/\varepsilon) + n)$ is sufficient.
\end{proof}

To get a sense of the size of this correction, for the 24 site Heisenberg chain it adds $12 \ln 2 \approx 8$ to the degree bound, which is small compared to the degrees of 140 to 520 that we used in \cref{sec:1d-single}. Further, for lattice models $\Lambda = \sum_i \abs{h_i}$ already grows linearly with $n$, so the extra $\cO(n)$ is no larger than the $\Lambda t$ term once $t$ is of order one. We suspect that the factor of $2^{n/2}$ is an artifact of passing through the Frobenius norm and may not affect simulations in practice.

\subsection{Evaluation Methods}
\label{sec:ja-methods}

There are two primary ways to evaluate a dynamical quantity $\tr(M \cdot \PJA(\tL) \circ O)$ or $\bra{\psi} \PJA(\tL) \circ O \ket{\psi}$. The straightforward method involves computing overlaps (either state or trace overlaps) with each $T_k(\tL) \circ O$ and taking the dot product between these results with the coefficients of $\PJA$. The polynomials $T_k(\tL) \circ O$ can be computed via the recursion relations in \cref{eq:chebyshev_superoperator_def}. The second method involves lifting a scalar polynomial evaluation method known as Clenshaw's algorithm, which is a generalization of Horner's method to recursively defined polynomials, to superoperators.

The forward evaluation follows the recursion directly. Starting from $T_0(\tL) \circ O = O$ and $T_1(\tL) \circ O = \tL \circ O$ we compute each polynomial from the previous two via the relation $T_k = 2 \tL \circ T_{k - 1} - T_{k - 2}$. Since $T_k$ only depends on the previous two, we note that at most three operators need to be stored in memory at the same time. Once we have computed $T_k$ we can compute the overlap $f_k = \tr(M \cdot T_k(\tL) \circ O)$ for trace overlaps, $M = \ketbra{\psi}{\psi}$ suffices for estimating state dependent quantities. We can then construct
\begin{equation}
  f(t') \approx J_0(\Lambda t') f_0 + 2 \sum_{k = 1}^{D} i^k J_k(\Lambda t') f_k
\end{equation}
for any $t' \in [0, t]$ just by changing the arguments of the Bessel functions. This gives the user an entire trajectory of the observable up to time $t$ in one go.

To keep the operators from growing exponentially fast with each update we perform coefficient truncation analogously to existing Pauli propagation methods, we briefly explain our implementation. We compute the application of $\tL$ to a stored polynomial by storing the differences between $O$ and $\tL \circ O$ in an update column, which we call the $\Delta$ column, described in \cref{sec:gpu-architecture}. If a difference that results from $[H_i, O_j]$ needs to be added to an existing term $O_k$ in the table we always include this update. If a new term is produced that is not already included in the hash table then it only creates a new entry in the table if the magnitude of the contribution is greater than a truncation cutoff $\chi$. Once all contributions are computed, the $\Delta$ column is added to the prior observable to result in $\tL \circ O$. Further truncation is performed by removing any entries of $\tL \circ O$ that drop below the cutoff $\chi$.

This forward approach unfortunately is not accompanied with any rigorous bounds on the error resulting from truncation. To see why, suppose that a single term $E$ is dropped from $T_l(\tL) \circ O$ and no other terms are truncated throughout the entire process before or after degree $l$. Letting $\tilde{T}_l$ denote the operator that results from this truncation we have
\begin{equation}
  \begin{aligned}
    \tilde{T}_l &= T_l(\tL) \circ O - E \\
    \tilde{T}_{l + 1} &= 2 \tL \circ \tilde{T}_l - T_{l - 1}(\tL) \circ O \\
    &= T_{l + 1}(\tL) \circ O - 2 \tL \circ E \\
    &=: T_{l + 1}(\tL) \circ O + E_{l + 1},
  \end{aligned}
\end{equation}
where $E_{l + 1}$ denotes the error resulting from dropping $E$ at stage $l$.
Continuing onward with the recursion would result in $E_{l + 2} = 2 \tL E_{l + 1} - E$, the exact same recursion as the Chebyshev polynomials. Our initial conditions of $E_l = E$ and $E_{l + 1} = 2 \tL \circ E_l$ then result in the error being propagated as the Chebyshev polynomial of the \emph{second} kind, specifically $E_{l + m} = U_m(\tL) \circ E_l$. Unlike $T_m$, which is bounded by one on $[-1, 1]$, $U_m$ only satisfies $\abs{U_m(x)} \le m + 1$, meaning the bounds produced by this argument allow for a truncated term to grow linearly with the remaining degree. This lack of theoretic guarantees on the truncation error does not appear to be limiting in practice however, and this is the technique we have used in all the results presented in this paper.

To produce a rigorous truncation guarantee we also investigated the use of Clenshaw's algorithm to produce an estimate of $\tr(M \cdot \PJA(\tL) \circ O)$. Clenshaw's algorithm evaluates the polynomial backwards, analogous to Horner's rule in the monomial basis which writes $c_0 + c_1 x + c_2 x^2 = c_0 + x (c_1 + c_2 x)$ to convert three multiplications into two fused multiply-and-add instructions. Clenshaw's algorithm adapts this method to recursively defined polynomials, which is necessary for the Chebyshev series as these polynomials are numerically unstable to evaluate in the monomial basis. Although it is an established routine, we apply it to the superoperator $\tL$ and so we provide it in \cref{fig:clenshaw} for completeness. Note that the operator $O$ enters every step through the term $c_{D - k} O$.

\begin{algorithm}[H]
  \caption{Clenshaw Polynomial Evaluation}
  \label{fig:clenshaw}
  \begin{algorithmic}[1]
    \Statex \textbf{Input:} Operator $O$, Hamiltonian $H$, coefficients $[c_0, \dots, c_D] \in \mathbb{C}^{D + 1}$, $D \geq 1$.
    \Statex \textbf{Output:} $P(O) = \sum_{k = 0}^{D} c_k T_k(\tL) \circ O$.
    \State $X_{-2} \gets 0$, $X_{-1} \gets 0$.
    \For{$k = 0, \dots, D - 1$}
    \State $X_k \gets c_{D - k} O + 2 \tL \circ X_{k - 1} - X_{k - 2}$
    \EndFor
    \State \Return $c_0 O + \tL \circ X_{D - 1} - X_{D - 2}$
  \end{algorithmic}
\end{algorithm}

We implement this algorithm with the columnar storage of \cref{fig:gpu}, which saves memory by re-using the strings of one iterate for the next. Step $k$ needs $X_{k - 1}$, $X_{k - 2}$, $O$ and $H$, and since $H$ and $O$ typically hold many orders of magnitude fewer strings than the iterates we use three hash tables: one for $H$, one for $O$, and one with two columns for $X_{k - 1}$ and $X_{k - 2}$ next to $\Delta$. The $\Delta$ column also allows every step to fail without harm. If a step runs out of room we can wipe the $\Delta$ column, which leaves the table as it was before the step, and then either grow the table and retry or save it to disk and report the failure.

The particular use of the return sum $c_0 O + \tL \circ X_{D - 1} - X_{D - 2}$ differs from the recursive form used in the Chebyshev polynomials. This difference is beneficial, as it allows for us to combine the results from a truncation at stage $D - 2$ and $D - 1$ in a different sum than the naive forward evaluation performs. This specific sum is a known Chebyshev identity and allows us to convert truncated terms from Chebyshev polynomials of the second kind at lower degrees to Chebyshev polynomials of the first kind at a higher degree. Once this is done we can use norm bounds of superoperators to provide a theoretically rigorous bound on the truncation error below.

\begin{theorem}[Truncation error of the Clenshaw evaluation]
  \label{thm:single-truncation}
  Let $\Lambda \geq \lambda_{\max}(H) - \lambda_{\min}(H)$, which holds in particular for $\Lambda \geq 2 \norm{H}$, and let $\tilde{\mathcal{P}}_{\mathrm{JA}}(\tL) \circ O$ be the output of \cref{fig:clenshaw} with an operator $E_k$ dropped at step $k$ for $k = 0, \dots, D$. Then for every Hermitian operator $M$
  \begin{equation}
    \abs{\tr(M \tilde{\mathcal{P}}_{\mathrm{JA}}(\tL) \circ O) - \tr(M \PJA(\tL) \circ O)} \le \norm{M}_2 \sum_{k = 0}^{D} \norm{E_k}_2.
  \end{equation}
\end{theorem}
\begin{proof}
  Let $X_k$ be the iterates of \cref{fig:clenshaw} that would be obtained without any truncation and $R_k := \tilde{X}_k - X_k$ capture the complete error at stage $k$. This error $R_k$ includes errors from prior stages as well as any terms that are dropped at stage $k$ itself. Let $E_k$ denote the linear operator resulting from dropped terms at stage $k$. To make this explicit, we know the error at the pre-initial stages are 0, meaning $R_{-2} = R_{-1} = 0$. The first computation we perform is $X_0 = c_D O$, so any errors here result exclusively from truncation and $\tilde{X}_0 = X_0 - E_0$, giving $R_0 = -E_0$.

  We now show that any truncated terms at stage $l$ can be propagated via the recursion to errors at stage $l + m$ as Chebyshev polynomials of the second kind. We then have
  \begin{equation}
    \begin{aligned}
      \tilde{X}_k &= c_{D - k} O + 2 \tL \circ \tilde{X}_{k - 1} - \tilde{X}_{k - 2} - E_k \\
      &= c_{D - k} O + 2 \tL \circ (X_{k - 1} + R_{k - 1}) - (X_{k - 2} + R_{k - 2}) - E_k \\
      &= X_k + 2 \tL \circ R_{k - 1} - R_{k - 2} - E_k.
    \end{aligned}
  \end{equation}
  This then gives
  \begin{equation}
    R_k = 2 \tL \circ R_{k - 1} - R_{k - 2} - E_k
  \end{equation}
  for $k = 1, \dots, D - 1$. We can write $R_k$ as the sum of parts $R_k = \sum_{i = 0}^{k} R_k^{(i)}$, the goal is that each part will constitute the error from truncations at previous steps. For example, $R_k^{(k)} := -E_k$.

  Via linearity of $\tL$ we can write the error $R_k$ as the following sum
  \begin{equation}
    \begin{aligned}
      R_k &= 2 \tL \circ \sum_{i = 0}^{k - 1} R_{k - 1}^{(i)} - \sum_{j = 0}^{k - 2} R_{k - 2}^{(j)} - E_k \\
      &= \sum_{i = 0}^{k - 2} \left(2 \tL \circ R_{k - 1}^{(i)} - R_{k - 2}^{(i)}\right) + 2 \tL \circ R_{k - 1}^{(k - 1)} - E_k.
    \end{aligned}
  \end{equation}
  This recursive structure leads us to define
  \begin{equation}
    R_k^{(i)} :=
    \begin{cases}
      -E_k & \text{if } i = k, \\
      2 \tL \circ R_{k - 1}^{(i)} & \text{if } i = k - 1, \\
      2 \tL \circ R_{k - 1}^{(i)} - R_{k - 2}^{(i)} & \text{if } i < k - 1,
    \end{cases}
  \end{equation}
  which suitably gives $R_k = \sum_{i = 0}^{k} R_k^{(i)}$. This has the exact same recursive structure as the Chebyshev polynomials but with the initial conditions of the second kind and gives
  \begin{equation}
    R_k^{(i)} = U_{k - i}(\tL) \circ (-E_i),
  \end{equation}
  which comes from the scalar polynomial definition that $U_0(x) = 1$, $U_1(x) = 2 x$, and $U_k(x) = 2 x U_{k - 1}(x) - U_{k - 2}(x)$.

  The above definition holds for $k < D$ and at the final stage given in the return line of \cref{fig:clenshaw} we have
  \begin{equation}
    \begin{aligned}
      \tilde{X}_D &= c_0 O + \tL \circ \tilde{X}_{D - 1} - \tilde{X}_{D - 2} - E_D \\
      &= c_0 O + \tL \circ (X_{D - 1} + R_{D - 1}) - (X_{D - 2} + R_{D - 2}) - E_D \\
      &= X_D + \tL \circ R_{D - 1} - R_{D - 2} - E_D,
    \end{aligned}
  \end{equation}
  note the absence of the factor of 2 in the term containing $R_{D - 1}$. Using linearity once more and plugging in the part-wise definition of $R_k$ we get
  \begin{equation}
    \begin{aligned}
      R_D &= \tL \circ \left(\sum_{i = 0}^{D - 1} R_{D - 1}^{(i)}\right) - \sum_{i = 0}^{D - 2} R_{D - 2}^{(i)} - E_D \\
      &= \sum_{i = 0}^{D - 2} \left(\tL \circ R_{D - 1}^{(i)} - R_{D - 2}^{(i)}\right) + \tL \circ R_{D - 1}^{(D - 1)} - E_D \\
      &= \sum_{i = 0}^{D - 2} \left(\tL \circ U_{D - 1 - i}(\tL) \circ (-E_i) - U_{D - 2 - i}(\tL) \circ (-E_i)\right) + \tL \circ (-E_{D - 1}) - E_D.
    \end{aligned}
  \end{equation}
  This prompts us to use the Chebyshev polynomial identity that $x U_{k - 1} - U_{k - 2} = T_k$, which follows from substituting in the recursion $U_k = 2 x U_{k - 1} - U_{k - 2}$ to the identity $T_k = U_k - x U_{k - 1}$. This gives the output error as
  \begin{equation}
    R_D = \sum_{i = 0}^{D - 2} T_{D - i}(\tL) \circ (-E_i) + T_1(\tL) \circ (-E_{D - 1}) + T_0(\tL) \circ (-E_D) = \sum_{i = 0}^{D} T_{D - i}(\tL) \circ (-E_i).
  \end{equation}
  To bound the error we use the triangle inequality, ``vec'' identities, and Cauchy-Schwarz to compute
  \begin{equation}
    \begin{aligned}
      \abs{\tr(M \cdot \tilde{\mathcal{P}}_{\mathrm{JA}}(\tL) \circ O) - \tr(M \cdot \PJA(\tL) \circ O)} &= \abs{\tr\left(M \cdot \left(\tilde{\mathcal{P}}_{\mathrm{JA}}(\tL) \circ O - \PJA(\tL) \circ O\right)\right)} \\
      &= \abs{\tr(M \cdot (\tilde{X}_D - X_D))} \\
      &= \abs{\overlap{\vect(M)}{\vect(R_D)}} \\
      &\le \sum_{i = 0}^{D} \abs{\overlap{\vect(M)}{\vect(T_{D - i}(\tL) \circ (-E_i))}} \\
      &\le \norm{\vect(M)} \sum_{i = 0}^{D} \norm{\vect(T_{D - i}(\tL) \circ (-E_i))} \\
      &\le \norm{M}_2 \sum_{i = 0}^{D} \norm{T_{D - i}\left(\frac{H \tp I - I \tp H^{\top}}{\Lambda}\right)} \norm{\vect(-E_i)} \\
      &\le \norm{M}_2 \sum_{i = 0}^{D} \norm{E_i}_2,
    \end{aligned}
  \end{equation}
  where $\norm{T_{D - i}((H \tp I - I \tp H^{\top}) / \Lambda)} \le 1$ holds as the spectrum of $(H \tp I - I \tp H^{\top}) / \Lambda$ consists of $(\lambda_i(H) - \lambda_j(H)) / \Lambda$, each of which is between $[-1, 1]$ by the choice of normalization $\Lambda$.
\end{proof}

\subsection{Comparison}
\label{sec:ja-comparison}

\begin{figure}[!htbp]
  \centering
  \includegraphics[width=\linewidth]{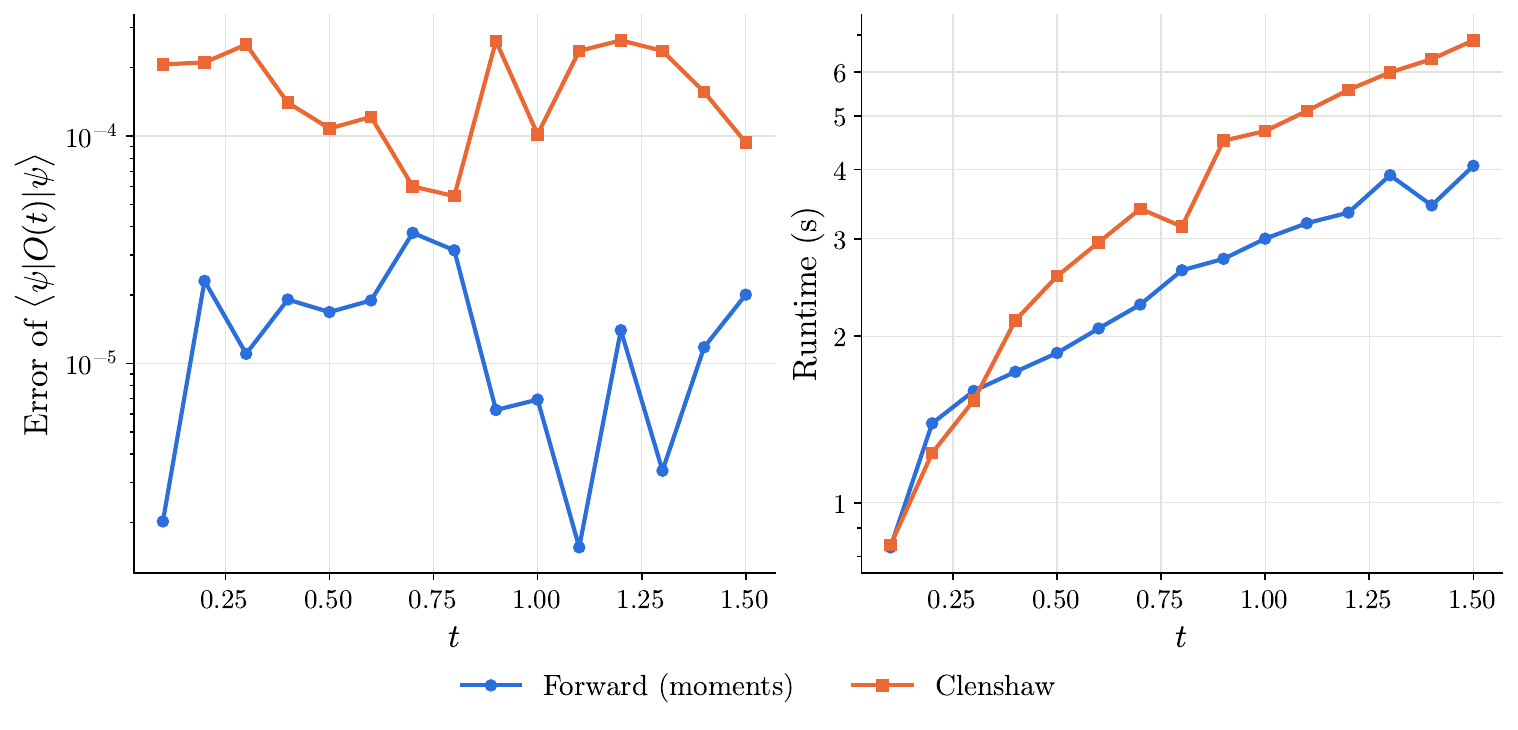}
  \caption{Error and runtime of the forward and Clenshaw evaluations as a function of $t$ at $\chi = 10^{-6}$ for one SYK $n=10$ instance.}
  \label{fig:forward_vs_clenshaw_1}
\end{figure}

\begin{figure}[!htbp]
  \centering
  \includegraphics[width=\linewidth]{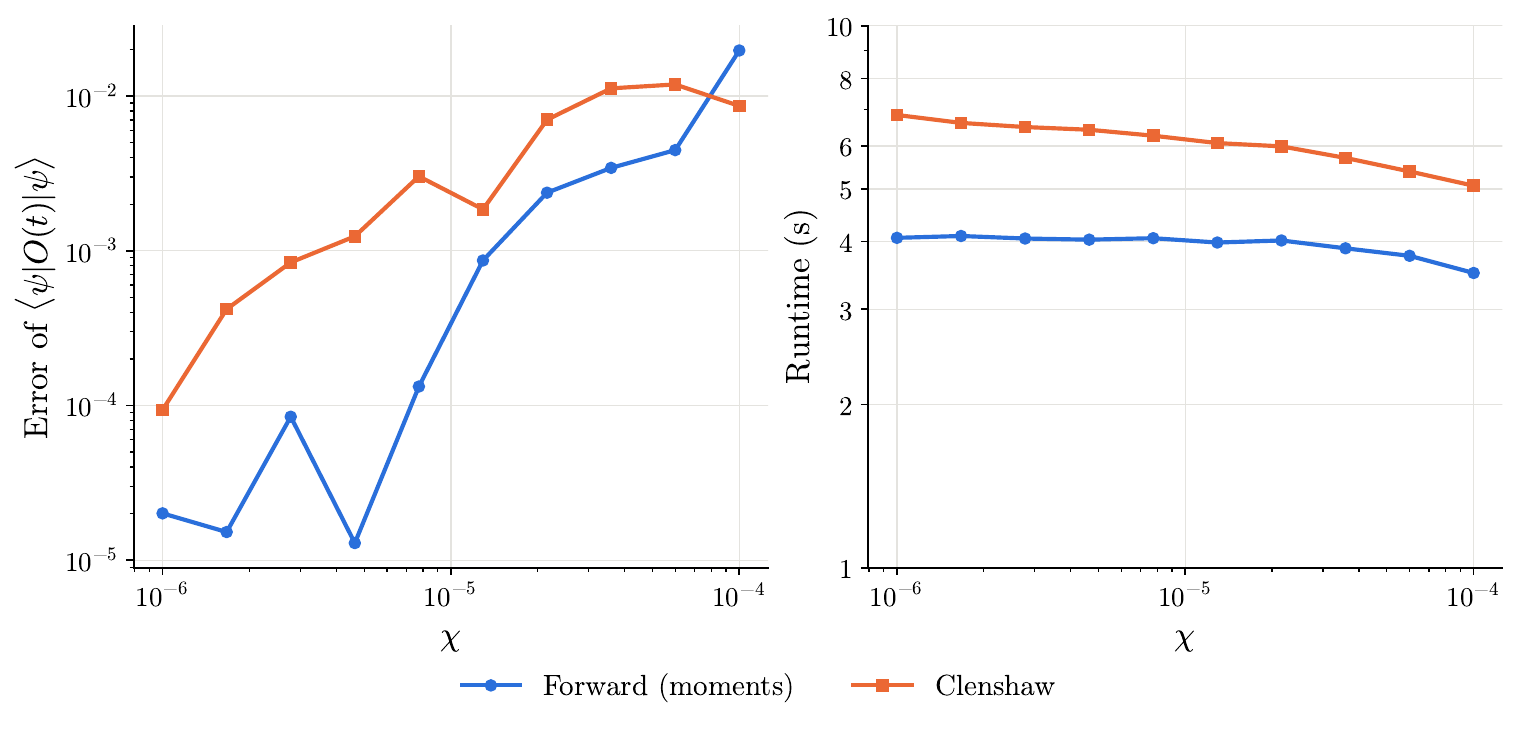}
  \caption{Error and runtime of the forward and Clenshaw evaluations as a function of $\chi$ at $t = 1.5$ for one SYK $n=10$ instance.}
  \label{fig:forward_vs_clenshaw_2}
\end{figure}

We compared the two evaluation methods given previously on a single realization of the SYK model of \cref{sec:syk}, with $n = 10$ fermion modes, $\Lambda = 22$, and $\varepsilon = 10^{-10}$ on one H100. This model was chosen to prevent evaluation on ``lucky'' observables or states that could favor either method. We propagated the correlator $Z_0 Z_1$ and computed the overlap on the  state  $X_0 X_1 \ket{00 \ldots 0}$. We measured the error of each evaluation method separately via an exact reference from a dense state vector evolution. To get a sense of the runtime performance at different $t$ we ran both comparisons at $t = 0.1, 0.2, \dots, 1.5$ for $\chi = 10^{-6}$ in \cref{fig:forward_vs_clenshaw_1}. The truncation performance is demonstrated in \cref{fig:forward_vs_clenshaw_2} where we computed the error and runtime across $\chi = 10^{-4}$ to $\chi = 10^{-6}$ at $t = 1.5$. The main takeaway is that for any non-trivial simulation the forward evaluation is both more accurate and faster, even though it does not have the strong theoretical guarantees provided by the Clenshaw algorithm. As a result all data presented in this paper utilizes the forward recursion evaluation method.

\section{GPU Implementation}
\label{sec:gpu-architecture}

In this appendix we describe how our GPU implementation performs the core operation of the Liouvillian, the commutator $[H, O]$. The data structure that we use to take advantage of the parallelism provided by the GPU is a lock-free hash table that contains a state, the Pauli strings, and multiple 128 bit complex numbers organized as ``columns''. On this data structure we provide implementation details for both primitive operations used within kernels as well as an overview of the commutator kernel. Finally, we discuss implications of using a sharded design to take advantage of further parallelism across multiple GPUs in a single cluster node.

\subsection{Hash Table Design}
\label{sec:hash-table-design}

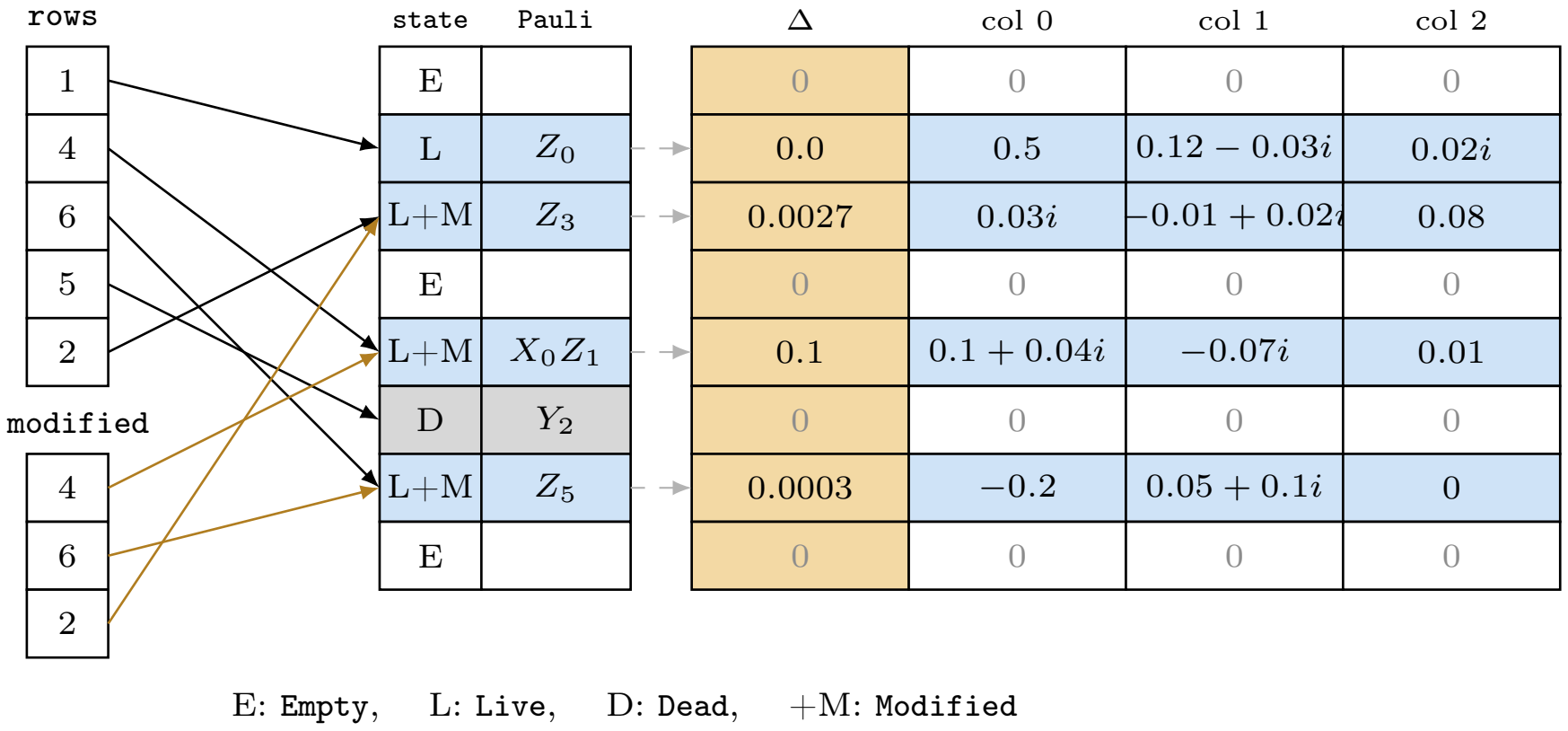
\begin{figure}[!htbp]
  \centering
  \definecolor{deltafill}{HTML}{F3D9A4}
  \definecolor{livefill}{HTML}{CFE3F7}
  \definecolor{deadfill}{gray}{0.843}
  \definecolor{modarrow}{HTML}{B07D20}
  \newcommand{\hcell}[5]{%
    \filldraw[fill=#4, line width=0.5pt] (#1, #2) rectangle ++(#3, -0.5);
  \node[inner sep=0, font=\fontsize{7}{8}\selectfont] at ({#1 + #3 / 2}, {#2 - 0.25}) {#5};}
  \newcommand{\zero}{\textcolor[gray]{0.549}{$0$}}
  \begin{tikzpicture}[x=1cm, y=1cm,
      arr/.style={-{Latex[length=1.4mm, width=1.1mm]}, line width=0.5pt},
      hdr/.style={inner sep=0, font=\fontsize{6.5}{7.5}\selectfont},
    note/.style={inner sep=0, font=\fontsize{7.5}{9}\selectfont}]
    \node[note, anchor=south west] at (0, 0.15) {\texttt{rows}};
    \hcell{0}{0}{0.6}{white}{1}
    \hcell{0}{-0.5}{0.6}{white}{4}
    \hcell{0}{-1}{0.6}{white}{6}
    \hcell{0}{-1.5}{0.6}{white}{5}
    \hcell{0}{-2}{0.6}{white}{2}
    \node[hdr] at (2.975, 0.2) {\texttt{state}};
    \node[hdr] at (3.9, 0.2) {\texttt{Pauli}};
    \hcell{2.6}{0}{0.75}{white}{E}       \hcell{3.35}{0}{1.1}{white}{}
    \hcell{2.6}{-0.5}{0.75}{livefill}{L}   \hcell{3.35}{-0.5}{1.1}{livefill}{$Z_0$}
    \hcell{2.6}{-1}{0.75}{livefill}{L+M}   \hcell{3.35}{-1}{1.1}{livefill}{$Z_3$}
    \hcell{2.6}{-1.5}{0.75}{white}{E}      \hcell{3.35}{-1.5}{1.1}{white}{}
    \hcell{2.6}{-2}{0.75}{livefill}{L+M}   \hcell{3.35}{-2}{1.1}{livefill}{$X_0 Z_1$}
    \hcell{2.6}{-2.5}{0.75}{deadfill}{D}   \hcell{3.35}{-2.5}{1.1}{deadfill}{$Y_2$}
    \hcell{2.6}{-3}{0.75}{livefill}{L+M}   \hcell{3.35}{-3}{1.1}{livefill}{$Z_5$}
    \hcell{2.6}{-3.5}{0.75}{white}{E}      \hcell{3.35}{-3.5}{1.1}{white}{}
    \draw[arr] (0.6, -0.25) -- (2.6, -0.75);
    \draw[arr] (0.6, -0.75) -- (2.6, -2.25);
    \draw[arr] (0.6, -1.25) -- (2.6, -3.25);
    \draw[arr] (0.6, -1.75) -- (2.6, -2.75);
    \draw[arr] (0.6, -2.25) -- (2.6, -1.25);
    \node[note, anchor=south west] at (-0.15, -2.85) {\texttt{modified}};
    \hcell{0}{-3}{0.6}{white}{4}
    \hcell{0}{-3.5}{0.6}{white}{6}
    \hcell{0}{-4}{0.6}{white}{2}
    \draw[arr, modarrow] (0.6, -3.25) -- (2.6, -2.25);
    \draw[arr, modarrow] (0.6, -3.75) -- (2.6, -3.25);
    \draw[arr, modarrow] (0.6, -4.25) -- (2.6, -1.25);
    \node[hdr] at (5.7, 0.2) {$\Delta$};
    \node[hdr] at (7.3, 0.2) {col 0};
    \node[hdr] at (8.9, 0.2) {col 1};
    \node[hdr] at (10.5, 0.2) {col 2};
    \hcell{4.9}{0}{1.6}{deltafill}{\zero}       \hcell{6.5}{0}{1.6}{white}{\zero}               \hcell{8.1}{0}{1.6}{white}{\zero}                  \hcell{9.7}{0}{1.6}{white}{\zero}
    \hcell{4.9}{-0.5}{1.6}{deltafill}{$0.0$}    \hcell{6.5}{-0.5}{1.6}{livefill}{$0.5$}         \hcell{8.1}{-0.5}{1.6}{livefill}{$0.12 - 0.03i$}   \hcell{9.7}{-0.5}{1.6}{livefill}{$0.02i$}
    \hcell{4.9}{-1}{1.6}{deltafill}{$0.0027$}   \hcell{6.5}{-1}{1.6}{livefill}{$0.03i$}         \hcell{8.1}{-1}{1.6}{livefill}{$-0.01 + 0.02i$}    \hcell{9.7}{-1}{1.6}{livefill}{$0.08$}
    \hcell{4.9}{-1.5}{1.6}{deltafill}{\zero}    \hcell{6.5}{-1.5}{1.6}{white}{\zero}            \hcell{8.1}{-1.5}{1.6}{white}{\zero}               \hcell{9.7}{-1.5}{1.6}{white}{\zero}
    \hcell{4.9}{-2}{1.6}{deltafill}{$0.1$}      \hcell{6.5}{-2}{1.6}{livefill}{$0.1 + 0.04i$}   \hcell{8.1}{-2}{1.6}{livefill}{$-0.07i$}           \hcell{9.7}{-2}{1.6}{livefill}{$0.01$}
    \hcell{4.9}{-2.5}{1.6}{deltafill}{\zero}    \hcell{6.5}{-2.5}{1.6}{white}{\zero}            \hcell{8.1}{-2.5}{1.6}{white}{\zero}               \hcell{9.7}{-2.5}{1.6}{white}{\zero}
    \hcell{4.9}{-3}{1.6}{deltafill}{$0.0003$}   \hcell{6.5}{-3}{1.6}{livefill}{$-0.2$}          \hcell{8.1}{-3}{1.6}{livefill}{$0.05 + 0.1i$}      \hcell{9.7}{-3}{1.6}{livefill}{$0$}
    \hcell{4.9}{-3.5}{1.6}{deltafill}{\zero}    \hcell{6.5}{-3.5}{1.6}{white}{\zero}            \hcell{8.1}{-3.5}{1.6}{white}{\zero}               \hcell{9.7}{-3.5}{1.6}{white}{\zero}
    \foreach \y in {-0.75, -1.25, -2.25, -3.25}
    \draw[arr, gray!60, line width=0.4pt, dashed] (4.45, \y) -- (4.9, \y);
    \node[note, anchor=north west] at (1.5, -4.75) {E: \texttt{Empty}, \hspace{0.6em} L: \texttt{Live}, \hspace{0.6em} D: \texttt{Dead}, \hspace{0.6em} +M: \texttt{Modified}};
  \end{tikzpicture}
  \caption{Schematic for the fixed capacity column-based hash table used for our Liouvillian simulators. GPU implementations use atomic operations to operate in parallel without locks and CPU implementations split rows over multiple threads.  The \texttt{rows} and \texttt{modified} lists are stored separately and allows for kernels to launch a single thread per occupied or modified row. The table then stores a state, the Pauli bitstring, and multiple columns of complex values using 64 bit floating point numbers for the real and imaginary parts. The first column is used to store updates to a kernel and is not accessible to the user. The state indicates if a row is empty, dead, or live. A \texttt{M} flag in the state indicates if a row has been modified during an operation.}
  \label{fig:gpu}
\end{figure}

The strategy of the most performant Pauli and Majorana propagation libraries to date has been to build a hash table that can store billions of Pauli strings, query the entries that do not commute with a given rotation $e^{i H_j \theta}$ efficiently, and update the table judiciously. Two of the most performant CPU implementations, Monoprop~\cite{miller2026monoprop} and Propaq~\cite{belagali2026propaqpythonpackageheisenberg}, take the extreme position that entries are never removed from the table once they are inserted, which reduces memory churn as each row has a permanent position in memory. Given the limitations of GPU device memory we take the position that the table should be of fixed size and allocated once at the beginning of a simulation. This table size is set in the configuration file of a simulation and doubling the table once the load exceeds 1/2 can be enabled. To make the most of this limited memory we allow for rows in the table to be marked as ``dead'', which can then be reclaimed between kernels and whenever the number of dead rows exceeds a set amount. The schematic of our hash table is shown in \cref{fig:gpu}.

One key feature of our hash table is that we store multiple complex values for each Pauli string, with a minimum of 2 columns. The first column is a $\Delta$ column that stores the changes from one operation to the next. The rationale behind this special column is that it allows us to accumulate changes to a Pauli string throughout a kernel without worrying about modifying a value that might be read by another thread. The core idea can be demonstrated with a rotation by $X$ of a single Pauli $P$ with coefficient $c$ in column 0
\begin{equation}
  e^{i X \theta} (c \cdot P) e^{-i X \theta} = c \cos(2 \theta) P + i c \sin(2 \theta) X P.
\end{equation}
When performing this rotation the coefficient of $P$ needs to be multiplied by $\cos(2 \theta)$ and $i c \sin(2 \theta)$ needs to be added to the entry of $X P$, supposing it exists in the table.

Since $X$ anticommutes with $P$ we know that it also anticommutes with $X P$, meaning the rotation will also need to update the entry for $X P$. If we add this $i c \sin(2 \theta)$ contribution then the thread processing $X P$ will read the wrong coefficient, creating a race condition. For a single rotation there are only two threads that may conflict and one can come up with efficient ways to compute the update across both terms at once, as is done in Monoprop~\cite{miller2026monoprop}. For a commutator in which $[H_i, O_j]$ may have several conflicts it is much harder to know which terms may contribute. To resolve this we simply store the updates that a given term may contribute, so for $c \cdot \cos(2 \theta) = c (1 + (\cos(2 \theta) - 1))$ we would store $c \cdot (\cos(2 \theta) - 1) = -2 c \sin^2(\theta)$ in $\Delta$. Since additive contributions commute we can perform each addition atomically to prevent multiple threads from accessing $\Delta$ at the same time and ensure that the final output is correct. At the end we then add the $\Delta$ column to the column being operated on.

In addition to making massive parallelism easier to handle the $\Delta$ column has a practical benefit of allowing for ``atomic'' operations, where we do not mean atomic in the hardware sense as mentioned above but in the guarantee that an operation either succeeds or fails and leaves the data in the same state before the operation. For instance, suppose in the middle of a rotation or commutation new strings need to be added to the table but the table is at capacity and must be doubled. In this scenario a thread may not find a slot to insert the new contribution, so it gives up and sets a flag to alert the host that the table is at capacity. The CPU host can then wipe the $\Delta$ contributions, attempt to double the table and try again. If the doubling is successful then the operations proceed, if the doubling fails and the device itself is out of memory then the table and other status information can be stored to disk to retry later, potentially with more memory or GPUs allocated.

This layout also fixes the memory cost of a row. The fixed data required per row across all simulations are the row index number of 4 bytes, along with a separate list to store the modified rows so another 4 bytes, and the state of the row is stored in 4 bytes as well. The Pauli string depends on the number of qubits being simulated, let $W = \lceil 2 n / 8 \rceil$ denote the number of bytes required. Each column stores 128 bits for two 64 bit floating point numbers, leading to 16 bytes. The forward evaluation method described in \cref{sec:ja-evaluation} requires 2 columns in addition to the $\Delta$ column. A 32 qubit simulation therefore requires $4 + 4 + 4 + 8 + 3 \cdot 16 = 68$. At a load factor of 1/2 this gives at least 136 bytes per term stored in the GPU hash table. With 80 GB of device memory on a single H100 this gives a theoretical capacity of 588 million rows. In practice we observe limits around 380 million for 32 qubit simulations and 330 million for 64 qubits due to extra memory needed during compaction of dead rows. In comparison, Monoprop held up to 3.9 billion strings of the $8 \times 8$ lattice in the 256 GB of the CPU node, which is at most 66 bytes per string. The CPU node can therefore hold more than ten times as many strings as one H100, roughly a factor of three from the memory of the node and at least another factor of three from the memory per string, as our table holds two operators per row and keeps half of its slots empty.

\subsection{Operations}
\label{sec:operations}

We now describe in detail how to perform the necessary operations on the hash table given in \cref{fig:gpu}. For brevity, we do not describe straightforward operations such as scaling and adding columns. The key operation that we need is the commutator, which is described in detail in \cref{alg:commutator}. Necessary subroutines of processing an update from a single thread is provided in \cref{alg:add-product}. We start by describing the linear probing procedures used to find and insert rows.

To find a row index for a given Pauli string $P$ we first compute a hash function $\mathrm{hash}$. The hash function we use maps the bit encoding of $P$ to a 64-bit integer by first combining the 64-bit words of the encoding into a single word. Then these bits are scrambled with the finalizer of the splitmix64 pseudorandom number generator to obtain $\mathrm{hash}(P)$. The slot at which the search for $P$ begins is then obtained by folding $\mathrm{hash}(P)$ to 32 bits with an exclusive-or of its upper and lower halves and scaling the result to the number of slots in the table with an integer multiplication and a 32-bit right shift. The upper 32 bits of $\mathrm{hash}(P)$ also determine which GPU owns $P$ when the table is sharded across multiple GPUs. Once this initial row index is found the Pauli string stored there is then checked to see if it matches $P$, if not then the row index is incremented by one and the adjacent row is searched until an empty row or $P$ is found.

Every insertion into a GPU's table goes through the same lock-free linear probing routine, where the slot for a string is found by hashing it and stepping forward until either the string or an empty slot turns up. Each slot has a 32-bit state word marking it as empty, claimed, live or dead. An empty slot is claimed with an atomic compare-and-swap on this word, after which the claiming thread writes the key, issues a memory fence so that the key is visible to the whole GPU, marks the slot as live, and appends it to the list of rows that later kernels iterate over. Threads that are probing read the state word with an acquire load, which guarantees they never read a key before it is final. A dead slot, i.e.\ a row removed by truncation, keeps its key so that probe chains passing through it still work, and it is revived if its string is produced again. We call this routine \texttt{insert}, and alongside it we have \texttt{find}, which runs the same probe without claiming anything and reports that the string is missing as soon as it reaches an empty slot.

One might ask why a dead slot is never claimed for a different string. The lock-free design rests on the rule that once a slot's key is published it never changes. A probing thread that sees a live or dead state reads the key and compares it without any lock, which is only safe because that key is final. Reclaiming a dead slot for a new string would allow a thread to read a key that is being overwritten underneath it. Reusing dead slots would also break the guarantee that every string occupies exactly one slot. A thread inserting a string $P$ cannot stop at the first dead slot it passes, since $P$ may already be live further along the probe chain, so it would have to walk to the end of the chain and then come back to claim the dead slot. In the meantime a second thread inserting $P$ could claim an empty slot further along, leaving $P$ in two slots with its coefficient split between them. Avoiding this would require an atomic check-then-claim across several slots, which linear probing cannot provide cheaply.

The cost of finding a string is relatively cheap as we only need to read the memory associated with the linear probing procedure. Inserting a new string has additional extra costs of a compare-and-swap atomic operation on the state bytes, a write into the Pauli string bytes, a thread fence across this memory, and an atomic increment of the row counter. These stall the thread, as the compare-and-swap and the counter increment make a round-trip to the L2 cache shared among streaming multiprocessors and the fence waits for all of the thread's outstanding writes to become visible, including the atomic additions to $\Delta$ it issued for earlier products. This cost of claiming new slots will come up again when we discuss how products are sent between GPUs.

We now have everything needed to compute a commutator. The technical implementation is described in pseudocode in \cref{alg:commutator}, which we spend the rest of this section discussing informally. Suppose the operator $O = \sum_j c_j O_j$, where each $O_j$ is a Pauli string, is stored in column 0 of the table, and that we want to store $\beta [H, O]$ in column 1, which starts out at zero. The terms $h_i H_i$ of $H$ are held in a separate, much smaller table. The kernel launches one thread for every entry of the rows list, so that each thread owns one row. The thread then determines the terms of $H$ that anticommute with $O_j$, either by iterating over all terms $H_i$ or via an anticommuting query structure that can be built and stored in cache ahead of time. Commuting terms contribute nothing to the commutator, while for an anticommuting term $[H_i, O_j] = 2 H_i O_j$. This means the thread produces the contribution $\delta = 2 \beta h_i c_j \varphi(H_i O_j)$ to the Pauli $H_i O_j$, where $\varphi(H_i O_j)$ is the phase of the product Pauli string needed to make it into a Hermitian operator, i.e.\ $Y = i X Z$ gives $\varphi(X Z) = i$.

An initial implementation of the commutator had each thread then handle the insertion of this contribution to the table itself, however we found this to lead to significant warp divergences. While a warp of 32 threads traversed the Hamiltonian term by term and tested $[H_i, O_j]$ for each thread's operator $O_j$ some threads would reach a term $H_i$ that anticommuted with their row. When this happened the thread would then have to query the hash table and potentially insert a new row. While the thread was performing these actions the other threads in the warp must sit idle. To fix this we implemented a queue system where each contribution $(\delta, H_i O_j)$ was appended to a warp local buffer. Whenever 32 contributions are queued, all threads of the warp stop traversing $H$ and each applies one of them to the table in lockstep, and any left over at the end of the traversal are applied together. This reduced warp divergence significantly. Profiling with Nsight Compute on a 4 by 4 Ising model showed that this improved active threads per warp from 5 to about 20 and the number of instructions executed fell by 2.8 times. With the divergence largely removed, the time of the kernel goes to the random reads into the hash table. Each product reads a slot at a random position of a table far larger than any cache, and only 24\% of these reads hit the L2 cache. At 37\% of the available DRAM bandwidth the kernel is therefore limited by the latency of these reads rather than by bandwidth or by issuing instructions. The GPU is already hiding as much of this latency as it can. The achieved occupancy is 99.6\%, with all 64 warps of each streaming multiprocessor resident, yet in 92\% of cycles no warp is ready to issue an instruction and each warp waits about 200 cycles between instructions.

The final task is to determine how each individual thread updates the hash table with a contribution $(\delta, H_i O_j)$, as described in \cref{alg:add-product}.
Once a contribution $\delta$ to the string $P = H_i O_j$ is taken off the queue the thread first decides whether $\delta$ is allowed to create a new row, following the truncation rule of \cref{sec:ja-methods}: only if $\abs{\delta} > \chi$ and $P$ is within the weight cutoff. If it is, the thread hashes $P$ and probes for its row with \texttt{insert}, claiming a new row if $P$ is not yet in the table. If it is not, the thread probes with \texttt{find} instead, and drops $\delta$ if $P$ is not found. Once the row of $P$ is located, the thread adds $\delta$ atomically to its $\Delta$ entry, since other threads may be adding to the same row, and marks the row as modified. Throughout the kernel the threads only read column 0 and only write to $\Delta$, so the coefficients they read never change underneath them and column 1 is left untouched. When every thread has finished, $\Delta$ holds $\beta [H, O]$, up to the contributions dropped by the truncation rule. A second kernel then visits the rows on the modified list, adds their $\Delta$ entries to column 1 and resets them to zero. If instead the table ran out of room during the commutator, zeroing $\Delta$ returns the table to where it started, since column 1 has not yet been written. If the table is sharded across several GPUs, each GPU runs this kernel over the rows it owns, and a product $P$ may belong to a different GPU. The thread cannot look up such a string, since only its owner holds the row. It therefore decides whether $\delta$ may create a row, as before, and appends $P$, $\delta$ and this decision to an outbox for the owning GPU, which applies them once the outboxes are exchanged, as described in \cref{sec:multi-gpu}.

\begin{algorithm}[H]
  \caption{\texttt{add\_product} for a contribution $(\delta, P)$ on GPU $g$}
  \label{alg:add-product}
  \begin{algorithmic}[1]
    \Statex \textbf{Input:} Pauli string $P$, $\delta \in \mathbb{C}$.
    \If{$\mathrm{owner}(P) \neq g$} \label{line:foreign}
    \State append $(\delta, P)$ to the outbox of $\mathrm{owner}(P)$
    \State \Return
    \EndIf
    \If{$\abs{\delta} > \chi$ \textbf{and} $\mathrm{weight}(P) \le w_{\mathrm{max}}$}
    \State $\mathrm{row\_ix} \gets \texttt{insert}(P)$
    \Else
    \State $\mathrm{row\_ix} \gets \texttt{find}(P)$
    \State \textbf{if} $P$ was not found \textbf{then return}
    \EndIf
    \State atomically add $\delta$ to $\Delta[\mathrm{row\_ix}]$
    \State mark $\mathrm{row\_ix}$ as modified
  \end{algorithmic}
  \small Adding a single contribution produced by the commutator kernel. Here $w_{\mathrm{max}}$ is a weight cutoff (not used in this manuscript) and $\mathrm{owner}(P)$ is the GPU that stores $P$, determined by the hash of $P$. On a single GPU every string is owned locally and the branch at line~\ref{line:foreign} never runs.
\end{algorithm}

\begin{algorithm}[H]
  \caption{Commutator kernel on GPU $g$: $\Delta \mathrel{+}= \beta [H, O]$}
  \label{alg:commutator}
  \begin{algorithmic}[1]
    \Statex \textbf{Input:} the rows $O_j$ of GPU $g$ with coefficients $c_j$ in the column holding $O = \sum_j c_j O_j$, the terms $h_i H_i$ of $H$, and the scale $\beta$.
    \ForAll{row $O_j$, one thread per row in blocks of 256,}
    \State write $O_j$ and $2 \beta c_j$ to shared memory; $n \gets 0$ \Comment{$n$: pairs on the warp's queue}
    \ForAll{tile of 128 terms of $H$, staged in shared memory,}
    \ForAll{term $H_i$ in the tile}
    \State $\mathrm{pass} \gets c_j \neq 0$ \textbf{and} $H_i, O_j$ anticommute \textbf{and} $\mathrm{weight}(H_i \oplus O_j) \le w_{\mathrm{max}}$
    \State $m \gets \texttt{ballot}(\mathrm{pass})$ \Comment{one bit per thread of the warp}
    \State \textbf{if} $\mathrm{pass}$ \textbf{then} push $(H_i, O_j)$ onto the queue at $n + {}$\texttt{popcount} of the bits of $m$ below this thread
    \State $n \gets n + \texttt{popcount}(m)$
    \State \textbf{if} $n \geq 32$ \textbf{then} each thread pops one pair $(H_{i'}, O_{j'})$ and calls \texttt{add\_product}$(2 \beta h_{i'} c_{j'} \varphi(H_{i'}, O_{j'}), H_{i'} \oplus O_{j'})$; $n \gets n - 32$
    \EndFor
    \State the first $n$ threads apply the pairs left on the queue; $n \gets 0$
    \EndFor
    \EndFor
  \end{algorithmic}
  \small The commutator kernel. To promote warp synchronization each thread tests for anticommutators until a full buffer of 32 pairs are found, then each thread stops and processes a single pair.
\end{algorithm}

\subsection{Multiple GPUs}
\label{sec:multi-gpu}

Although every comparison in the main text uses a single H100, the hash table can also be spread over the GPUs of a node. On $k$ GPUs each Pauli string is owned by exactly one of them, $\mathrm{owner}(P)$, which is set by the upper 32 bits of $\mathrm{hash}(P)$, and each GPU holds the strings it owns in its own table with the layout of \cref{fig:gpu}. Our multi-GPU runs used nodes of eight H100 80 GB HBM3 GPUs connected by NVLink, with each GPU driven by its own host thread. We report runtimes of the 1D Heisenberg chain on 1, 2, 4 and 8 GPUs in \cref{sec:gpu-liouvillian}.

Most operations need no communication at all. Scaling a column, folding $\Delta$ into a column, truncating, and computing an overlap only touch rows that already exist, so every GPU performs them on its own rows at the same time. The commutator is the exception, as it creates new strings. A GPU computes contributions for the products of its own rows, but with hashing spreading strings evenly a fraction $(k - 1) / k$ of these products are owned by another GPU, which is the only GPU that can look them up. As described alongside \cref{alg:add-product}, such a contribution is appended to an outbox for its owner instead of being added to the table. A commutator on several GPUs, outlined in \cref{alg:routed}, therefore has three phases. Every GPU first runs the commutator kernel over its own rows, the GPUs then send their outboxes to the owners, and each GPU finally adds the contributions it received to its own table before folding $\Delta$ into the output column.

\begin{algorithm}[H]
  \caption{One commutator on GPUs $1, \dots, k$}
  \label{alg:routed}
  \begin{algorithmic}[1]
    \Loop
    \State \textbf{on every GPU}: run \cref{alg:commutator} over the rows it owns
    \If{any table or outbox overflowed} \label{line:overflow}
    \State zero every $\Delta$ and empty every outbox \Comment{no user column has changed yet}
    \State grow what overflowed, compacting first if a table holds dead rows, and \textbf{continue}
    \EndIf
    \State \textbf{on every GPU} $d$: copy the outboxes addressed to $d$ from GPUs $d + 1, d + 2, \dots$ (mod $k$) over NVLink
    \State \textbf{on every GPU}: add each received $(P, \delta)$ to its own table with \cref{alg:add-product}; an overflow is handled as at line~\ref{line:overflow}
    \State \textbf{on every GPU}: fold $\Delta$ into the output column over the rows on the modified list \label{line:fold}
    \State \Return
    \EndLoop
  \end{algorithmic}
  \small A commutator on an observable sharded over $k$ GPUs. Every step marked ``on every GPU'' runs on all of the GPUs at the same time.
\end{algorithm}

As on a single GPU, nothing the call adds reaches a user column before the fold at line~\ref{line:fold}, so an overflow on any GPU is undone by zeroing every $\Delta$ and the call is run again on larger tables.

The outboxes are plain lists, one per destination GPU. Threads of a warp that send to the same GPU reserve space for the whole group with a single atomic addition, so staging a product costs one entry and a share of one atomic. We also tried replacing each list with a small hash table, so that contributions to the same string are summed before they leave the GPU. For the Liouvillian this combined 2.5 to 4 contributions into each entry and made the exchange and the subsequent table updates 2.6 times faster, but it made the commutator kernel 2.5 times slower. The cause is the cost of claiming slots discussed for \texttt{insert}. Most products land on strings that already exist in the main table, whereas an outbox table starts empty at every call, so every distinct foreign string pays for a compare-and-swap and a memory fence. These accounted for 44\% of the stall time of the commutator on two GPUs, and we therefore kept the lists.

To see where the time of a sharded commutator goes, we ran the benchmark used for profiling above, the Liouvillian with Clenshaw evaluation on a $4 \times 4$ transverse-field Ising lattice propagating $Z_5$ at $\chi = 10^{-6}$ with a weight cutoff of 10, to $t = 3$ on one and on four H100s. At $t = 3$ the operator holds about 70 million strings. On one GPU the run takes 16.9 seconds, 12.4 of which are spent in the commutator kernel, and on four GPUs it takes 7.1 seconds, a 2.4 times speedup. The kernel itself scales better than perfectly, dropping to 2.3 seconds, since each GPU's table is a quarter of the size and 53\% of its random reads hit the 50 MB L2 cache, compared to 24\% on one GPU. The operations that only touch existing rows scale almost perfectly. The cost of sharding lies in communication. Copying the outboxes takes 0.86 seconds and adding the received contributions takes 2.34 seconds, together 45\% of the four-GPU run. The copies run at about 390 GB/s each, close to the one-directional bandwidth of NVLink, so adding the received contributions is by far the larger cost. It takes as long as the commutator kernel itself, since every received contribution pays for a table lookup at a random position.

\section{Trotter GPU Verification}
\label{sec:gpu-comparison}

\begin{figure}[!htbp]
  \centering
  \includegraphics[width=\linewidth]{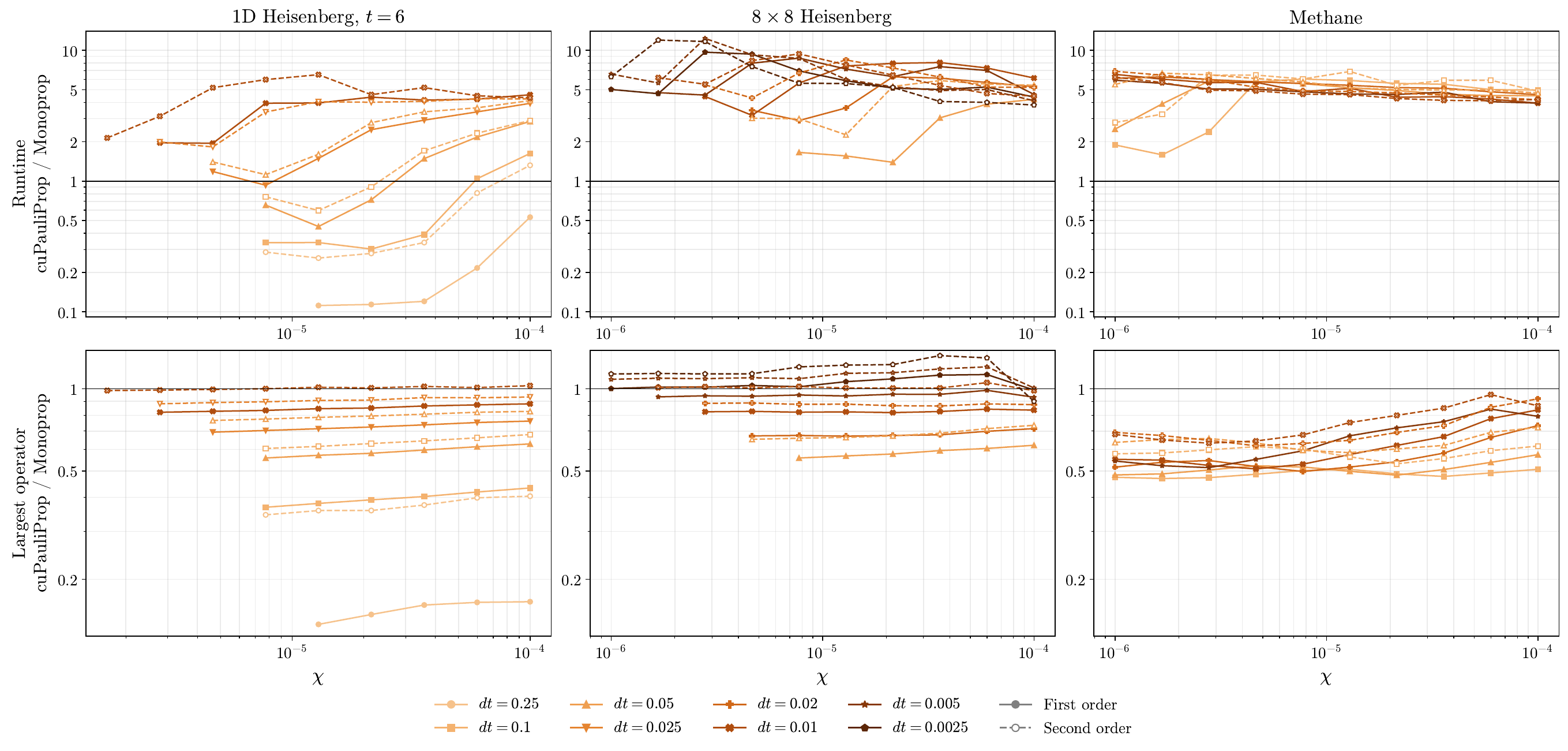}
  \caption{Runtime (top) and peak number of strings (bottom) ratios of cuPauliProp over Monoprop as a function of $\chi$.  The 1D Heisenberg chain (left) is simulated to $t = 6$, and the $8 \times 8$ Heisenberg lattice (middle) and Methane (right) up to $t = 1.5$. Solid lines are first order and dashed lines second order Trotter with color indicating the step size.}
  \label{fig:cupauliprop_ratio}
\end{figure}

In this section we provide verification details that our simulations involving cuPauliProp produce the same results as the CPU reference Monoprop that we use. We further compare the runtime and number of strings of the two at the same cutoff in \cref{fig:cupauliprop_ratio}, which places the slowdowns cuPauliProp exhibits on Methane and the $8 \times 8$ Heisenberg lattice beside the speedups it achieves on the 1D Heisenberg chain, at both orders and at $t = 6$, where those speedups are largest. We remind the reader that these speedups do not appear to be related to higher throughput but are rather an effect of truncation, as discussed in \cref{sec:gpu-trotter}. Finally, we include a comparison with the BlueQubit benchmark~\cite{Mazumder2026BenchmarkingZeroSetup} in \cref{sec:gpu-kicked} as it is the only other Trotter implementation on a GPU. We find that BlueQubit's results only demonstrate a 0.6\% increase in throughput over Monoprop, indicating that the circuit being simulated is not a convincing demonstration of GPU acceleration and rather truncation effects resulting from large rotation angles.

\begin{figure}[!htbp]
  \centering
  \includegraphics[width=\linewidth]{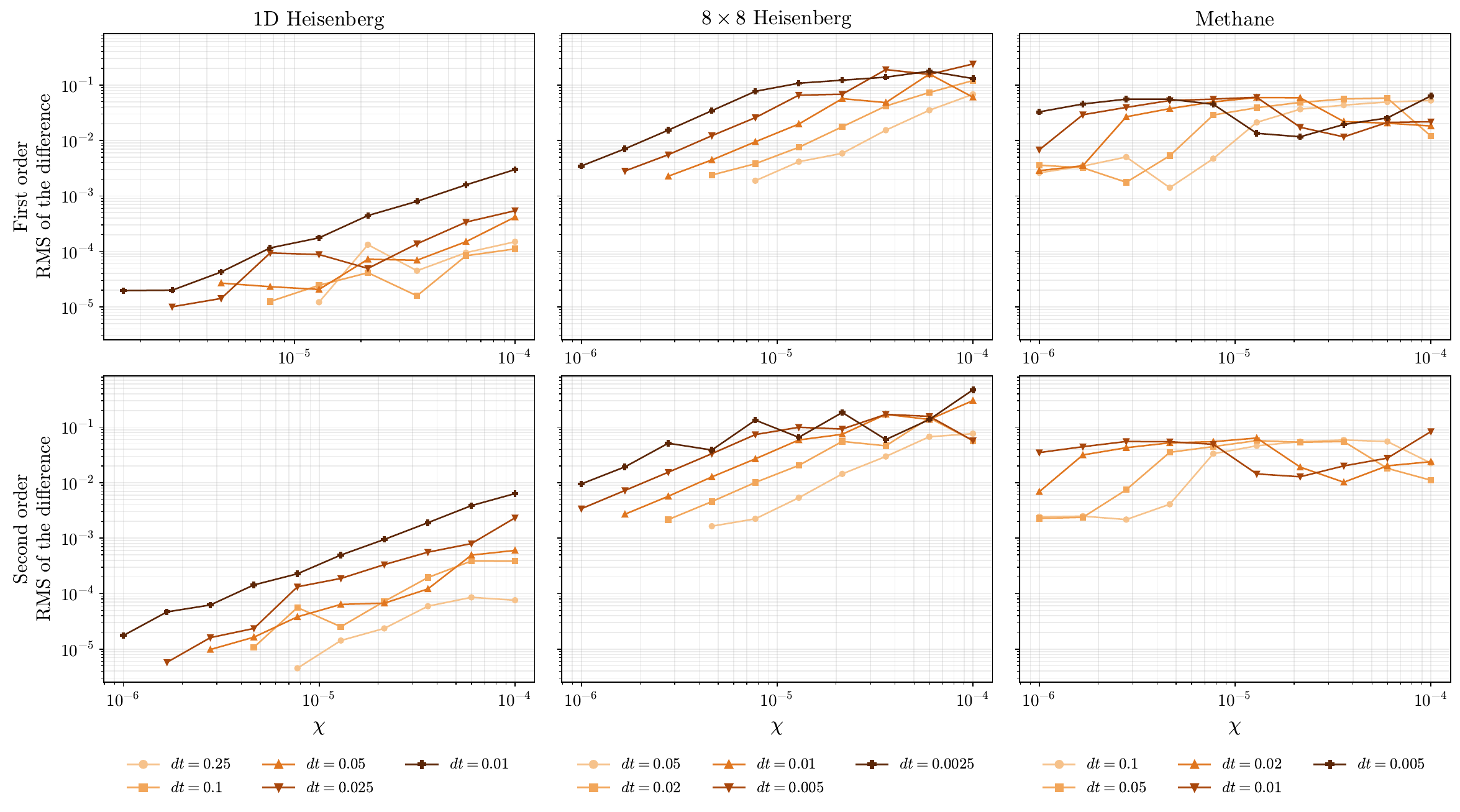}
  \caption{The RMS difference \cref{eq:pointwise_difference} between cuPauliProp and Monoprop as a function of $\chi$ for the 1D Heisenberg model, the $8 \times 8$ Heisenberg model and Methane at $t = 1.5$, first order on the top and second order on the bottom. Each column indicates a single Hamiltonian and each line a Trotter step size.}
  \label{fig:cupauliprop_pointwise}
\end{figure}

To determine the relative output of each method we compare each method across $\chi$ via the following RMS difference
\begin{equation}
  \sqrt{\frac{1}{K} \sum_{k = 1}^{K} \left(\mathcal{E}_{\mathrm{cuPauliProp}}(t_k) - \mathcal{E}_{\mathrm{Monoprop}}(t_k)\right)^2} = \sqrt{\frac{1}{K} \sum_{k = 1}^{K} \left(\frac{\tr(H \tilde{O}_{\mathrm{cuPauliProp}}(t_k)) - \tr(H \tilde{O}_{\mathrm{Monoprop}}(t_k))}{\tr(H O)}\right)^2}.
  \label{eq:pointwise_difference}
\end{equation}
Any deviation in the two simulators should primarily be a result of truncation differences and vanish as $\chi \to 0$. Plotting this quantity in \cref{fig:cupauliprop_pointwise} we see that this holds for the Heisenberg systems, both 1D and 2D, but is much weaker for Methane. For Methane we only observe decreases at the largest step sizes simulated, which we do expect to have the strongest truncation effects, as described by $\chi / dt$. Regardless, we see that the RMS deviation between cuPauliProp and Monoprop for Methane is about 0.1, indicating these methods are computing sufficiently close quantities to justify comparison in \cref{sec:gpu-trotter}.

\begin{figure}[!htbp]
  \centering
  \includegraphics[width=0.7\linewidth]{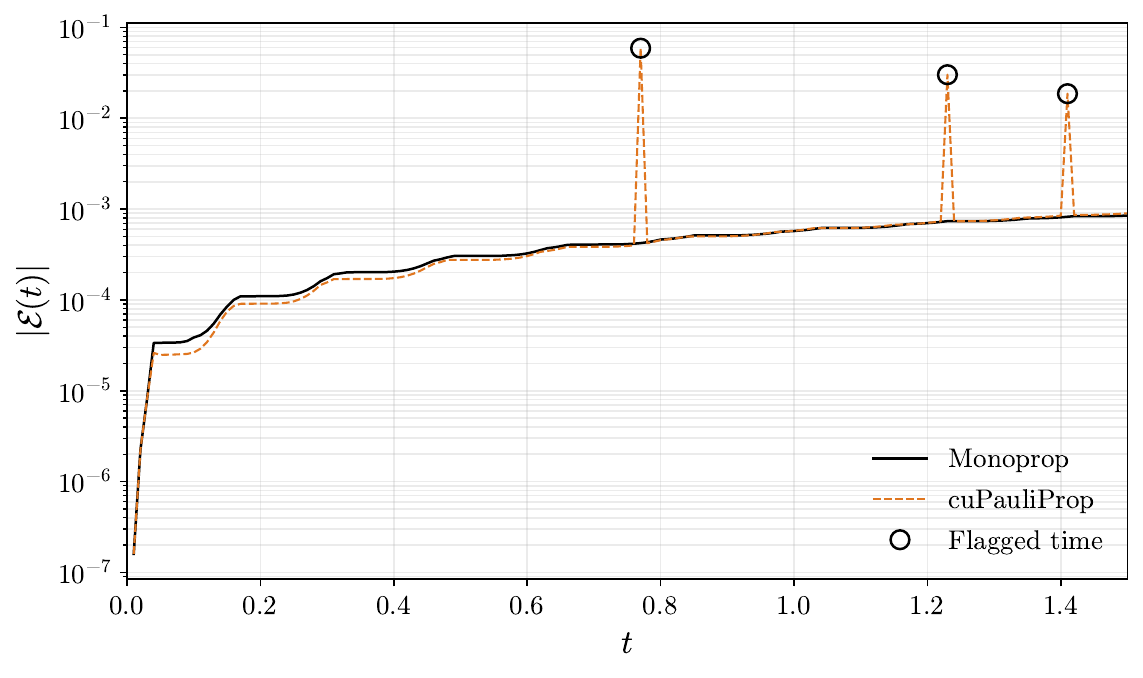}
  \caption{The error $\abs{\mathcal{E}(t)}$ of cuPauliProp and Monoprop on the 1D Heisenberg model for first order Trotter with $dt = 0.01$ and $\chi = 2.78 \times 10^{-6}$. Circles mark the three times flagged by the outlier test in \cref{eq:outlier-test}.}
  \label{fig:cupauliprop_spikes}
\end{figure}

One issue we did observe with cuPauliProp was a few sets of isolated outliers when reading out the quantity $\tr(H \tilde{O}(t))$. At a small number of times, 311 of 16,344 on the 1D Heisenberg chain, 553 of 21,765 on the lattice, and 85 of 8,250 for Methane, the value of $\tr(H \tilde{O}(t))$ exhibits spikes in which a single point is more than 10 times larger than the difference between neighboring points. We believe the error lies in evaluating the overlap rather than in the propagated operator, as the times on either side of a jump agree with each other and the propagation continues from the same operator. We detect these times in the error signal $\mathcal{E}(t)$ by finding changes that are more than 10 times larger than the changes between nearby steps. To illustrate, we say $\mathcal{E}(t_i)$ is an outlier if
\begin{equation}
  \abs{\mathcal{E}(t_i) - \frac{\mathcal{E}(t_{i - 1}) + \mathcal{E}(t_{i + 1})}{2}} \geq 10 \cdot \abs{\mathcal{E}(t_{i + 1}) - \mathcal{E}(t_{i - 1})}.
  \label{eq:outlier-test}
\end{equation}
\Cref{fig:cupauliprop_spikes} shows three such times in a single run. We leave these times out of the error of cuPauliProp, as a single one can dominate the RMS error. In the run of \cref{fig:cupauliprop_spikes} the three flagged times raise $\Erms$ from $5.0 \times 10^{-4}$ to $5.7 \times 10^{-3}$, and on the chain they would raise the error of cuPauliProp to as much as 30 times that of Monoprop. This same test finds 2 times in Monoprop data out of tens of thousands, which is small enough that we do not perform this same outlier removal on the Monoprop data.

\begin{figure}[!htbp]
  \centering
  \includegraphics[width=\linewidth]{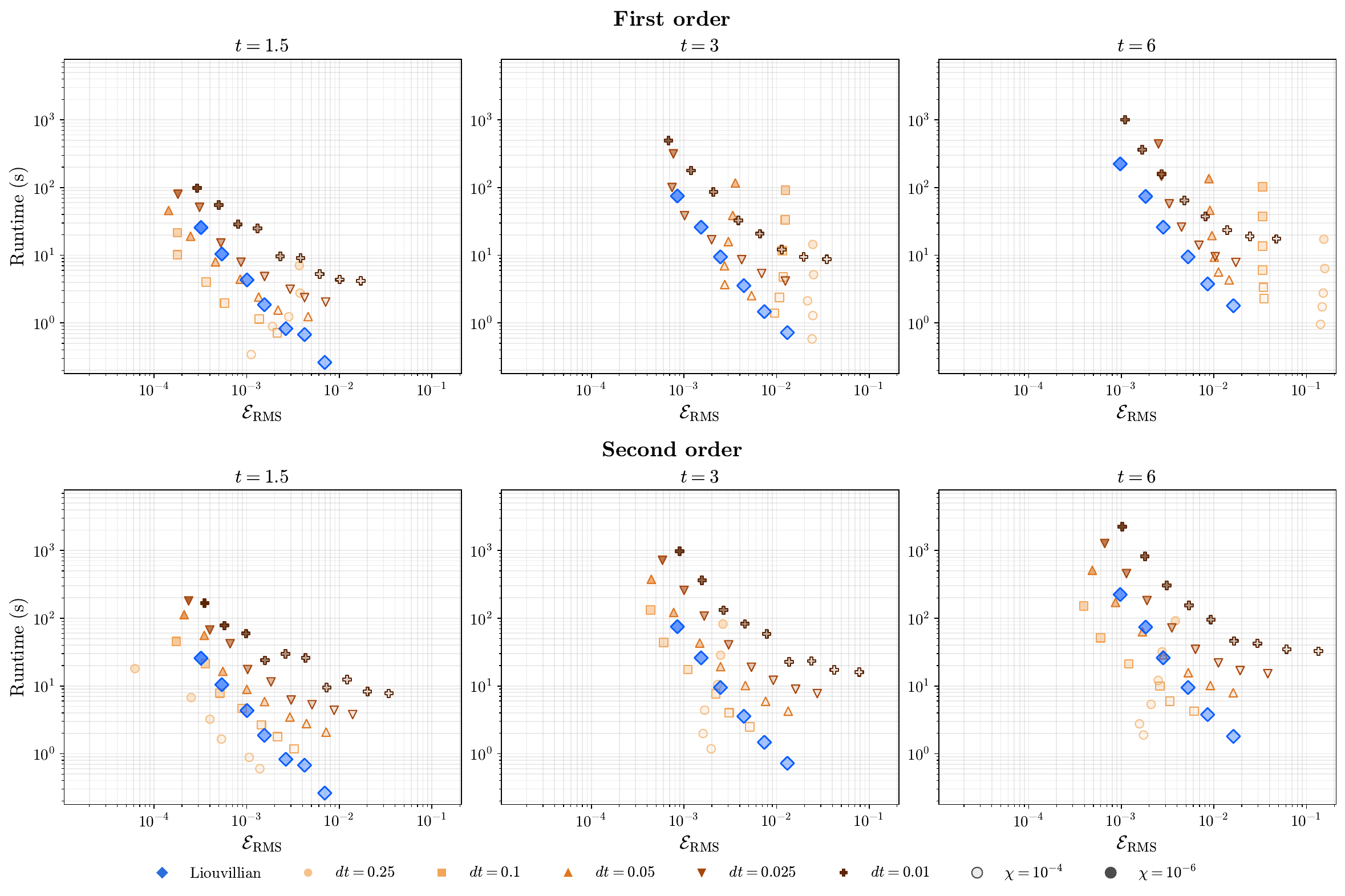}
  \caption{Runtime against RMS error $\cal{E}_{\rm RMS}$ of the Liouvillian and cuPauliProp, both on one H100, for the 1D Heisenberg model at $t = 1.5$, 3 and 6 with one point per cutoff $\chi$. Compared to the CPU implementation for Trotter in \cref{fig:heisenberg_1d_times_cost} there are minimal differences.}
  \label{fig:heisenberg_1d_cupauliprop_cost}
\end{figure}

The remainder of the data in this section contains the relative slowdowns observed for cuPauliProp compared to Monoprop for Methane and the $8 \times 8$ Heisenberg lattice. At every cutoff and step size cuPauliProp takes 1.4 to 12.3 times as long as Monoprop on the lattice and 1.6 to 6.9 times as long on Methane, while on the 1D Heisenberg chain at $t = 6$ it ranges from 8.9 times faster to 6.5 times slower, \cref{fig:cupauliprop_ratio}. We observe that these slowdowns occur despite cuPauliProp processing, at some points, 50\% of the amount of strings that Monoprop holds. The system with the largest slowdowns is surprisingly the 2D Heisenberg, where we would have expected the larger fixed costs of Methane to cause worse performance. For completeness we also include a performance scatterplot for the one system that does observe a cuPauliProp speedup, the 1D Heisenberg chain, in \cref{fig:heisenberg_1d_cupauliprop_cost}. This plot is the same scatterplot as shown in \cref{fig:heisenberg_1d_times_cost} and is included to demonstrate that even with these speedups the relative performance to the Liouvillian does not appear to significantly change. Any decreases in runtime appear to be correlated with increases in error, making them moot on a runtime versus error plot.

\subsection{BlueQubit Comparison}
\label{sec:gpu-kicked}

To the best of our knowledge the only published demonstration of a GPU speedup for Trotter based Pauli propagation is BlueQubit's benchmark on the kicked Ising circuit from IBM's 127-qubit utility experiment~\cite{Mazumder2026BenchmarkingZeroSetup}, where their GPU implementation is compared to cuPauliProp along with several CPU implementations. In this section we reproduce this benchmark with cuPauliProp on one H100 and Monoprop on a CPU node. We find that BlueQubit's own numbers do not show a throughput advantage over Monoprop. Their speedup instead appears to come from holding far fewer strings, which is a consequence of the very large rotation angles of this circuit making truncation the dominant effect. As BlueQubit's throughput on this example is within 0.6\% of Monoprop's and its fixed cost remains far above that of the Liouvillian, their results should not change the speedups observed with the Liouvillian in the main body of this paper.

Each of the 20 steps of the circuit applies $R_{ZZ}(-\pi/2)$ to the 144 edges of IBM's heavy-hex Eagle lattice followed by $R_X(\pi/4)$ to every qubit. Since Qiskit's rotations are $e^{-i \theta P / 2}$, a step applies the gates of a first order Trotter step of size $dt = 1$ for
\begin{equation}
  H = -\frac{\pi}{4} \sum_{\langle i, j \rangle} Z_i Z_j + \frac{\pi}{8} \sum_i X_i,
\end{equation}
and the quantity computed is $\bra{0} Z_{62}(20) \ket{0}$, with truncation at a coefficient cutoff $\chi$ after every gate and no weight cutoff. At such a large step size the circuit is far from $e^{-i H t}$, so the Liouvillian would compute a different quantity and we do not run it here. We ran cuPauliProp and Monoprop on the circuit as defined in BlueQubit's own package, gate by gate. BlueQubit's implementation is not publicly available, so we compare to the H100 numbers they published. Their engine does not appear to apply the circuit gate for gate, as it holds 20 Pauli strings after two steps where the circuit holds exactly 10. Still, their expectation values agree with cuPauliProp's to within $0.007$ at every $\chi$, and their peak numbers of strings are within a few percent of cuPauliProp's. We therefore take the amount of work done by the two to be comparable.

\begin{figure}[!htbp]
  \centering
  \includegraphics[width=\linewidth]{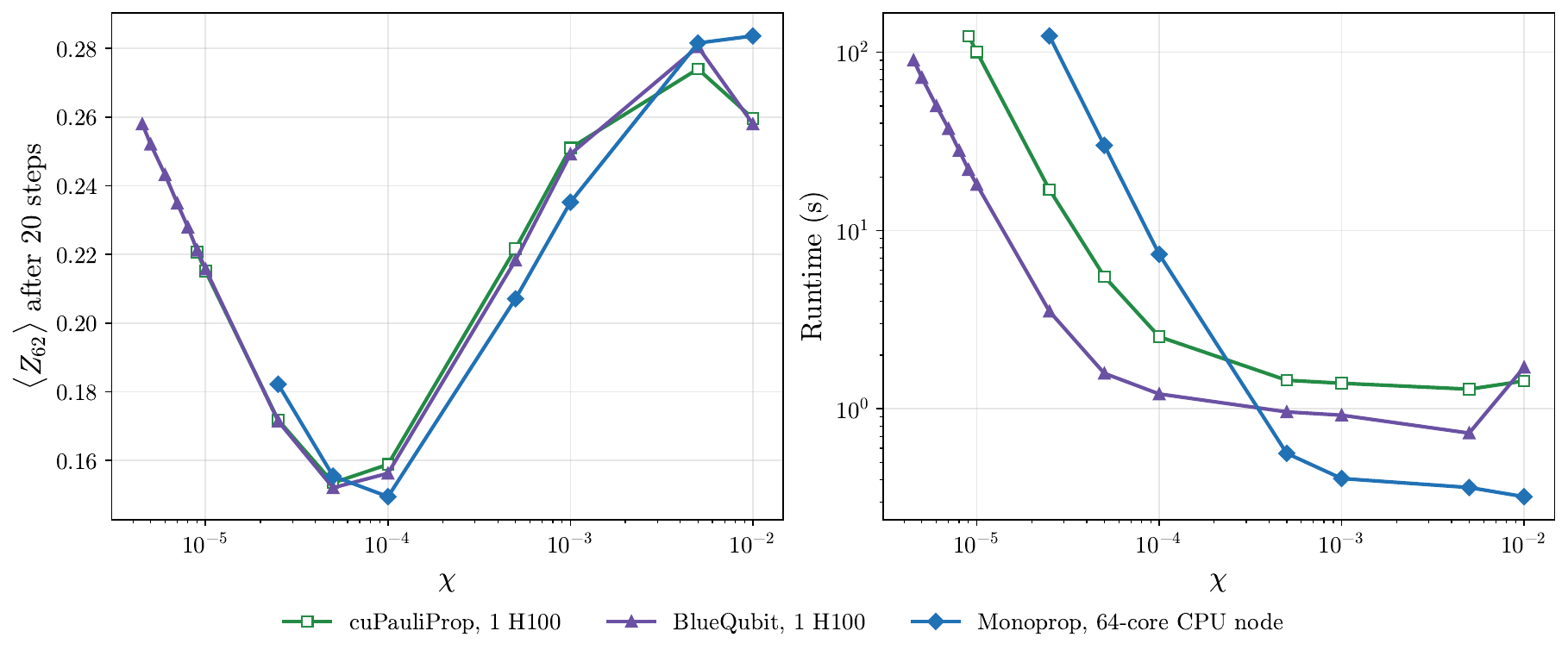}
  \caption{The expectation value $\langle Z_{62} \rangle$ after 20 steps (left) for the 127-qubit kicked Ising circuit as a function of $\chi$, with cuPauliProp and BlueQubit on one H100 and Monoprop on a 64-core CPU node. Runtimes (right) for cuPauliProp and Monoprop are taken from simulations we performed, all values for BlueQubit come from their report \cite{Mazumder2026BenchmarkingZeroSetup}. }
  \label{fig:kicked_ising}
\end{figure}

At first glance the runtimes in \cref{fig:kicked_ising} favor the GPU. Monoprop is the fastest while the operator is small, but past $\chi = 10^{-4}$ both GPU implementations pull ahead, and at $\chi = 2.5 \times 10^{-5}$, the smallest cutoff Monoprop completes, cuPauliProp is 7.3 times faster than Monoprop and BlueQubit 35 times faster. The GPU implementations also reach smaller cutoffs, as Monoprop runs out of the memory of the node at $\chi = 10^{-5}$ while BlueQubit continues to 670 million strings. Our measurements do narrow BlueQubit's reported lead over cuPauliProp by about a factor of two. They report a lead of 3.8 to 9.1 times on the H100~\cite{Mazumder2026BenchmarkingZeroSetup}, while our measurements report speedups of only 2.1 to 4.8 times. This is because they did not actually run cuPauliProp in their comparisons but instead inferred a runtime from NVIDIA's published speedups over Qiskit pauli-prop.

\begin{figure}[!htbp]
  \centering
  \includegraphics[width=\linewidth]{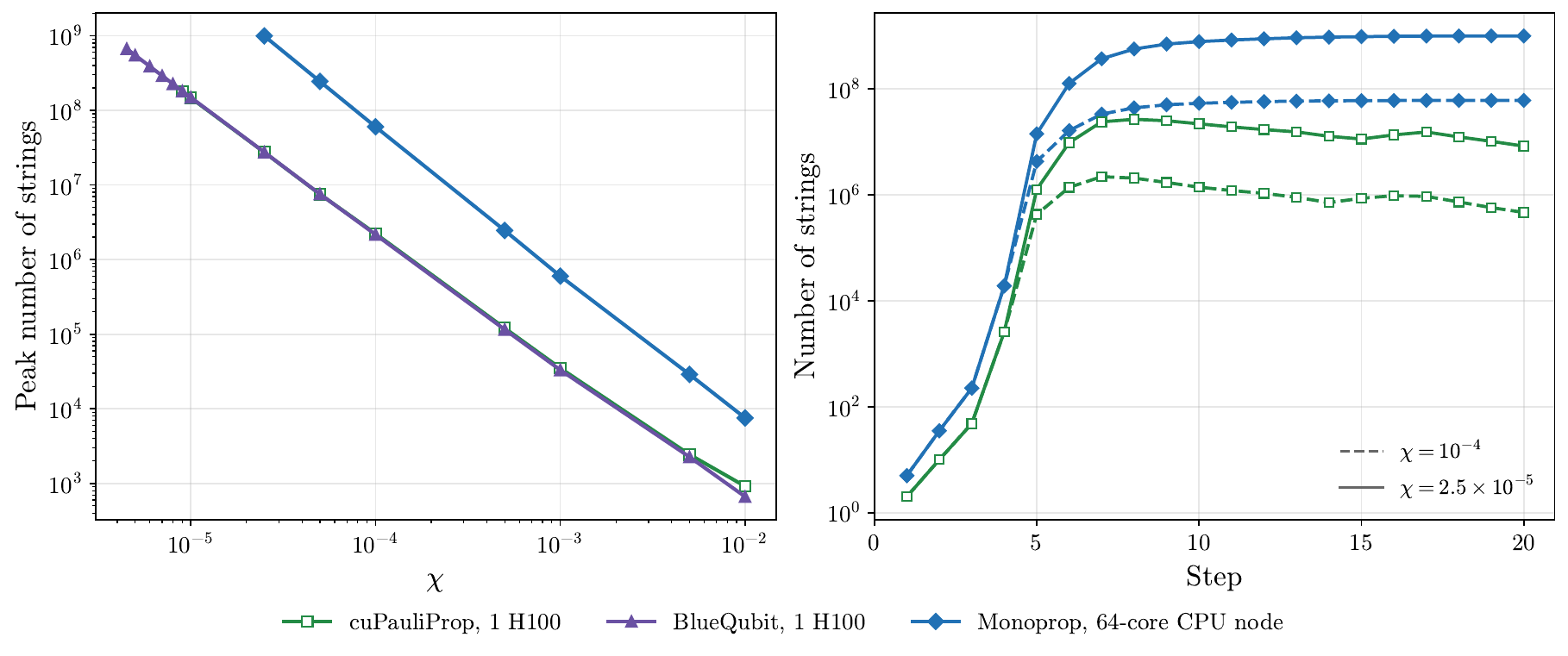}
  \caption{Peak number of strings (left) of the 127-qubit kicked Ising circuit as a function of $\chi$ and the number of strings after each step (right). The number of strings on the right shows the decay in the observable at $\chi = 10^{-4}$ (dashed) and $2.5 \times 10^{-5}$ (solid) where truncation effects throughout the process result in almost an order of magnitude reduction in cuPauliProp compared to Monoprop. BlueQubit is not included on the right hand side as they only published the peak number of strings for each simulation.}
  \label{fig:kicked_ising_steps}
\end{figure}

The source of BlueQubit's speedup becomes clear once the number of strings is taken into account, \cref{fig:kicked_ising_steps}. At every $\chi$ Monoprop holds 8 to 36 times as many strings as either GPU implementation. It does so with little change in the expectation value, which differs from cuPauliProp's by $0.002$ to $0.024$. As noted in \cref{sec:gpu-trotter}, Monoprop never removes rows from its hash table, and on this circuit its number of strings never decreases from one step to the next at any $\chi$, while cuPauliProp's and BlueQubit's may truncate and remove existing rows after each step. This circuit is close to the worst case for keeping rows. The 144 $R_{ZZ}(-\pi/2)$ gates of each step are Clifford rotations with $\cos(2 \theta) = 0$, so every string that anticommutes with one is replaced entirely by its partner and leaves behind a row with no weight. The 127 $R_X(\pi/4)$ gates multiply the coefficient of every anticommuting string by $\cos(\pi/4) \approx 0.71$ and split off a partner of the same size, so coefficients fall below $\chi$ after only a handful of gates. This is the decay of coefficients under large rotations described in \cref{sec:gpu-trotter} taken to the extreme, at a step size of $dt = 1$, and it makes truncation the dominant factor in the size of the operator.

\begin{figure}[!htbp]
  \centering
  \includegraphics[width=\linewidth]{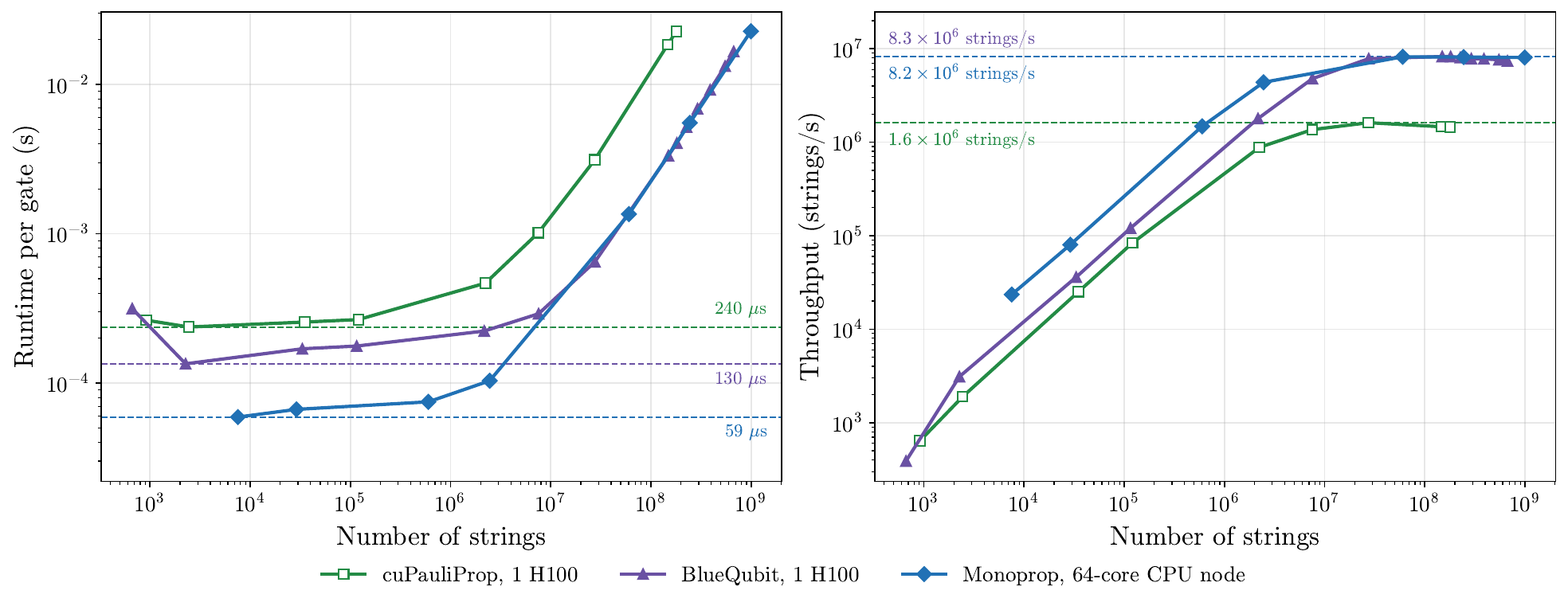}
  \caption{Runtime per gate (left) and throughput (right) against the peak number of strings for the 127-qubit kicked Ising circuit, with one point per cutoff $\chi$. The runtime per gate is the total runtime divided by the 5,420 gates of the circuit, and the throughput is the peak number of strings divided by the total runtime. The dashed lines indicate the lowest runtime per gate and the highest throughput of each implementation.}
  \label{fig:kicked_ising_throughput}
\end{figure}

Splitting the runtime into fixed and variable costs as in \cref{sec:gpu-trotter}, \cref{fig:kicked_ising_throughput} shows that BlueQubit's implementation is not fundamentally faster. BlueQubit's maximum throughput is $8.3 \times 10^6$ strings per second, an increase of 0.6\% compared to Monoprop's. In fact, for smaller operators Monoprop exhibits larger throughputs than BlueQubit's reported numbers. In terms of fixed costs the CPU implementation is still clearly ahead, although BlueQubit did manage a 43\% reduction over cuPauliProp. The speedups reported by BlueQubit can therefore be attributed mostly to truncation effects, not fundamental GPU acceleration. This circuit is close to ideal for truncation, as its large rotation angles empty most strings or shrink them below $\chi$ within a few gates. The Hamiltonians of the main body offer far less to truncate, since their small step sizes shrink each coefficient only slightly per rotation, so the advantage BlueQubit gains here from removing strings would largely disappear. Given that the throughput is not significantly higher than Monoprop we believe the comparisons between the Liouvillian and Monoprop made in the main body would still hold if BlueQubit were included.

\section{Comparison Against Exact References}
\label{sec:exact-reference}

The main error metric $\Erms$ we use is valuable in providing an error that can be computed without exact references across any systems and observables. However there are a few issues that appear. This metric does not capture errors in $O(t)$ along any other operator directions than $H$, it requires $\tr(H O) \neq 0$, and does not capture state dependent effects. Another criticism that could be raised is that since the Liouvillian is based on commutators and $\tr(H [H, O]) = 0$ the error metric could be unfairly biased against Trotter. In this appendix we present a high level performance summary of a collection of simulations for the systems we studied while comparing the results to exact reference simulations obtained using SciPy~\cite{virtanen2020scipy}. We compare Trotter and Liouvillian simulations using the error metric given below
\begin{equation}
  \Erms^{(\mathrm{exact})} = \sqrt{\frac{1}{K} \sum_{k = 1}^{K} \left(\bra{\psi} O(t_k) \ket{\psi} - \bra{\psi} e^{i H t_k} O e^{-i H t_k} \ket{\psi}\right)^2}.
\end{equation}

The two systems we obtain data for are a $4 \times 5$ Heisenberg lattice and Methane (STO-6G). For the Heisenberg model we study two observables using 3 different states. The observables we use are $Z_{17}$ on the middle site of one edge of the lattice and $Z_7 Z_{12}$ on the bond at its center. For both observables we study them using the anti-ferromagnetic Néel state of alternating spins pointed up and down. To study the behavior of the observables on other states we track their overlap on a state consisting of all 0s but a 1 flipped up where the Pauli $Z$'s are present, i.e.\ $X_{17} \ket{0 0 \cdots 0}$ and $X_7 X_{12} \ket{0 0 \cdots 0}$ for $Z_{17}$ and $Z_7 Z_{12}$ respectively. For Methane we use two states, the Hartree-Fock determinant and the excited state in which the spin-up electron of the Highest Occupied Molecular Orbital (HOMO) is moved into the Lowest Unoccupied Molecular Orbital (LUMO). We study the dynamics of these two states over three observables: the spin-up LUMO occupation $Z_{10}$, the pair hopping $a_{10}^{\dagger} a_{11}^{\dagger} a_9 a_8 + \text{h.c.}$ of the HOMO pair into the LUMO, and the hopping term $Y_2 Z_3 \cdots Z_{15} Y_{16}$ propagated in \cref{sec:methane-single}.

Given the amount of data collected we do not present any of the time series data or plots with respect to $\chi$ that were shown in prior sections. For brevity we only present runtime versus $\Erms^{(\mathrm{exact})}$ plots to provide a concise summary of the runtime of each method at a fixed error. We observe no serious deviation from the similar results obtained in either \cref{sec:heisenberg} or \cref{sec:methane-single} that used $\Erms$. We do find that the Heisenberg plots exhibit much more structural similarities with \cref{fig:heisenberg_1d_times_cost} and \cref{fig:heisenberg_2d_single_cost}, where each method appears roughly linear with the Liouvillian either competitive with the best Trotter or in the middle of the pack. The plots for Methane exhibit more variation, across both states and observables. We find the state dependence for Methane to be less noticeable visually than for the Heisenberg simulations. For methane it does appear that the low errors we observed in \cref{sec:methane-single} are somewhat a product of the particular observable we used as Trotter methods appear to match the lowest errors that the Liouvillian is capable of reaching, albeit at slower runtimes.

\begin{figure}[!htbp]
  \centering
  \includegraphics[width=\linewidth]{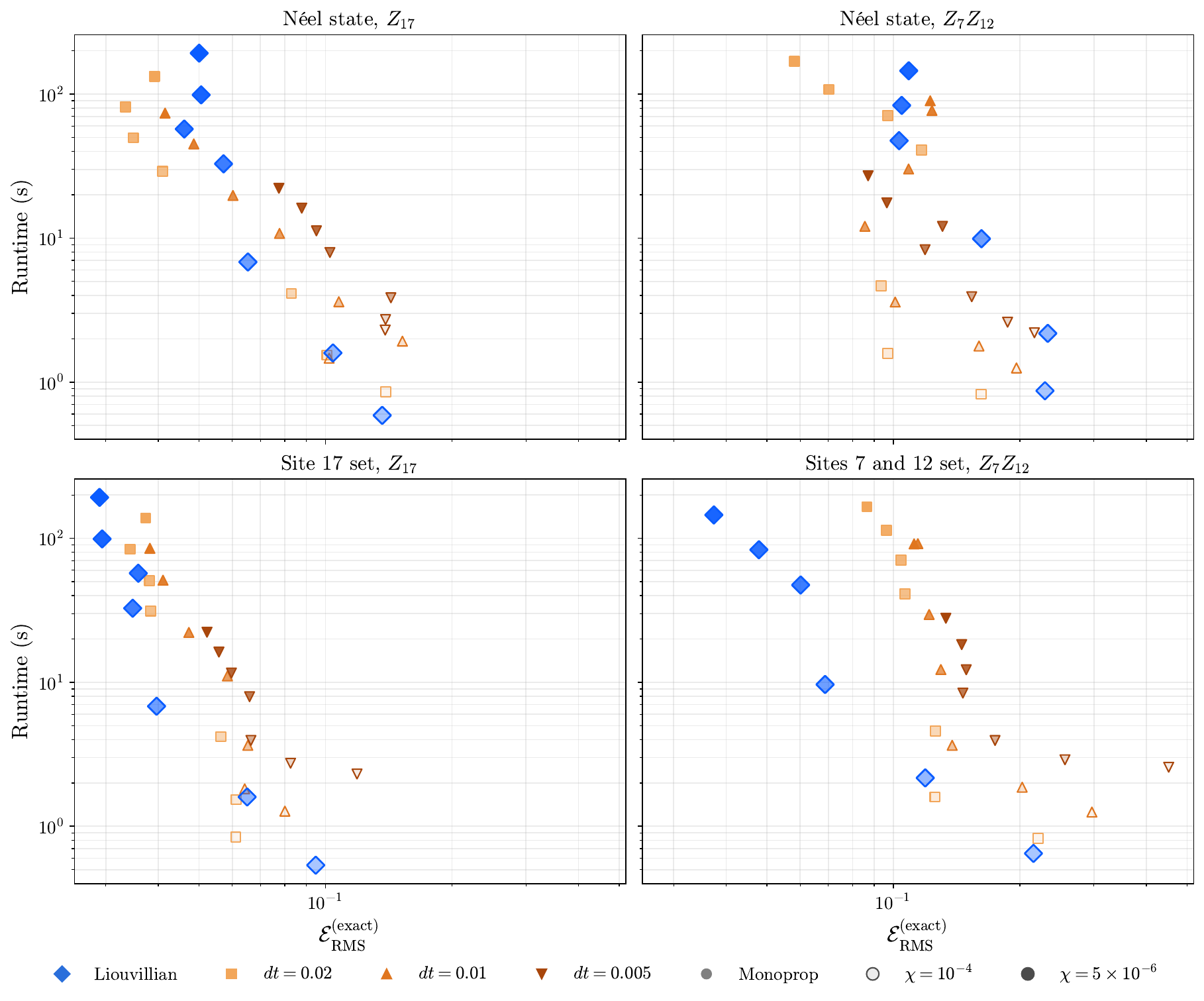}
  \caption{Runtime against $\Erms^{(\mathrm{exact})}$ on the $4 \times 5$ Heisenberg lattice for the Liouvillian and first order Trotter with one point per cutoff $\chi$.}
  \label{fig:exact_reference_cost}
\end{figure}

\begin{figure}[!htbp]
  \centering
  \includegraphics[width=\linewidth]{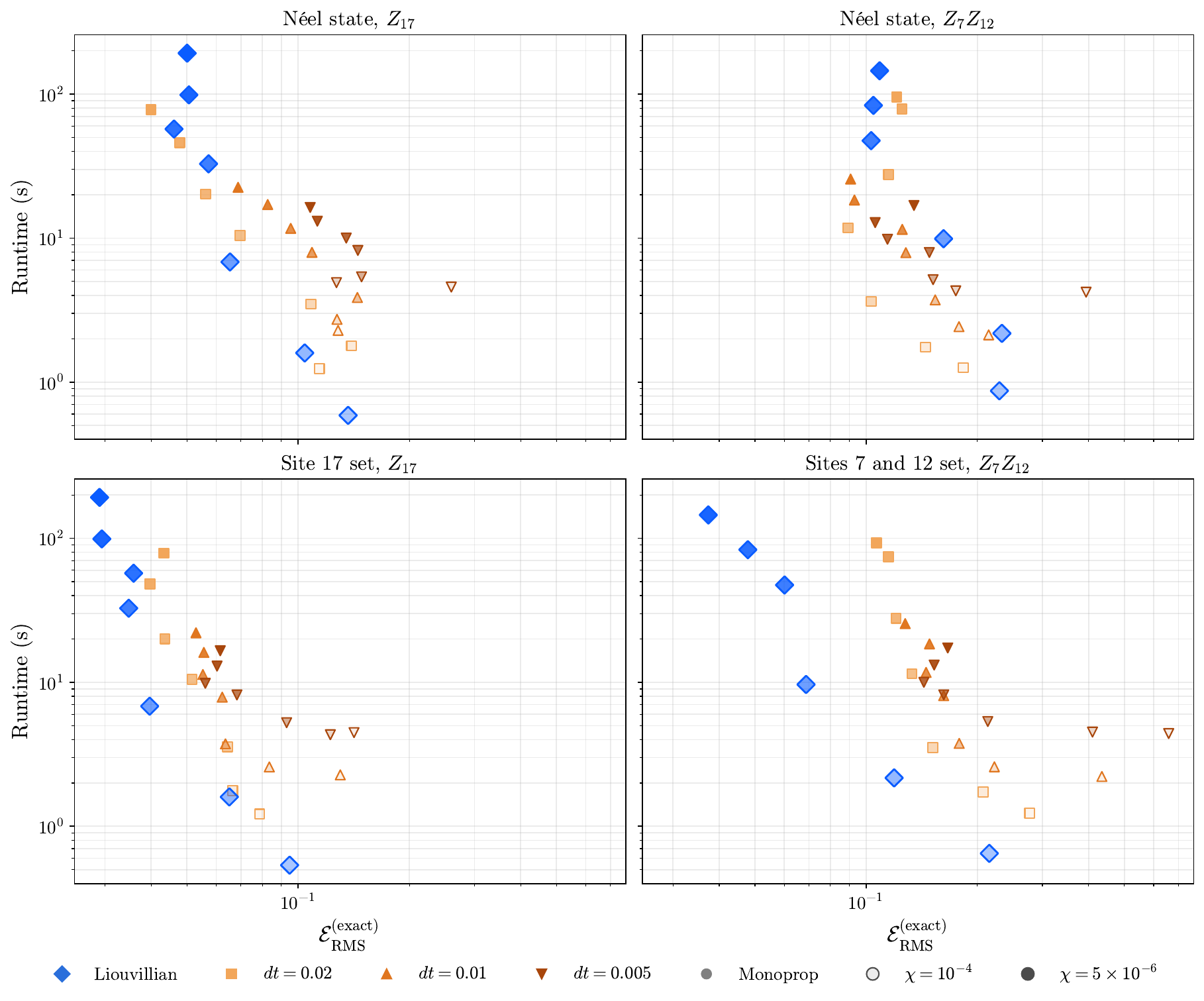}
  \caption{Runtime against $\Erms^{(\mathrm{exact})}$ on the $4 \times 5$ Heisenberg lattice for the Liouvillian and second order Trotter with one point per cutoff $\chi$.}
  \label{fig:exact_reference_cost_second}
\end{figure}

\begin{figure}[!htbp]
  \centering
  \includegraphics[width=\linewidth]{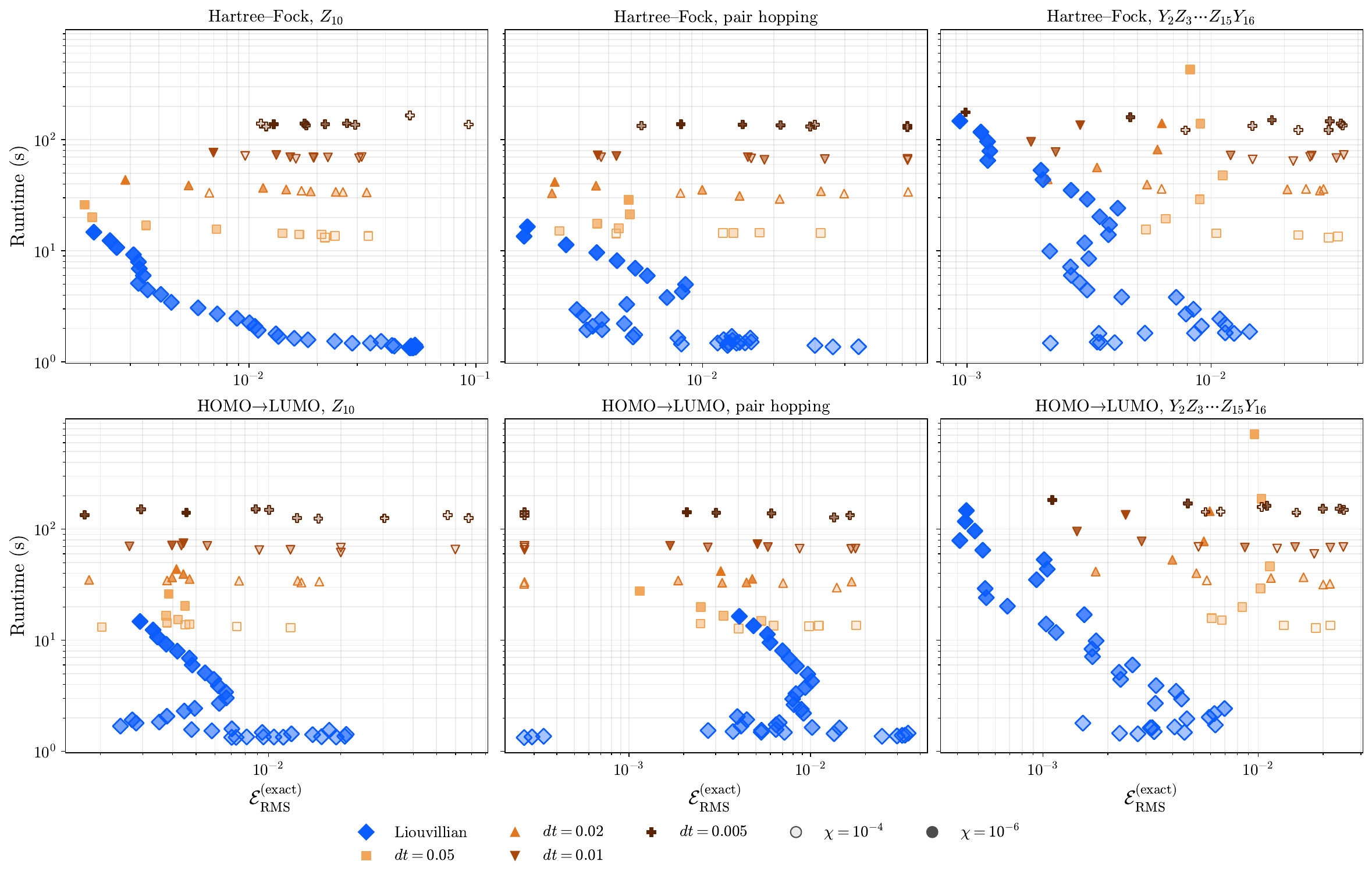}
  \caption{Runtime against $\Erms^{(\mathrm{exact})}$ for Methane for the Liouvillian and first order Trotter with one point per cutoff $\chi$.}
  \label{fig:methane_exact_cost}
\end{figure}

\begin{figure}[!htbp]
  \centering
  \includegraphics[width=\linewidth]{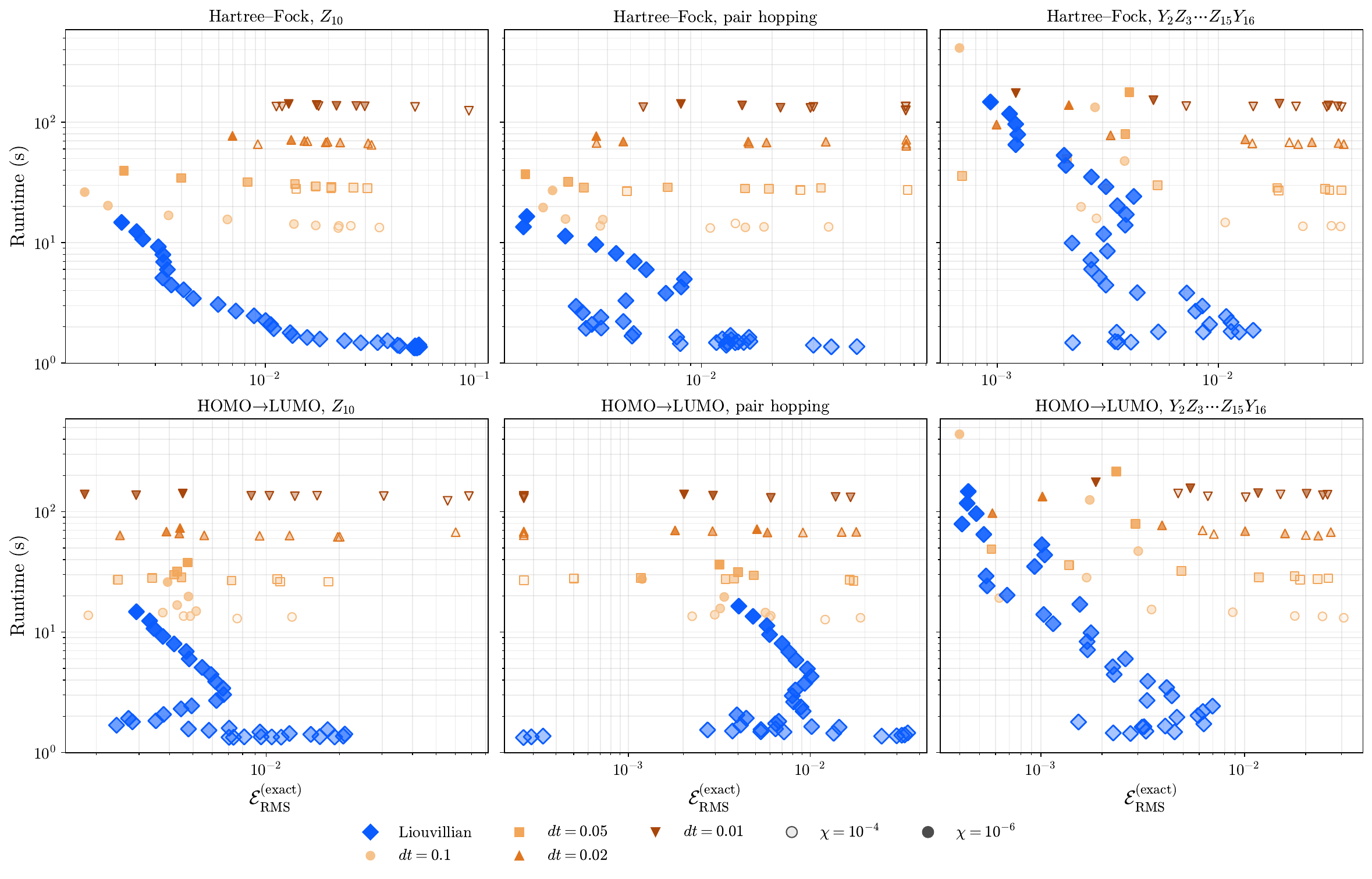}
  \caption{Runtime against $\Erms^{(\mathrm{exact})}$ for Methane for the Liouvillian and second order Trotter with one point per cutoff $\chi$.}
  \label{fig:methane_exact_cost_second}
\end{figure}

\section{Time Series Data}
\label{sec:time-series}

This appendix contains raw time series data for the Heisenberg and chemistry models presented in the main body of the paper. This data is included to give a visual presentation of some of the Trotter error limited simulations along with demonstration of the highly oscillatory nature of truncation error.

\begin{figure}[!htbp]
  \centering
  \includegraphics[width=\linewidth]{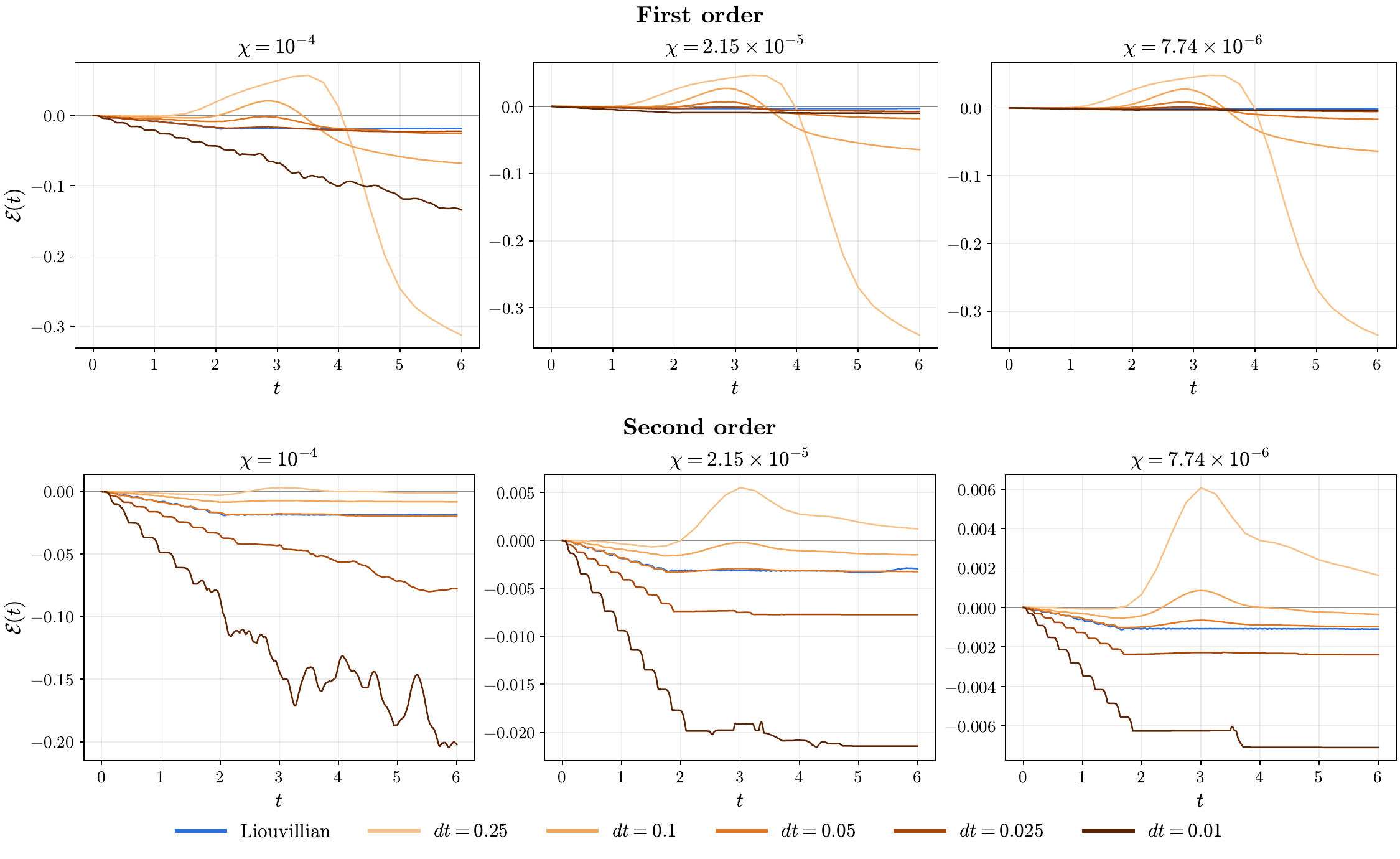}
  \caption{The error $\mathcal{E}(t)$ for the 1D Heisenberg model with $O = Z_{11} Z_{12}$ up to $t = 6$ at three values of $\chi$, first order on the top and second order on the bottom.}
  \label{fig:heisenberg_1d_single_drift}
\end{figure}

\begin{figure}[!htbp]
  \centering
  \includegraphics[width=\linewidth]{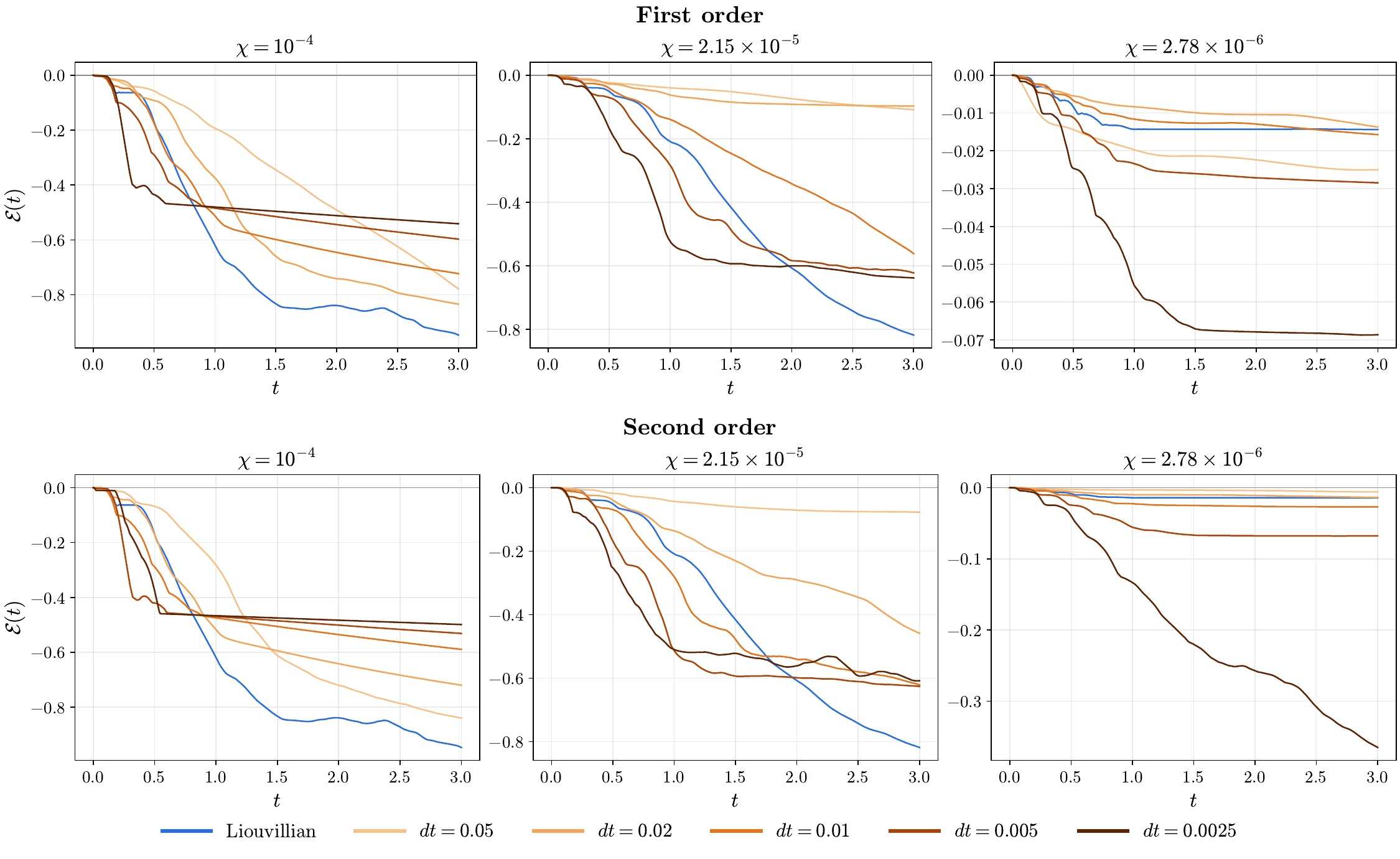}
  \caption{The error $\mathcal{E}(t)$ for the 2D Heisenberg model with $O = Z_{27} Z_{28}$ up to $t = 3$ at three values of $\chi$, first order on the top and second order on the bottom.}
  \label{fig:heisenberg_2d_single_drift}
\end{figure}

\begin{figure}[!htbp]
  \centering
  \includegraphics[width=\linewidth]{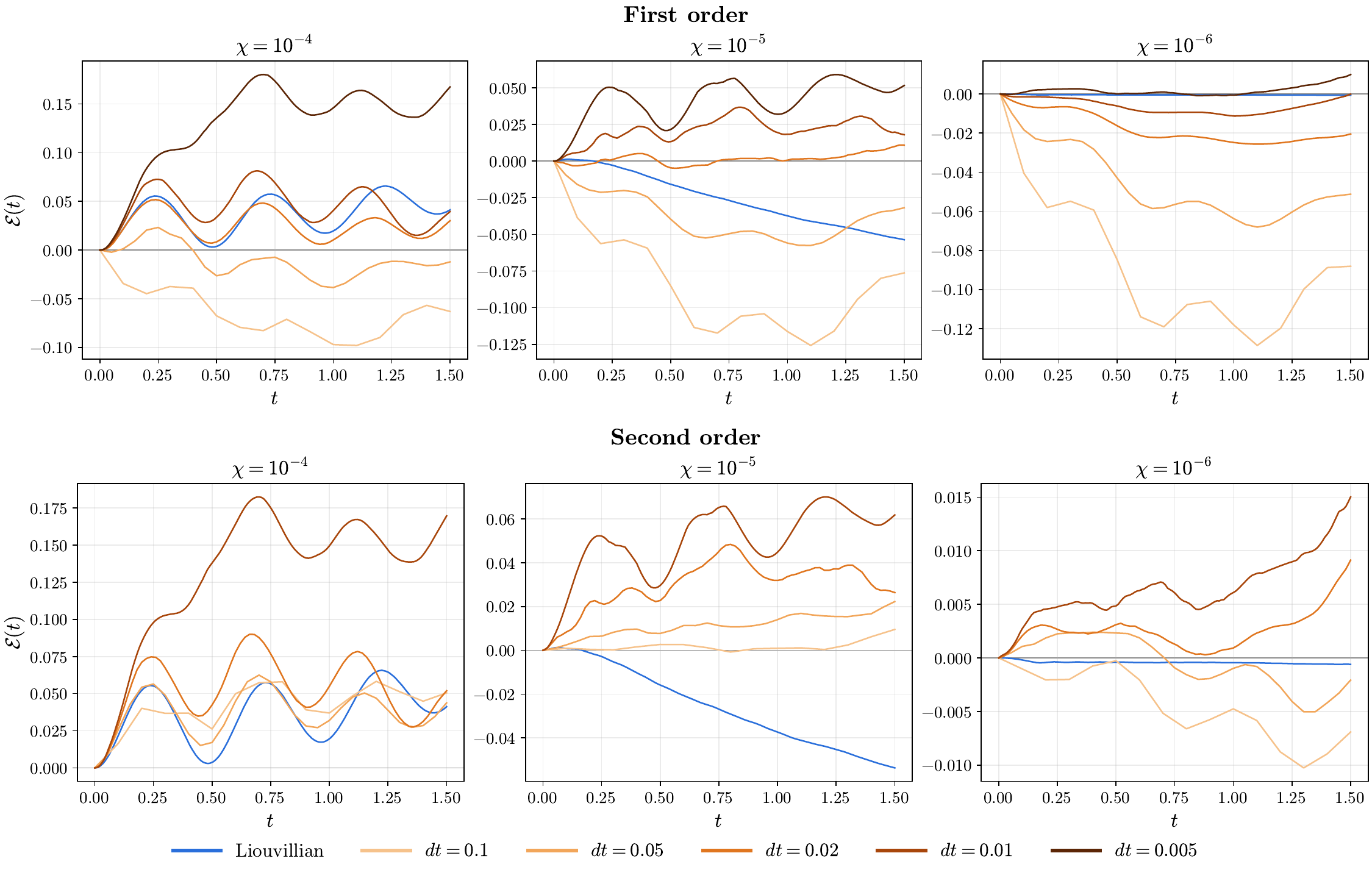}
  \caption{The error $\mathcal{E}(t)$ for Methane with $O = Y_2 Z_3 \cdots Z_{15} Y_{16}$ up to $t = 1.5$ at three values of $\chi$, first order on the top and second order on the bottom.}
  \label{fig:methane_single_drift}
\end{figure}

\begin{figure}[!htbp]
  \centering
  \includegraphics[width=\linewidth]{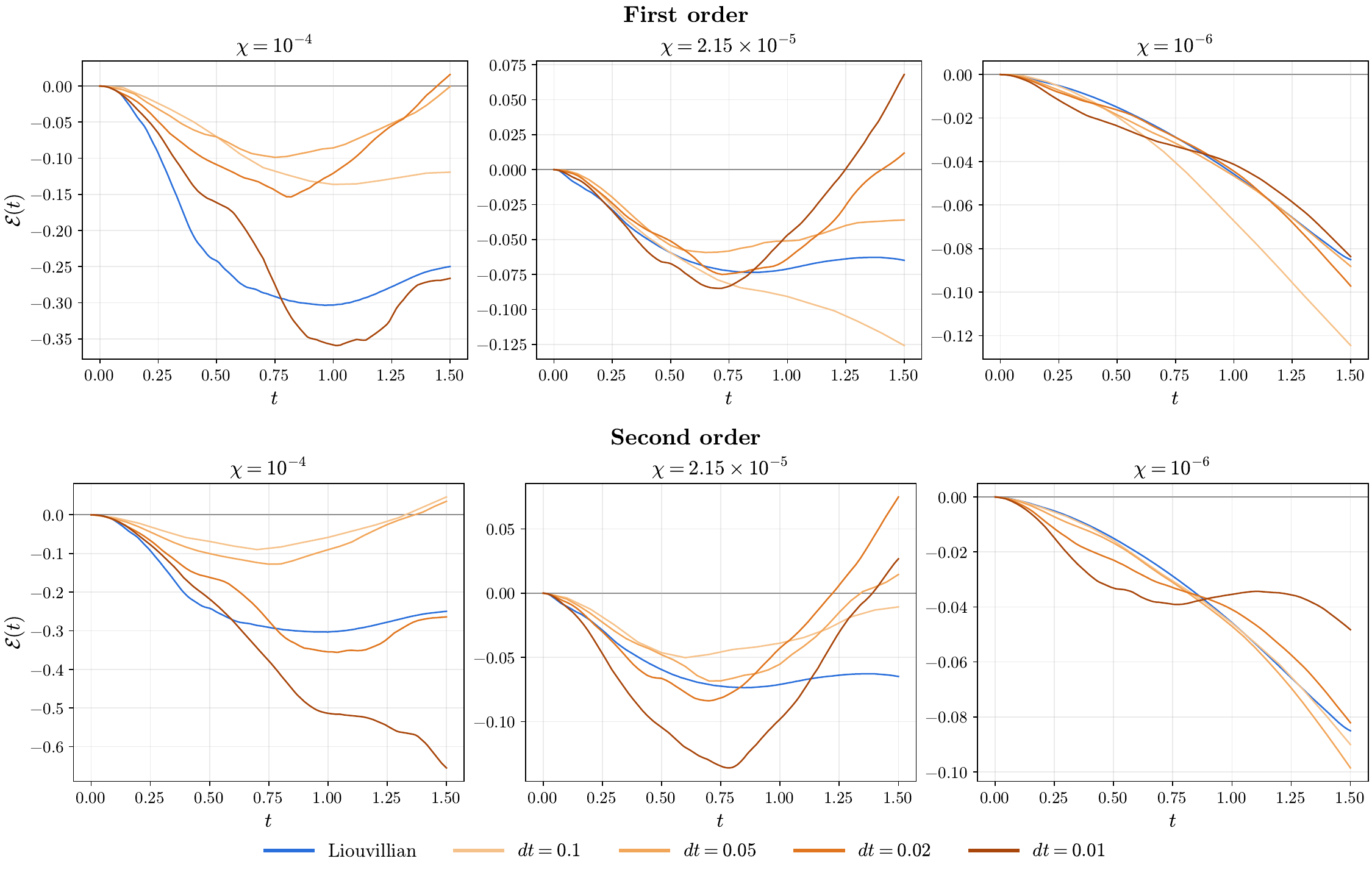}
  \caption{The error $\mathcal{E}(t)$ for Lithium Hydride with $O = X_4 Z_5 \cdots Z_9 X_{10}$ up to $t = 1.5$ at three values of $\chi$, first order on the top and second order on the bottom.}
  \label{fig:lih_single_drift}
\end{figure}

\end{document}